\documentclass[prd,preprintnumbers,nofootinbib,superscriptaddress,onecolumn,secnumarabic]{revtex4}
\usepackage{amsfonts,amssymb,amsthm,bbm,amsmath}
\usepackage{color,psfrag}
\usepackage{graphicx}
\usepackage{hyperref}

\usepackage[compat=1.1.0]{tikz-feynman}
\usepackage{booktabs}
\usepackage{ulem} 
\usepackage{physics}
\usepackage{bm}
\usepackage{comment}

\usepackage{tikz-cd}
\usepackage{tikz-feynhand}

\newcommand{\nocontentsline}[3]{}
\let\origcontentsline\addcontentsline
\newcommand\stoptoc{\let\addcontentsline\nocontentsline}
\newcommand\resumetoc{\let\addcontentsline\origcontentsline}

\makeatletter
\def\l@subsubsection#1#2{}
\makeatother

\def\be{\begin{equation}}
\def\ee{\end{equation}}

\newcommand{\TS}[1]{\color{red}[TS] #1\color{black}}

\newcommand{\maY}{\mathcal Y}

\newcommand{\Lp}{\bm{\Lambda}_{+}}
\newcommand{\Lm}{\bm{\Lambda}_{-}}

\newcommand{\Mop}{\bm{L}_{\hat{a}}}

\newcommand{\cS}{\mathcal{S}}
\newcommand{\ta}{\widetilde\alpha}
\numberwithin{equation}{section}

\newcommand{\hd}{\hat{\rm d}}
\newcommand{\hdelta}{\hat{\delta}}

\def\bra{\langle}
\def\ket{\rangle}

\begin{document}
\title{
On-shell Approach to Absorptive and Superradiant Scattering of Kerr Black Holes} 
\author{Katsuki Aoki}
\email{katsukiaoki@mail.saitama-u.ac.jp} 
\affiliation{Graduate School of Science and Engineering, Saitama University, 255 Shimo-Okubo, Sakura-ku, Saitama 338-8570, Japan}

\author{Taishi Sano}
\email{t.sano@ruri.waseda.jp}
\affiliation{Department of Physics, Waseda University, 3-4-1 Okubo, Shinjuku, Tokyo 169-8555, Japan}

\author{Makoto Tanaka}
\email{makoto2896@toki.waseda.jp}
\affiliation{Department of Physics, Waseda University, 3-4-1 Okubo, Shinjuku, Tokyo 169-8555, Japan}

\preprint{STUPP-26-312}

\begin{abstract}
We develop an on-shell framework for the absorption and emission of massless bosons by Kerr black holes, including classical superradiance.
In this framework, black holes are described as superpositions of microscopic spin states, and absorption and emission are encoded in three-point amplitudes describing transitions between states of different spins.
We employ the coherent spin formalism to separate the macroscopic rotation of the black hole from the partial-wave angular momentum of the massless particle.
Constructing a spinor representation of spin-weighted spheroidal harmonics, we show that an appropriate superposition of these three-point amplitudes reproduces the angular structure characteristic of Kerr scattering in the slow-rotation expansion under statistical assumptions on the microscopic couplings.
We then match the single-quantum absorption and emission probabilities to those obtained from quantum field theory on Kerr spacetime.
Although classical superradiance involves multi-quantum emission, the single-quantum emission amplitudes are sufficient to reproduce classical superradiance in the low-frequency regime, up to $\mathcal{O}((GM\omega)^9)$ for the quadrupolar graviton modes.
As an application, we compute the changes in the mass and spin of a Kerr black hole in two-body scattering with a nonspinning companion at leading order in Newton's constant.
We show that the horizon area is nondecreasing for each exchanged mode and derive an explicit condition under which the black hole loses mass.
\end{abstract}

\maketitle

\setcounter{secnumdepth}{2}
\setcounter{tocdepth}{2}
\tableofcontents


\clearpage
\section{Introduction}
The direct detection of gravitational waves~\cite{LIGOScientific:2016aoc} has opened a new window to investigate phenomena in strong-field gravity and has driven a fruitful interplay between scattering amplitudes and gravitational physics. Amplitude methods built on Poincar\'e symmetry, unitarity, and locality have matured into a powerful framework for computing classical observables in gravitational problems~\cite{Neill:2013wsa,Cheung:2018wkq, Bjerrum-Bohr:2018xdl,Kosower:2018adc,Bern:2019nnu,Bern:2019crd,Buonanno:2022pgc,Bjerrum-Bohr:2022blt, Kosower:2022yvp}.
In general relativity, describing the motion of two bodies interacting gravitationally is generally a complicated problem. The gravitational field equations are nonlinear, so the motion of each body changes the geometry of spacetime, and that change in turn affects the motion of both bodies. From the amplitude perspective, these dynamics are governed by the gravitational $S$-matrix, and each physical effect can be organized in a diagrammatic manner together with appropriate classical limits. 

A natural question in this framework is how the amplitudes capture the features that distinguish black holes from generic point particles. In four-dimensional general relativity, the no-hair theorems state that a stationary, asymptotically flat black hole in vacuum is described by the Kerr solution and is characterized only by its mass and spin. Remarkably, the entire tower of the spin multipole structure of the Kerr black hole is reproduced from the minimal three-point amplitudes of generic spinning particles~\cite{Arkani-Hamed:2017jhn, Vines:2017hyw,Guevara:2018wpp,Chung:2018kqs,Arkani-Hamed:2019ymq}. The absence of hair can thus be seen as the simplicity of the three-point amplitudes, suggesting there may be a deeper structure behind it. The framework has also been extended to cover phenomena associated with the black hole horizon~\cite{Aoude:2023fdm,Jones:2023ugm,Chen:2023qma,Aoude:2024jxd,Bautista:2024emt,Aoki:2024boe,Aoki:2025qebh,Gatica:2025uhx,Akpinar:2026oni,Aoki:2026fgt}. The horizon absorbs energy and angular momentum, which can be described by three-point amplitudes with different masses and spins in the initial and final states, and by a spectral density encoding internal structure of black holes. Hawking radiation can be similarly explained by three-point amplitudes by crossing initial and final states, where a black hole decays into a smaller-mass black hole by emitting a quantum~\cite{Aoki:2025qebh, Akpinar:2026oni}. There are also approaches to investigating the Bogoliubov transformation in a black hole background from the modern perspectives of scattering amplitudes~\cite{Aoude:2024sve, Aoude:2026bek, Lear:2026zia}.

For Kerr black holes, the horizon can not only absorb but also release energy and angular momentum to incident waves, a phenomenon known as superradiance~\cite{Brito:2015oca}. Superradiance occurs when an incident wave satisfies a certain frequency condition and extracts rotational energy from the black hole, consistent with Hawking's area theorem~\cite{Hawking:1971tu,Hawking:1971vc}. Even though black hole superradiance is a classical phenomenon, it can also be understood quantum mechanically as stimulated emission dominating over absorption; see, e.g.,~\cite{Bekenstein:1977mv,Frolov:1998wf,Endlich:2016jgc}. This viewpoint suggests that superradiance should be captured within the on-shell framework by the same type of three-point amplitudes as those describing absorption and Hawking emission. However, previous amplitude approaches~\cite{Chen:2023qma, Bautista:2024emt} have focused on absorption by Kerr black holes and the net energy exchange across the horizon, where superradiance is seen as a negative absorption cross section~\cite{Bautista:2024emt}. A consistent on-shell description with positive probabilities requires dealing with absorption and emission separately. This paper fills this gap and provides an on-shell description of Kerr black holes in terms of absorption and emission amplitudes.

This construction requires addressing two questions. The first is how to implement the angular structure of Kerr black holes in on-shell amplitudes. For a non-rotating black hole, incident waves are decomposed into partial waves labelled by spin-weighted spherical harmonics. The absorption of a partial wave $j$ is then described by a three-point amplitude in which an initial massive spin-0 particle absorbs a massless particle and becomes a massive spin-$j$ particle. The final spin is fixed by angular momentum conservation, and the angular dependence of the amplitude indeed agrees with the spherical harmonic of degree $j$~\cite{Aoude:2023fdm}. For a Kerr black hole, this situation is no longer straightforward~\cite{Chen:2023qma}. Partial waves are labelled instead by spin-weighted spheroidal harmonics, which are superpositions of spherical harmonics of different degrees, and hence do not carry a definite total angular momentum. Furthermore, the black hole itself carries a macroscopic spin, which should be distinguished from angular momentum of partial waves. One thus requires identifying an appropriate superposition of transition amplitudes of spinning particles to implement angular structure of Kerr black holes. The second question is whether superradiance can be described by amplitudes with a finite number of emitted particles. Classical superradiance is the amplification of a wave which carries a macroscopic number of quanta, whereas three-point amplitudes describe the absorption or emission of a single quantum. In the low-frequency regime, the amplification is suppressed and can be captured by single-quantum absorption and emission processes~\cite{Endlich:2016jgc}. However, it remains to be quantified under which conditions such a description in terms of finitely many quanta reproduces the classical amplification factor, and hence in what precise sense three-point amplitudes capture superradiant scattering off Kerr black holes. We answer these two questions by studying transition processes of generic spins and by referring to the results from quantum field theory on the Kerr spacetime.

This paper is organized as follows.
In Section \ref{sec:classical}, we review the Teukolsky equations and the classical scattering problem of gravitational perturbations around the Kerr spacetime. We also develop a systematic way to build a spinor representation of spin-weighted spheroidal harmonics by extending~\cite{Chen:2023qma}, which will be used as a building block of three-point amplitudes of Kerr black holes. In Section \ref{sec:Kerr3pt}, describing black holes as a superposition of microscopic spinning states, we find on-shell three-point amplitudes that reproduce the structure of spheroidal harmonics. Regarding final superposed states as effective states with overcomplete labels, we also discuss alternative effective descriptions for Kerr black-hole absorption and emission, which were originally introduced in \cite{Chen:2023qma}. In Section~\ref{sec:quantization}, we quantize the gravitational perturbations and express the classical superradiance as a sum over multi-particle emission processes. We show that, for $\ell=2$ gravitational waves at fixed dimensionless spin of the black hole, single-quantum emission amplitudes reproduce the classical amplification factor up to $\mathcal{O}((GM\omega)^9)$. We then derive the matching condition for the spectral density of the on-shell amplitudes. As an application of our framework, we finally consider two-body scattering of a Kerr black hole and a companion massive object using the KMOC formalism~\cite{Kosower:2018adc}. We show that the mass of a Kerr black hole can decrease due to the exchange of virtual superradiant gravitons, while the horizon area never decreases, consistent with the area theorem.

We work in four spacetime dimensions with the mostly-minus metric
$\eta_{\mu\nu}=\mathrm{diag}(+1,-1,-1,-1)$.
Following Ref.~\cite{Kosower:2018adc}, we absorb factors of $2\pi$
into the integration measure and the Dirac delta function by defining
$\hat{\mathrm{d}}^n p \equiv \mathrm{d}^n p/(2\pi)^n$
and
$\hat{\delta}^{(n)}(p) \equiv (2\pi)^n\delta^{(n)}(p)$.
We also define the Lorentz-invariant phase-space measures as
\begin{equation}
    \mathrm{d}\Phi(p)
    \equiv \hat{\mathrm{d}}^4 p\,
    \hat{\delta}(p^2-M^2)\theta(p^0),
    \qquad
    \mathrm{d}\Phi(p_1,\ldots,p_n)
    \equiv \prod_{a=1}^{n}\mathrm{d}\Phi(p_a).
    \label{eq:phase_space_measure}
\end{equation}
Unless otherwise stated, all integrals run from $-\infty$ to $+\infty$.
We set $c=1$, keep Newton's constant $G$ explicit,
and restore $\hbar$ whenever relevant.

\section{Classical superradiance}
\label{sec:classical}


We start by reviewing the classical scattering of massless bosonic fields by a Kerr black hole, mainly following Ref.~\cite{Frolov:1998wf}. For simplicity of explanation, we only focus on gravitational perturbations. We describe superradiant amplification of metric perturbations and construct a spinor representation of the spin-weighted spheroidal harmonics, which are used for the on-shell description developed in later sections.

\subsection{Teukolsky equations}
\label{sec:Teukolsky}

In Boyer--Lindquist coordinates $x^\mu=(t,r,\theta,\phi)$,
the Kerr metric takes the form
{
\begin{align}
\mathrm{d}s_{\mathrm{Kerr}}^2
&=g_{\mathrm{Kerr},\mu\nu}\,
  \mathrm{d}x^\mu\mathrm{d}x^\nu\nonumber\\
&=\left(1-\frac{2GMr}{\Sigma}\right)\mathrm{d}t^2
  +\frac{4GMar\sin^2\theta}{\Sigma}\,
   \mathrm{d}t\,\mathrm{d}\phi\nonumber\\
&\quad-\frac{\Sigma}{\Delta}\,\mathrm{d}r^2
  -\Sigma\,\mathrm{d}\theta^2
  -\frac{(r^2+a^2)^2-a^2\Delta\sin^2\theta}{\Sigma}
   \sin^2\theta\,\mathrm{d}\phi^2,
   \label{eq:kerr_metric}
\end{align}
}
where
\begin{equation}
    \Sigma=r^2+a^2\cos^2\theta,
    \qquad
    \Delta=r^2-2GMr+a^2.
    \label{eq:sigma_delta}
\end{equation}
Here, $M$ is the black-hole mass and $a$ is its angular
momentum per unit mass.

We introduce a gravitational perturbation $h_{\mu\nu}$
by writing the full metric as
\begin{equation}
    g_{\mu\nu}
    =g_{\mathrm{Kerr},\mu\nu}
    +\sqrt{32\pi G}\,h_{\mu\nu}.
    \label{eq:metric_decomposition}
\end{equation}
Expanding the vacuum Einstein equation to first order
in $h_{\mu\nu}$ gives
\begin{equation}
    0=G_{\mu\nu}[g]
    =G_{\mu\nu}[g_{\mathrm{Kerr}}]
    +\sqrt{32\pi G}\,G_{\mu\nu}^{(1)}[h]
    +\mathcal{O}(h^2),
    \label{eq:einstein_expansion}
\end{equation}
where $G_{\mu\nu}^{(1)}[h]$ denotes the Einstein tensor
linearized about the Kerr background.
Since $G_{\mu\nu}[g_{\mathrm{Kerr}}]=0$,
the perturbations are given by solutions to the linearized field equation
\begin{equation}
    G_{\mu\nu}^{(1)}[h]=0.
    \label{eq:linearized_einstein}
\end{equation}
However, instead of solving \eqref{eq:linearized_einstein}
directly for $h_{\mu\nu}$, we can construct metric perturbations from solutions of the Teukolsky equations for curvature perturbations.

To define the curvature variables entering the Teukolsky
equations, we introduce the Kinnersley null tetrad
$\{l^\mu,n^\mu,m^\mu,m^{*\mu}\}$ of the Kerr background.
Its components in Boyer--Lindquist coordinates are
\begin{align}
    l^\mu
    &=\frac{1}{\Delta}(r^2+a^2,\Delta,0,a),\\
    n^\mu
    &=\frac{1}{2\Sigma}(r^2+a^2,-\Delta,0,a),\\
    m^\mu
    &=\frac{1}{\sqrt{2}(r+ia\cos\theta)}
      \left(ia\sin\theta,0,1,\frac{i}{\sin\theta}\right)
      \label{m_tetrad}.
\end{align}
With indices lowered using the Kerr background metric \eqref{eq:kerr_metric},
these vectors satisfy
\begin{equation}
    l^\mu n_\mu=1,
    \qquad
    m^\mu m^*_\mu=-1,
\end{equation}
with all other inner products vanishing. The Weyl tensor of the full metric $g_{\mu\nu}$ is
\begin{equation}
\begin{aligned}
    C_{\mu\nu\rho\sigma}
    &=R_{\mu\nu\rho\sigma}\\
    &\quad-\frac12\left(
        g_{\mu\rho}R_{\sigma\nu}
        -g_{\mu\sigma}R_{\rho\nu}
        -g_{\nu\rho}R_{\sigma\mu}
        +g_{\nu\sigma}R_{\rho\mu}
    \right)\\
    &\quad+\frac{R}{6}\left(
        g_{\mu\rho}g_{\nu\sigma}
        -g_{\mu\sigma}g_{\nu\rho}
    \right),
\end{aligned}
\label{eq:weyl_tensor}
\end{equation}
where $R_{\mu\nu\rho\sigma}$, $R_{\mu\nu}$, and $R$
are the Riemann tensor, Ricci tensor, and Ricci scalar
of $g_{\mu\nu}$, respectively.
We use the following two Weyl scalars, whose linear
perturbations satisfy decoupled equations:
\begin{equation}
    \Psi_0
    =C_{\mu\nu\rho\sigma}l^\mu m^\nu l^\rho m^\sigma,
    \qquad
    \Psi_4
    =C_{\mu\nu\rho\sigma}n^\mu m^{*\nu}n^\rho m^{*\sigma}.
    \label{eq:weyl_scalars}
\end{equation}
These scalars vanish in the Kerr background when evaluated
in the Kinnersley tetrad, so their perturbative expansions
begin at first order:
\begin{equation}
    \Psi_0= \sqrt{32\pi G}\Psi_0^{(1)}+\mathcal{O}(h^2)\,,
    \qquad
    \Psi_4= \sqrt{32\pi G}\Psi_4^{(1)}+\mathcal{O}(h^2)\,.
\end{equation}
The Teukolsky variables ${}_s\psi$, with spin weight
$s=\pm2$, are defined by
\begin{equation}
    {}_{-2}\psi:=
    \left(\frac{1}{r-ia\cos\theta}\right)^{-4}
    \Psi_4^{(1)},
    \qquad
    {}_{+2}\psi:=\Psi_0^{(1)}\,.
    \label{eq:teukolsky_variables}
\end{equation}

With this rescaling, the two decoupled equations take
the common form of the source-free Teukolsky equations:
\begin{equation}
\begin{aligned}
    0={}&
    \Biggl[
        \left(
            \frac{(r^2+a^2)^2}{\Delta}
            -a^2\sin^2\theta
        \right)\partial_t^2
        +\frac{4GMar}{\Delta}\partial_t\partial_\phi\\
    &\quad+
        \left(
            \frac{a^2}{\Delta}
            -\frac{1}{\sin^2\theta}
        \right)\partial_\phi^2
        -\Delta^{-s}\partial_r
            \left(\Delta^{s+1}\partial_r\right)
        -\frac{1}{\sin\theta}\partial_\theta
            \left(\sin\theta\,\partial_\theta\right)\\
    &\quad-2s\left(
            \frac{a(r-GM)}{\Delta}
            +\frac{i\cos\theta}{\sin^2\theta}
        \right)\partial_\phi\\
    &\quad-2s\left(
            \frac{GM(r^2-a^2)}{\Delta}
            -r-ia\cos\theta
        \right)\partial_t
        +s^2\cot^2\theta-s
    \Biggr]{}_s\psi\,.
\end{aligned}
\label{eq:teukolsky}
\end{equation}
This equation admits a separated mode expansion
\begin{equation}
    {}_s\psi(t,r,\theta,\phi)
    =
    \int\mathrm{d}\omega\sum_{\ell,m}
    {}_sR_{\ell m}(r;\omega)\,
    \frac{1}{\sqrt{2\pi}}\,
    {}_sS_{\ell m}(\theta,\phi;a\omega)e^{-i\omega t}\,.
\end{equation}
Here, ${}_sR_{\ell m}(r;\omega)$ is the radial function,
and ${}_sS_{\ell m}(\theta,\phi;a\omega)$ is a
spin-weighted spheroidal harmonic with azimuthal
dependence $e^{im\phi}$.
The real parameter $\omega$ is the mode frequency,
while $\ell=2,3,\ldots$ and $m=-\ell,\ldots,\ell$
label the angular modes. Substituting this expansion into  \eqref{eq:teukolsky}
gives the angular and radial Teukolsky equations:
\begin{equation}
\begin{aligned}
    -\Biggl[
        &\frac{1}{\sin\theta}
         \frac{\mathrm{d}}{\mathrm{d}\theta}
         \left(
             \sin\theta\frac{\mathrm{d}}{\mathrm{d}\theta}
         \right)
        -\frac{(m+s\cos\theta)^2}{\sin^2\theta}
        +s
        +a\omega\left(
            -2s\cos\theta+2m-a\omega\sin^2\theta
        \right)
    \Biggr]{}_sS_{\ell m}(\theta,\phi;a\omega)
    ={}_s\lambda_{\ell m}\,
      {}_sS_{\ell m}(\theta,\phi;a\omega)\,,
\end{aligned}
\label{eq:teukolsky_angular}
\end{equation}
and
\begin{equation}
\begin{aligned}
    \Biggl[
        \Delta^{-s}\frac{\mathrm{d}}{\mathrm{d}r}
        \left(
            \Delta^{s+1}\frac{\mathrm{d}}{\mathrm{d}r}
        \right)
        +\frac{K^2-2is(r-GM)K}{\Delta}
        +4is\omega r
    \Biggr]{}_sR_{\ell m}(r;\omega)
    =
    {}_s\lambda_{\ell m}\,{}_sR_{\ell m}(r;\omega)\,,
\end{aligned}
\label{radial equation}
\end{equation}
where
\begin{equation}
    K=(r^2+a^2)\omega-am\,.
\end{equation}
The separation constant ${}_s\lambda_{\ell m}(a\omega)$
is the eigenvalue of the angular equation
\eqref{eq:teukolsky_angular}, determined by regularity
of the angular eigenfunction at the poles
$\theta=0,\pi$.
Its dependence on $a\omega$ is suppressed in the
equations above. In the Schwarzschild limit $a\to0$, it reduces to
${}_s\lambda_{\ell m}(0)=\ell(\ell+1)-s(s+1)$.
The normalization and further properties of
${}_sS_{\ell m}$ are discussed in Section \ref{sec:angular}.

\subsection{Scattering in Kerr exterior spacetime}
\label{sec:classical_radial}
We next examine the asymptotic solutions of the radial
equation \eqref{radial equation} to identify the
superradiant regime.
The condition for superradiant amplification follows from the asymptotic boundary conditions and conservation of energy flux.
We also explain how the metric perturbations are constructed by the curvature variables and introduce the amplification factor of the metric perturbations used in later sections.

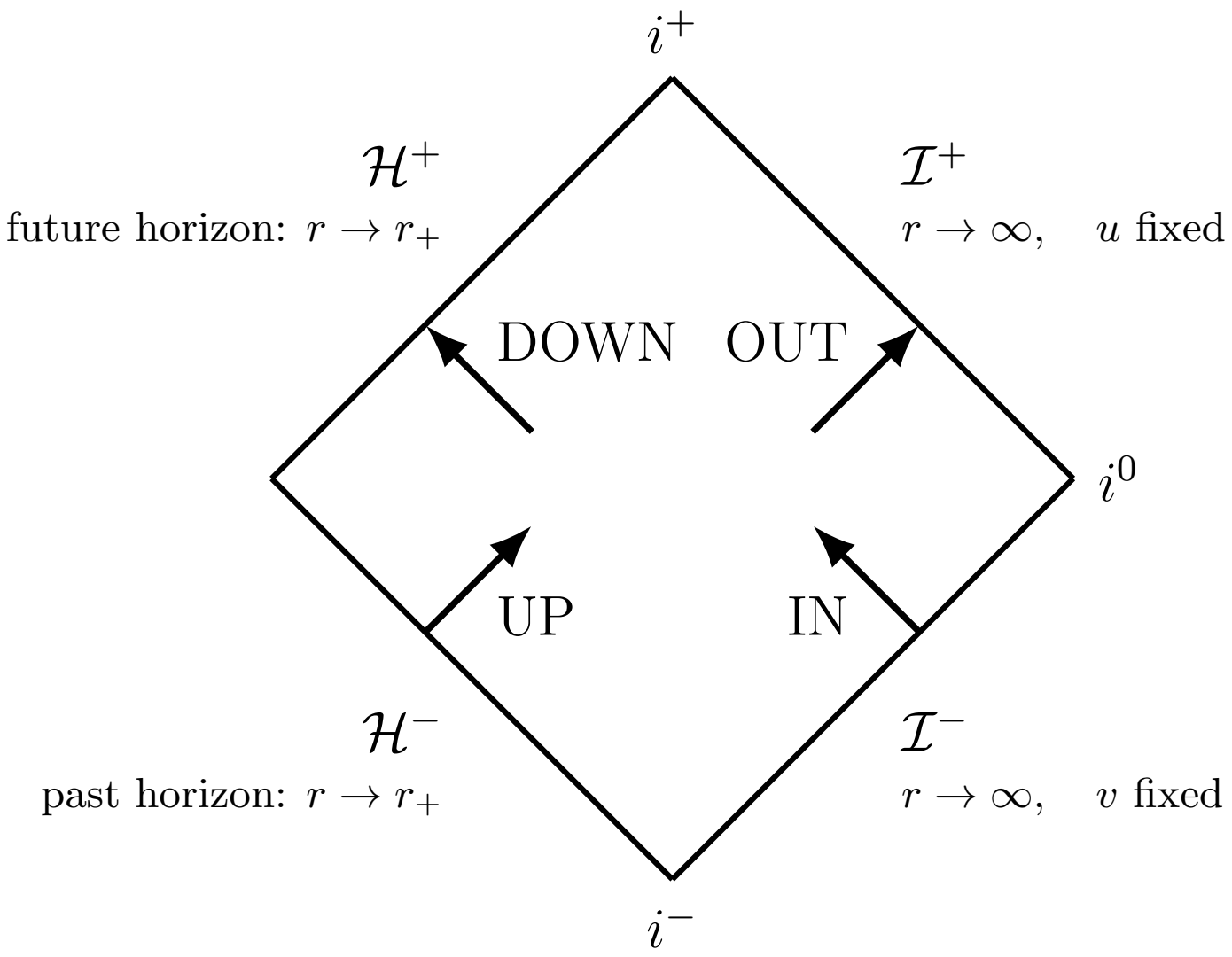
\begin{figure}[htbp]
\centering
\resizebox{0.52\linewidth}{!}{%
\begin{tikzpicture}[>=Latex, font=\large,
  past/.style={very thick,black},
  future/.style={very thick,black},
  incoming/.style={->,line width=1.4pt,black},
  outgoing/.style={->,line width=1.4pt,black}]
  \coordinate (B) at (0,-3);
  \coordinate (L) at (-3,0);
  \coordinate (R) at (3,0);
  \coordinate (T) at (0,3);

  \draw[past] (B)--(R);
  \draw[past] (L)--(B);

  \draw[future] (R)--(T);
  \draw[future] (T)--(L);

  \node[above=2pt] at (T) {$i^+$};
  \node[right=2pt] at (R) {$i^0$};
  \node[below=2pt] at (B) {$i^-$};

  \node[above right,align=left] at (1.6,1.6)
    {$\mathcal I^+$\\[-2pt]\small $r\to\infty,\quad u\ \text{fixed}$};
  \node[below right,align=left] at (1.6,-1.6)
    {$\mathcal I^-$\\[-2pt]\small $r\to\infty,\quad v\ \text{fixed}$};
  \node[above left,align=right] at (-1.6,1.6)
    {$\mathcal H^+$\\[-2pt]\small future horizon: $r\to r_+$};
  \node[below left,align=right] at (-1.6,-1.6)
    {$\mathcal H^-$\\[-2pt]\small past horizon: $r\to r_+$};

  \draw[incoming] (1.85,-1.15)--(1.05,-0.35)
    node[midway,below left] {$\mathrm{IN}$};
  \draw[incoming] (-1.85,-1.15)--(-1.05,-0.35)
    node[midway,below right] {$\mathrm{UP}$};
  \draw[outgoing] (1.05,0.35)--(1.85,1.15)
    node[midway, above left] {$\mathrm{OUT}$};
  \draw[outgoing] (-1.05,0.35)--(-1.85,1.15)
    node[midway, above right] {$\mathrm{DOWN}$};
\end{tikzpicture}%
}
\caption{Asymptotic boundaries and mode functions in the Kerr exterior.
The diamond represents the exterior region $I$ of a non-extremal
eternal Kerr spacetime, with the angular directions suppressed.
The top and bottom vertices, $i^+$ and $i^-$, represent future
and past timelike infinity, respectively. The right vertex $i^0$
represents spatial infinity, where $\mathcal I^+$ and
$\mathcal I^-$ meet in the diagram.
The arrows illustrate the boundary conditions that define the four mode functions.
IN and UP are defined by incoming data on $\mathcal I^-$ and
$\mathcal H^-$, respectively, while OUT and DOWN are defined by
outgoing data on $\mathcal I^+$ and $\mathcal H^+$, respectively.}
\label{fig:kerr-exterior-mode-channels}
\end{figure}

We consider the exterior region of a non-extremal eternal Kerr
spacetime, with $|a|<GM$. To specify the asymptotic boundary
conditions, we introduce the tortoise coordinate $r_*$ by
\begin{equation}
    \frac{\mathrm{d}r_*}{\mathrm{d}r}
    =\frac{r^2+a^2}{\Delta}\,.
    \label{eq:totoise_coordinates}
\end{equation}
The retarded and advanced time coordinates are defined by
\begin{equation}
    u=t-r_*\,,\qquad v=t+r_*\,,
    \label{eq:kerr_null_coordinates}
\end{equation}
respectively. Past and future null infinity, denoted by
$\mathcal I^-$ and $\mathcal I^+$, are approached in the limits
\begin{equation}
    \mathcal I^-:\ r\to\infty\,,\ v\ \text{fixed}\,,
    \qquad
    \mathcal I^+:\ r\to\infty\,,\ u\ \text{fixed}\,.
    \label{eq:null_infinity_limits}
\end{equation}
The roots of $\Delta=0$ give the horizon radii,
\begin{equation}
    r_\pm=GM\pm\sqrt{(GM)^2-a^2}\,,
    \label{horizon}
\end{equation}
where $r_+$ and $r_-$ are the outer and inner horizon radii,
respectively. In the exterior region, $r_*\to-\infty$ as
$r\to r_+$ and $r_*\to+\infty$ as $r\to\infty$.
The past and future branches of the outer horizon are denoted
by $\mathcal H^-$ and $\mathcal H^+$, respectively.
They are approached from the exterior as $r\to r_+$, holding
$u$ finite and fixed for $\mathcal H^-$ and $v$ finite and fixed
for $\mathcal H^+$.
These four asymptotic boundaries are illustrated in Fig.~\ref{fig:kerr-exterior-mode-channels}.

We define the four types of mode functions, labeled by
$\Lambda\in\{\mathrm{in},\mathrm{up},\mathrm{out},\mathrm{down}\}$,
by the following boundary conditions:
\begin{itemize}
    \item IN mode: incident from $\mathcal I^-$, with no
    incident component from $\mathcal H^-$;
    \item UP mode: incident from $\mathcal H^-$, with no
    incident component from $\mathcal I^-$;
    \item OUT mode: outgoing to $\mathcal I^+$, with no
    outgoing component on $\mathcal H^+$;
    \item DOWN mode: outgoing to $\mathcal H^+$, with no
    outgoing component on $\mathcal I^+$.
\end{itemize}
See Fig.~\ref{fig:kerr-exterior-mode-channels} for illustration.
These conditions specify radial solutions ${}_sR^\Lambda_{\ell m}(r;\omega)$ to \eqref{radial equation}.
The IN and UP modes are given by $s=-2$ and $s=+2$ with the following radial asymptotics:
\begin{equation}
{}_{-2}R^{\mathrm{in}}_{\ell m}(r;\omega)\sim
\begin{cases}
    {}_{-2}\mathcal T^{\mathrm{in}}_{\ell m\omega}
    \Delta^{2}e^{-i\omega_H r_*}\,,
    &r\to r_+\,,\\
    r^{-1}e^{-i\omega r_*}
    +{}_{-2}\mathcal R^{\mathrm{in}}_{\ell m\omega}
    r^{3}e^{i\omega r_*}\,,
    &r\to\infty\,,
\end{cases}
\label{def_in_mode}
\end{equation}
\begin{equation}
{}_{+2}R^{\mathrm{up}}_{\ell m}(r;\omega)\sim
\begin{cases}
    {}_{+2}\mathcal R^{\mathrm{up}}_{\ell m\omega}
    \Delta^{-2}e^{-i\omega_H r_*}+e^{i\omega_H r_*}\,,
    &r\to r_+\,,\\
    {}_{+2}\mathcal T^{\mathrm{up}}_{\ell m\omega}
    r^{-5}e^{i\omega r_*}\,,
    &r\to\infty\,.
\end{cases}
\label{def_up_mode}
\end{equation}
The OUT and DOWN solutions can be constructed by complex conjugation of the IN and UP modes with a change of spin weight for real $\omega$:
\begin{align}
    {}_{+2}R^{\mathrm{out}}_{\ell m}(r;\omega)
    &=\Delta^{-2}
    \left[{}_{-2}R^{\mathrm{in}}_{\ell m}(r;\omega)\right]^*\,,
\\
    {}_{-2}R^{\mathrm{down}}_{\ell m}(r;\omega)
    &=\Delta^{2}
    \left[{}_{+2}R^{\mathrm{up}}_{\ell m}(r;\omega)\right]^*\,.
\end{align}
Here,
\begin{equation}
    \omega_H=\omega-m\Omega_H
    \label{horizon_freq}
\end{equation}
is the frequency with respect to the horizon-generating
Killing vector $\partial_t+\Omega_H\partial_\phi$ with
\begin{equation}
    \Omega_H:=\frac{a}{r_+^2+a^2}
\end{equation}
being the angular velocity of the horizon.
The coefficients ${}_s\mathcal R^\Lambda_{\ell m\omega}$
and ${}_s\mathcal T^\Lambda_{\ell m\omega}$ are the reflection and transmission coefficients, respectively.
Their concrete expressions are determined by solving the radial equation \eqref{radial equation} with the specified boundary conditions, but play no role in identifying the condition for superradiance.

The crucial point is that the frequency $\omega_H$, defined with respect to the horizon generator $\partial_t+\Omega_H\partial_\phi$, differs from the frequency $\omega$ defined with respect to the asymptotic time generator $\partial_t$. In particular, in the regime $0<\omega<m\Omega_H$, a positive $\omega$ implies a negative horizon frequency $\omega_H$. In such a regime, the wave $e^{-i\omega t + i m\phi}=e^{-i\omega_H t + i m \phi_H}$, with $\phi_H=\phi-\Omega_H t$ being the co-rotating angle on the horizon, transmitted into the black hole carries negative energy as measured at infinity, and conservation of energy flux implies that the reflected wave is amplified. From the perspective of quantum field theory, the mismatch of the notion of positive frequency states at infinity and on the horizon implies that positive and negative frequency modes can mix after time evolution, resulting in particle production. Superradiance is then seen as particle production by the black hole, with the classical amplification corresponding to stimulated emission, which we will detail in Sec.~\ref{sec:quantization}.


Having understood the condition of superradiance, let us construct metric perturbations from the Teukolsky
variables, using the reconstruction procedure of
Refs.~\cite{Wald:1978,Chrzanowski:1975}.
For the IN and DOWN modes, we impose the ingoing radiation
gauge conditions,
\begin{equation}
    l^\nu h^{\mathrm{in/down}}_{\mu\nu}=0\,,
    \qquad
    g_{\mathrm{Kerr}}^{\mu\nu}h^{\mathrm{in/down}}_{\mu\nu}=0\,,
\end{equation}
whereas we impose the outgoing radiation
gauge conditions for the UP and OUT modes,
\begin{equation}
    n^\nu h^{\mathrm{up/out}}_{\mu\nu}=0\,,
    \qquad
    g_{\mathrm{Kerr}}^{\mu\nu}h^{\mathrm{up/out}}_{\mu\nu}=0\,.
\end{equation}
The Kerr background is invariant under the parity transformation $(\theta,\phi)\mapsto(\pi-\theta,\phi+\pi)$, and the metric perturbations can thus be naturally represented by the parity eigenstate $P=\pm 1$. For brevity, we introduce the collective label $J=(\ell,m,\omega ,P)$. Then, the IN and UP modes for the metric perturbations are given by
\begin{align}
    h^{\mathrm{in}}_{J,\mu\nu}(x)
    &=N^{\mathrm{in}}_J
    \Bigl\{
        \Theta_{\mu\nu}
        \bigl[
            {}_{+2}S_{\ell m}\,
            {}_{-2}R^{\mathrm{in}}_{\ell m}e^{-i\omega t}
        \bigr]
        +P\Theta^*_{\mu\nu}
        \bigl[
            {}_{-2}S_{\ell m}\,
            {}_{-2}R^{\mathrm{in}}_{\ell m}e^{-i\omega t}
        \bigr]
    \Bigr\}\,, 
    \label{eq:in_metric_modes}
    \\
    h^{\mathrm{up}}_{J,\mu\nu}(x)
    &=N^{\mathrm{up}}_J
    \Bigl\{
        \Upsilon_{\mu\nu}
        \bigl[
            {}_{-2}S_{\ell m}\,
            {}_{+2}R^{\mathrm{up}}_{\ell m}e^{-i\omega t}
        \bigr]
        +P\Upsilon^*_{\mu\nu}
        \bigl[
            {}_{+2}S_{\ell m}\,
            {}_{+2}R^{\mathrm{up}}_{\ell m}e^{-i\omega t}
        \bigr]
    \Bigr\}\,, 
    \label{eq:up_metric_modes}
\end{align}
with the normalization factors $N_J^{\mathrm{in/up}}$. $\Theta_{\mu\nu}$ and $\Upsilon_{\mu\nu}$ denote differential reconstruction operators in the
ingoing and outgoing radiation gauges, whose explicit forms are given in Eqs.~\eqref{eq:Theta} and
\eqref{eq:Upsilon} of Appendix~\ref{reconstruction}. The OUT and DOWN modes are obtained by replacing $\mathrm{up}\to \mathrm{out}$ and $\mathrm{in} \to \mathrm{down}$ in \eqref{eq:up_metric_modes} and \eqref{eq:in_metric_modes}, respectively. Note that the IN and OUT functions are defined for $\omega>0$ while the UP and DOWN functions are defined for $\omega_H>0$ so that they represent the positive frequency modes at the corresponding boundaries as shown in Fig.~\ref{fig:kerr-exterior-mode-channels}, and thus have positive norm for an appropriate inner product~\cite{Frolov:1998wf}. The negative frequency modes are given by their complex conjugate, having negative norm. With the canonical normalization, these mode functions satisfy the following scattering relations up to the gauge modes of the perturbations; for $\omega_H>0$,
\begin{align}
     h^{\mathrm{in}}_{J,\mu\nu}(x)
   & =
    R_J h^{\mathrm{out}}_{J,\mu\nu}(x)
      +T_J h^{\mathrm{down}}_{J,\mu\nu}(x)\,, 
      \label{eq:in-out1}\\
      h^{\mathrm{up}}_{J,\mu\nu}(x)
    &=t_J h^{\mathrm{out}}_{J,\mu\nu}(x)
      +r_J h^{\mathrm{down}}_{J,\mu\nu}(x)\,,
      \label{eq:in-out2}
\end{align}
whereas for $\omega_H<0$,
\begin{align}
    h^{\mathrm{in}}_{J,\mu\nu}(x)&=
      R_J h^{\mathrm{out}}_{J,\mu\nu}(x)
      +T_J [h^{\mathrm{down}}_{\widetilde J,\mu\nu}(x)]^*\,,
      \label{eq:in-out3}
      \\
      [h^{\mathrm{up}}_{\widetilde J,\mu\nu}(x)]^*
    &=t_J h^{\mathrm{out}}_{J,\mu\nu}(x)
      +r_J[h^{\mathrm{down}}_{\widetilde J,\mu\nu}(x)]^*\,,
      \label{eq:in-out4}
\end{align}
where $\widetilde{J}=(\ell,-m,-\omega,P)$ is introduced, and $h^{\mathrm{in/out}}_{J,\mu\nu}(x)$ and $[h^{\mathrm{up/down}}_{\widetilde{J},\mu\nu}(x)]^*$ have the same time and azimuthal dependences $e^{-i\omega t+im\phi}$. Eqs.~\eqref{eq:in-out1} and \eqref{eq:in-out2} represent the ordinary scattering process; e.g., the portion $R_J$ of the IN mode is scattered to the OUT mode and another portion $T_J$ is transmitted into the DOWN mode, absorbed into the horizon. On the other hand, eqs.~\eqref{eq:in-out3} and \eqref{eq:in-out4} mix the positive-frequency (positive-norm) modes $h^{\mathrm{in/out}}_{J,\mu\nu}(x)$ and the negative-frequency (negative-norm) modes $[h^{\mathrm{up/down}}_{\widetilde{J},\mu\nu}(x)]^*$. Therefore, once the system is quantized, there exists particle production.

The reflection and transmission coefficients satisfy the relations
\begin{equation}
\begin{gathered}
    |R_J|^2+\sigma_J|T_J|^2=1\,,
    \qquad
    |r_J|^2+\sigma_J|t_J|^2=1\,,\\
    R_Jt_J^*+\sigma_JT_Jr_J^*=0\,,
\end{gathered}
\label{RT}
\end{equation}
which also imply
\begin{equation}
    |R_J|^2=|r_J|^2\,,
    \qquad
    |T_J|^2=|t_J|^2\,.
    \label{eq:scattering_moduli}
\end{equation}
Here, $\sigma_J:={\rm sgn}(\omega_H)$ denotes the sign function, which reflects the sign of the norm of the mode functions. These coefficients are related to the coefficients in the radial solutions to the Teukolsky equations as~{\cite{Teukolsky:1974yv}}
\begin{align}
    |R_J|^2 &= \frac{|C_{\ell m\omega}|^2}{256\,\omega^8}\,\big|{}_{-2}\mathcal{R}^{\rm in}_{\ell m\omega}\big|^2 ,\\
\sigma_J |T_J|^2 &= \frac{(r_+^2+a^2)^5\,\omega_H(\omega_H^2+\kappa^2)(\omega_H^2+4\kappa^2)}{\omega^5}\,\big|{}_{-2}\mathcal{T}^{\rm in}_{\ell m\omega}\big|^2 , \\
|r_J|^2 &= \frac{|C_{\ell m\omega}|^2}{256\omega_H^2(r_+^2+a^2)^8(\omega_H^2+\kappa^2)^2(\omega_H^2+4\kappa^2)}\,\big|{}_{+2}\mathcal{R}^{\rm up}_{\ell m\omega}\big|^2 ,\\
\sigma_J |t_J|^2 &= \frac{\omega^5}{\omega_H(r_+^2+a^2)^5(\omega_H^2+\kappa^2)(\omega_H^2+4\kappa^2)}\,\big|{}_{+2}\mathcal{T}^{\rm up}_{\ell m\omega}\big|^2 \,,
\end{align}
where $C_{\ell m \omega}$ is the Teukolsky-Starobinsky constant and $\kappa =\frac{r_+-GM}{r_+^2+a^2}$ is the surface gravity.
For later convenience, we define the amplification factor as the fractional increase
in the reflected energy flux relative to the incident flux:
\begin{equation}
    Z_J\equiv|R_J|^2-1
    =\begin{cases}
    -|T_J|^2, &\omega_H>0\,, \\
        +|T_J|^2, &\omega_H<0\,.
    \end{cases}
    \label{amplification}
\end{equation}
The concrete frequency dependence of $Z_J$ is obtained by solving the radial
Teukolsky equation. For instance, the $\ell=2$ gravitational
modes in the low-frequency regime $GM\omega\ll1$ with the slow-rotation limit are given by~\cite{Brito:2015oca}:
\begin{align}
    Z_{(\ell=2,m,\omega,P)}
    &\simeq
-\frac{256}{225}G^6 M^6 \omega^5(\omega-m\Omega_H)
\,,
\label{eq:classical_amp_l2}
\end{align}
where the low-frequency limit is taken at fixed non-extremal
dimensionless spin $\chi\equiv a/(GM)$, with $|\chi|<1$. It thus scales as $Z=\mathcal{O}((GM\omega)^6)$ for $\omega > |m \Omega_H|$ and $Z=\mathcal{O}((GM\omega)^5 \chi)$ for $\omega < |m \Omega_H|$. Note that the amplification factor is independent of the parity $P$ because their moduli are determined from the same Teukolsky variables.

\subsection{Spinor representation of spheroidal harmonics}\label{sec:angular}

As shown in the preceding sections, the angular dependence of gravitational perturbations on a Kerr background is expanded in terms of spin-weighted spheroidal harmonics. The scattering problem is reduced to considering each partial-wave scattering process with the reflection and transmission coefficients. We will perform the same partial-wave decomposition in the on-shell description, where the scattering problem is described by a scattering of a graviton and a massive spinning particle. In this description, the natural building blocks of amplitudes are massless and massive spinors and amplitudes are expressed as tensors under the massive little group \(SU(2)\) of the black hole. In this subsection, we therefore construct a spinor representation of spin-weighted spheroidal harmonics in the slow-rotation expansion.

We note that the spin weight $s$ of the Teukolsky equations is a distinct notion from the helicity $h$ of massless particles. Nonetheless, they can be related at null infinity where the IN and OUT modes become locally plane waves, propagating radially inward and outward. We can construct asymptotic modes with a definite helicity \(h=\pm2\) by taking linear combinations of the two parity eigenmodes. The plane-wave expansion coefficients of a helicity $h$ mode as functions of the propagating direction $\hat{\bm{k}}$ are then proportional to ${}_{-h}S_{\ell m}(\hat{\bm{k}};a\omega) $. In this sense, the spin-weight label $s$ of the spheroidal harmonics can be related to the helicity label $h$. See Appendix~\ref{app:helicity_spheroidal} for more details.



\subsubsection{Spin-weighted spheroidal harmonics}

The spheroidal harmonics are given by eigenfunctions of the angular Teukolsky equation \eqref{eq:teukolsky_angular}. To find solutions, we split the left-hand side in \eqref{eq:teukolsky_angular} into its non-rotating part and its rotation-dependent contribution,
\begin{align}
\bigl(\mathcal 
L_{\text{non-rot}}
+a\omega\mathcal L_{\text{rot}}\bigr)
 {}_{s}S_{\ell m}(\theta,\varphi;a\omega)
 &=-{}_{s}\lambda_{\ell m}\,
 {}_{s}S_{\ell m}(\theta,\varphi;a\omega)\,,
 \label{angular equaiton}
\end{align}
with
\begin{align}
    \mathcal L_{\text{non-rot}}
 &=\frac{1}{\sin\theta}\frac{d}{d\theta}
   \left(\sin\theta\frac{d}{d\theta}\right)
   -\frac{(m+s\cos\theta)^2}{\sin^2\theta}+s\,,
\\
 \mathcal L_{\text{rot}}
 &=-2s\cos\theta+2m-a{\omega}(1-\cos^2\theta)\,.
\end{align}
We normalize the spheroidal harmonics according to
\be
\int \dd^2 \hat{\bm{k}}\, {}_s S_{\ell m}(\theta,\varphi) \,_s {S}^*_{\ell m}(\theta,\varphi) = 1\,,
\label{norm for sphe}
\ee
where $\hat{\bm{k}}=(\cos \varphi \sin \theta, \sin \varphi \sin \theta, \cos \theta)$
is a unit vector in the momentum direction and $\dd^2 \hat{\bm{k}}$
is the integration measure on the unit two-sphere.
In the non-rotating limit $a\to 0$, the spin-weighted spheroidal harmonics reduce to the spin-weighted spherical harmonics ${}_{h}Y_{\ell m}(\theta,\varphi)$, which are eigenfunctions of \(\mathcal L_{\text{non-rot}}\):
\begin{align}
    \mathcal L_{\text{non-rot}}\,{}_{s}Y_{\ell m}(\theta,\varphi)
 &=-\bigl[\ell(\ell+1)-s(s+1)\bigr]{}_{s}Y_{\ell m}(\theta,\varphi)
 \,.
 \label{non-rot}
\end{align}
Rotating corrections can be obtained by solving \eqref{angular equaiton} with $a\omega\mathcal{L}_{\rm rot}$ treated as a perturbation. Then, the spheroidal harmonics can be expanded in spin-weighted spherical harmonics as
\begin{align}\label{SdY}
 {}_{s}S_{\ell m}(\theta,\varphi;a\omega)
 &=\sum_{k=|s|}^{\infty}d_{km}(a\omega)\,{}_{s}Y_{km}(\theta,\varphi)\,,
\end{align}
where the coefficients $d_{km}$ admit an expansion in the dimensionless parameter \(a\omega\),
\begin{align}
 d_{km}(a\omega)
 &=\delta_{k\ell}+ \left(a\omega\right)d^{(1)}_{km}+\left(a\omega\right)^2d^{(2)}_{km}+\cdots.\label{eq:d}
\end{align}
The explicit expressions of the coefficients $d^{(n)}_{km}$ can be found in \cite{Kavanagh:2016idg}, for example.

The coefficients $d^{(n)}_{km}$ explicitly depend on the label $m$ and are not covariant quantities under the little group. For the construction of the spinor representation, it is convenient to encode these coefficients in a unitary operator $U$,
\begin{align}
    {}_{s}S_{\ell m}(\theta,\varphi;a\omega)=U(a\omega){}_{s}Y_{\ell m}(\theta,\varphi)
    \,,
\end{align}
with
\begin{align}
    U=1+(a\omega)U^{(1)}+(a\omega)^2U^{(2)}+\cdots\,,
\end{align}
which replaces the $m$-dependence with appropriate operators acting on ${}_s Y_{\ell m}$. This is achieved by using the ladder operators that shift $\ell$ and the angular momentum operator.

{Firstly, let us consider the auxiliary space $\{{}_sY_{\ell m}\}_{\ell\ge|m|}$, which contains the physical harmonics $\ell\geq\max(|m|,|s|)$ as a subspace
for fixed $m$ and $s$.} 
On these harmonics, we define $K_+$ and $K_-$ to raise and lower \(\ell\), respectively,\footnote{Explicit expressions for these operators are given in \cite{Shah:2015nva}.}
\begin{equation}
K_+\,{}_sY_{\ell m}=\sqrt{(\ell+1)^2-m^2}\;{}_sY_{\ell+1,m}\,,
\qquad
K_-\,{}_sY_{\ell m}=\sqrt{\ell^2-m^2}\;{}_sY_{\ell-1,m}\,.
\label{eq:Kdef}
\end{equation}
Together with the operator
\be
K_0\,{}_sY_{\ell m}=\left(\ell+\frac{1}{2}\right)\,{}_sY_{\ell m} \,,
\ee
the set of the operators \(\{K_+,K_-, K_0 \}\) satisfies the $\mathfrak{su}(1,1)$ algebra,
\begin{equation}
[K_0,K_\pm]=\pm K_\pm\,,
\qquad
[K_-,K_+]=2K_0\,,
\qquad
K_0^2-\frac{1}{2}\{K_+,K_-\}=m^2-\frac{1}{4} \,,
\label{eq:alg}
\end{equation}
with Casimir eigenvalue $m^2-\frac{1}{4}$.
The products of the ladder operators obey
\begin{equation}
K_+ K_- =\ell^2-m^2\,,\qquad K_- K_+=(\ell+1)^2-m^2 \,.
\label{eq:KK}
\end{equation}
We also introduce the angular momentum operator along the rotation axis, which commutes with $K_{\pm}$ and $K_0$ and acts as
\begin{align}
    L_z \,{}_s Y_{\ell m} = m \, {}_s Y_{\ell m}\,,
    \label{eq:Lzdef}
\end{align}

The $m$-dependence of the coefficients \(d_{km}\) originates from the explicit \(m\)-dependence in $\mathcal{L}_{\rm rot}$ and from multiplication by $\cos \theta$.
The former, say the term \(m {}_s Y_{\ell m}\) can be replaced by $L_z Y_{\ell m}$. For the $\cos\theta$ factor, the recurrence relation for spin-weighted spherical harmonics gives
\begin{align}
\cos\theta\;{}_sY_{\ell m}
&={}_s\alpha_{\ell+1}\sqrt{(\ell+1)^2-m^2}\;{}_sY_{\ell+1,m}
-\frac{ms}{\ell(\ell+1)}\;{}_sY_{\ell m}
+{}_s\alpha_{\ell}\sqrt{\ell^2-m^2}\;{}_sY_{\ell-1,m}
\nonumber \\
&=\left[ {}_s\alpha_{\ell+1}K_+
-\frac{s}{\ell(\ell+1)}L_z
+{}_s\alpha_{\ell} K_- \right]{}_sY_{\ell,m}
\,,
\label{eq:cos}
\end{align}
where the coefficients
\begin{equation}
{}_s\alpha_\ell \equiv \frac 1\ell\sqrt{\frac{\ell^2-s^2}{4\ell^2-1}}
\label{eq:ha}
\end{equation}
depend only on $\ell$ and $s$. In this way, the \(m\)-dependence of each \(d^{(n)}_{km}\) can be represented by the corresponding operators. Concretely, the spin-weighted spheroidal harmonics up to the quadratic order in \(a\omega\) are given by
\begin{align}
 {}_{s}S_{\ell m}=&\left(1
+a\omega\left[\frac{s}{\ell}\,{}_s\alpha_{\ell} K_--\frac{s}{\ell+1}\,{}_s\alpha_{\ell+1}K_+\right]\notag\right.\\
&\left.+(a\omega)^2\bigg[
\frac{\ell+1+2s^2}{2(\ell+1)(2\ell+3)}\,{}_s\alpha_{\ell+1}{}_s\alpha_{\ell+2}\,K_+^2
-\frac{\ell-2s^2}{2\ell(2\ell-1)}\,{}_s\alpha_{\ell}{}_s\alpha_{\ell-1}\,K_-^2\notag\right.\\
&\left.\qquad\quad
-\frac{s\big((\ell+1)^2-2s^2\big)}{\ell(\ell+1)^3(\ell+2)}\,{}_s\alpha_{\ell+1} L_z K_+
+\frac{s(\ell^2-2s^2)}{\ell^3(\ell^2-1)}\,{}_s\alpha_{\ell}L_z K_- \notag\right.\\
&\left.\qquad\quad
-\frac{s^2}{2}\left(\frac{{}_s\alpha_{\ell+1}^2}{(\ell+1)^2}\,K_-K_+
+\frac{{}_s\alpha_{\ell}^2}{\ell^2}\, K_+ K_-\right)\bigg]+\mathcal{O}(\left(a\omega\right)^3)
\right){}_{s}Y_{\ell m}
\,,
\label{spheroidal func}
\end{align}
where the unitary operator $U$ is solely constructed by $\ell,s,a\omega$ and the operators $K_{\pm}, L_z$.

Note that the algebra \eqref{eq:alg} cannot be closed on the physical harmonics alone.
Concretely, for $|s|>|m|$, the lowering operator $K_{-}$ lowers the lowest harmonic ${}_sY_{|s|,m}$ to ${}_sY_{|s|-1,m}$ with a nonzero coefficient, but this harmonic does not exist in physical space $\{{}_sY_{\ell m}\}_{\ell\ge\max(|m|,|s|)}$.
This issue does not affect our calculations because in the recurrence relation \eqref{eq:cos} and thus in the expansion \eqref{spheroidal func}, every term that lowers $\ell$ below $|s|$ is multiplied by ${}_s\alpha_{|s|}=0$. Alternatively, one can include ${}_s \alpha_{\ell}$ in the definition of the ladder operators to manifest it.

\subsubsection{$SU(2)$ tensors for spheroidal harmonics}
\label{sec:Stensor}


We then construct the spheroidal tensor~\cite{Chen:2023qma} in a systematic manner.
Since the spin-weighted spherical harmonics ${}_s Y_{\ell m}$ can be represented as a tensor of $SU(2)$ by using spinors~\cite{Aoude:2023fdm, Akpinar:2026oni}, our task is to find operators corresponding to $K_{\pm}$ and $L_z$ in this representation. The building blocks of our construction are the two sets of \(SU(2)\) vectors $\{\xi^I_+,\xi^I_-\}$ and $\{\alpha^I,\tilde{\alpha}_I\}$.
Here $I$ is an \(SU(2)\) index, which we raise and lower by acting from the left with the Levi-Civita symbols $\epsilon^{IJ}$ and $\epsilon_{IJ}$, respectively.
\footnote
{
For the SU(2) indices, we use
$\epsilon^{12}=-\epsilon_{12}=1$.
}
For example, $\xi_{-\,I}=\epsilon_{IJ}\xi_-^J$.
As we will show in Section~\ref{sec:Kerr3pt}, $\{\xi^I_+,\xi^I_-\}$ can be constructed from products of spinors associated with the massless and massive particles involved in the scattering process.
The vectors $\{\alpha^I,\tilde{\alpha}_I\}$ are the coherent-spin weights that encode the classical rotation, including its size and direction.
In this section, however, we leave their covariant definitions and take a specific realization in the black hole rest frame. We choose the $z$ axis along the rotation axis. The building blocks $\{\xi^I_+,\xi^I_-\}$ and $\{\alpha^I,\tilde{\alpha}_I\}$ then take the form
\begin{align}
    \xi_{-}^{I}
&=\left(
e^{i\varphi/2}\cos\frac{\theta}{2},
e^{-i\varphi/2}\sin\frac{\theta}{2}
\right)
\,, \qquad
    \xi_{+}^{I}=\left(
e^{i\varphi/2}\sin\frac{\theta}{2},
-e^{-i\varphi/2}\cos\frac{\theta}{2}
\right)
\label{eq:xi}
\end{align}
and
\begin{align}
    \alpha^I=(0,\alpha)\,, \qquad \tilde{\alpha}_I=(0,\alpha^*)
    \,,
    \label{eq:alpha}
\end{align}
where the parameter $\alpha$ is related to the spin length $a$ through $a=\frac{1}{2M}\|\alpha\|^2$, with $\|\alpha\|^2:=\alpha^I\tilde{\alpha}_I$.
Taking \eqref{eq:xi} and \eqref{eq:alpha} as given, we find the \(SU(2)\) tensors corresponding to the spin-weighted spheroidal harmonics in this rest frame.

The \(SU(2)\) tensors corresponding to the spin-weighted spherical harmonics are given by
\begin{align}
{}_s\mathcal{Y}_\ell^{I_1\cdots I_{2\ell}}
&:=
\mathcal{N}_{\ell,s}\,
\xi_-^{\{I_1}\cdots
\xi_-^{I_{\ell-s}}
\xi_+^{I_{\ell-s+1}}
\cdots
\xi_+^{I_{2\ell}\}}\,, \\
\mathcal{N}_{\ell,s}
&
:=
\sqrt{
\frac{2\ell+1}{4\pi}
\frac{(2\ell)!}
{(\ell+s)!(\ell-s)!}
}\,,
\end{align}
where $\{\cdots \}$ denotes symmetrization with unit weight.
The fully symmetric rank-\(2\ell\) tensor ${}_s\mathcal{Y}_\ell^{I_1\cdots I_{2\ell}}$ has $2\ell+1$ independent components, each corresponding to a spherical harmonic.
Explicitly,
\begin{align}
  \left[\,_s \maY_{\ell}\right]^m &:=
    \frac{1}{N_{\ell m}}
  {}_s
    {\mathcal{Y}}_{
    \ell}^{
      \overbrace{\scriptstyle 1\cdots 1}^{\ell-m}
      \overbrace{\scriptstyle 2\cdots 2}^{\ell+m}}
   = (-1)^{\ell+s} [{}_{-s} Y_{\ell m}(\theta,\varphi)]^*\,,
   \label{eq:Ycompoent} \\
 \left[\,_s \maY_{\ell}\right]_m &:=
    \frac{1}{N_{\ell m}}
  {}_s
    {\mathcal{Y}}_{
    \ell\,
      \underbrace{\scriptstyle 1\cdots 1}_{\ell-m}
      \underbrace{\scriptstyle 2\cdots 2}_{\ell+m}}
   = {}_s Y_{\ell m}(\theta,\varphi)
   \,,
\end{align}
where
the normalization factor $N_{\ell m}$ is defined as 
\be
N_{\ell m}
=\sqrt{\frac{(\ell+m)!(\ell-m)!}{(2\ell)!}}\,.
\ee
The notation $[\cdots]^m$ and $[\cdots ]_m$ denotes extraction of the corresponding component of a symmetric tensor divided by the normalization factor $N_{\ell m}$.
This factor is chosen so that
\begin{align}
    {}_{s'}\maY_{\ell\,I_1\cdots I_{2\ell}}(\theta',\varphi'){}_s \maY_{\ell}^{I_1\cdots I_{2\ell}}(\theta,\varphi)=(-1)^{\ell+s}\sum_{m=-\ell}^{\ell} {}_{s'}Y_{\ell m}(\theta',\varphi')  [{}_{-s} Y_{\ell m}(\theta,\varphi)]^*
    \,,\label{norm_Y}
\end{align}
meaning that contraction over the \(SU(2)\) indices corresponds to summation over \(m\).
For later use, we define the conjugate spherical tensor by
${}_s \tilde{\maY}_{\ell}^{I_1\cdots I_{2\ell}}:=(-1)^{\ell+s} {}_s \maY_{\ell}^{I_1\cdots I_{2\ell}}$.
For real kinematics, it satisfies
${}_s \tilde{\maY}_{\ell\,I_1\cdots I_{2\ell}}= ( {}_{-s} \maY_{\ell}^{I_1\cdots I_{2\ell}})^*$.
With this definition, the sign factor on the right-hand side of \eqref{norm_Y} cancels for $s'=-s$, and we obtain
\begin{align}
    {}_{-s}\tilde{\maY}_{\ell\,I_1\cdots I_{2\ell}}(\theta',\varphi'){}_s \maY_{\ell}^{I_1\cdots I_{2\ell}}(\theta,\varphi)=\sum_{m=-\ell}^{\ell} {}_{-s}Y_{\ell m}(\theta',\varphi')  [{}_{-s} Y_{\ell m}(\theta,\varphi)]^*
    \,.
\end{align}

For a symmetric rank-\(2\ell\) tensor $\mathcal{T}_{I_1\cdots I_{2\ell}}$, we use $\{\alpha^I,\tilde{\alpha}_I\}$ to define the tensor operators $\bm{\Lambda}_{\pm}$ and $\Mop$ by
\begin{align}
(\Lp \mathcal{T})_{I_1\cdots I_{2\ell+2}}
&:=-\frac{\sqrt{2(\ell+1)(2\ell+1)}}{\|\alpha\|^2}\;
\mathcal{T}_{\{I_1\cdots I_{2\ell}}\ta_{I_{2\ell+1}}\alpha_{I_{2\ell+2}\}}\,, 
\label{eq:Lpdef}\\
(\Lm \mathcal{T})_{I_1\cdots I_{2\ell-2}}
&:=\frac{\sqrt{2\ell(2\ell-1)}}{\|\alpha\|^2}\;
\mathcal{T}_{I_1\cdots I_{2\ell-2} J_1 J_2}\ta^{J_1}\alpha^{J_2}
\label{eq:Lmdef}
\,,
\\
(\Mop \mathcal{T})_{I_1\cdots I_{2\ell}}
&:=\ell \;\mathcal{J}_{\{I_1}{}^{J} \mathcal{T}_{I_2\cdots I_{2\ell}\}J}\,,
\qquad
\mathcal{J}_I{}^J:=\frac{1}{\|\alpha\|^2}\big(\ta_I\alpha^J+\alpha_I\ta^J\big)
\,.
\label{eq:Mdef}
\end{align}
The operators $\bm{\Lambda}_+$ and $\bm{\Lambda}_-$ raise and lower the tensor rank by two, respectively, and $\Mop$ preserves the rank.
Their actions can be seen explicitly by evaluating individual components,
\begin{align}
    \big[\Lp \,{}_s\maY_{\ell-1} \big]_m&=\sqrt{\ell^2-m^2}\;\big[{}_s\maY_{\ell-1}\big]_m = K_-\, {}_s Y_{\ell m}\,,\\
\big[\Lm \,{}_s\maY_{\ell+1}\big]_m&=\sqrt{(\ell+1)^2-m^2}\;\big[{}_s\maY_{\ell+1}\big]_m = K_+ \, {}_s Y_{\ell m}\,,\\
\big[\Mop \,{}_s\maY_{\ell} \big]_m&=m\,\big[{}_s\maY_{\ell}\big]_m = L_z \, {}_s Y_{\ell m}
\,.
\end{align}
Each left-hand side extracts a component of the rank-\(2\ell\) tensor obtained by applying $\bm{\Lambda}_{\pm}$ or $\Mop$.
The result equals the corresponding component of the input tensor multiplied by an \(m\)-dependent factor.
For the spherical tensor ${}_s \maY_{\ell}$, these actions correspond to those of the ladder and orbital angular momentum operators defined in \eqref{eq:Kdef} and \eqref{eq:Lzdef}.
Products of two or more operators can be evaluated by successive application. For example,
\begin{align}
    \big[\Lp^2 \,{}_s\maY_{\ell-2} \big]_m&=\sqrt{\ell^2-m^2}\big[ \Lp \, {}_s \maY_{\ell-2} \big]_m
    = \sqrt{(\ell^2-m^2)((\ell-1)^2-m^2)}\,\big[{}_s \maY_{\ell-2} \big]_m = K_-^2 \,{}_s Y_{\ell m}
    \,.
\end{align}
In particular, the tensor counterparts of \eqref{eq:KK} are
\begin{equation}
\Lp\Lm=\ell^2-\Mop^2\,,\qquad \Lm\Lp=(\ell+1)^2-\Mop^2 \,,
\label{eq:LL}
\end{equation}
The two representations of the spherical harmonics are therefore related by
\begin{align}
    \bm{\Lambda}_{a} \,{}_s \maY_{\ell-a}\leftrightarrow K_{-a} \,{}_s Y_{\ell m}  \,, \qquad  \Mop  \,{}_s \maY_{\ell } \leftrightarrow L_z \,{}_s Y_{\ell m}
    \,,\qquad 
    {\Lambda_a\Lambda_b\,{}_s\mathcal{Y}_{\ell-a-b}
\quad\leftrightarrow\quad
K_{-b}K_{-a}\,{}_sY_{\ell m}}
    \label{eq:dictionary}
\end{align}
where the labels $a,b$ mean $a,b=\pm$. The correspondence extends to products of more operators.
The subscripts of $\bm{\Lambda}_{\pm}$ and $K_{\mp}$ have opposite signs.
The operators $\bm{\Lambda}_{+}$ and $\bm{\Lambda}_{-}$ raise and lower the rank of the tensor, respectively, while the corresponding operators $K_-$ and $K_+$ lower and raise the degree of the spherical harmonic.
To form a linear combination of tensors, their ranks must agree after applying $\bm{\Lambda}_{\pm}$.
For example, the tensor corresponding to the recurrence relation \eqref{eq:cos} is
\begin{align}
 {}_s\alpha_{\ell+1}\Lm \,{}_s \maY_{\ell+1}
-\frac{s}{\ell(\ell+1)} \Mop \,{}_s \maY_{\ell}
+{}_s\alpha_{\ell} \Lp \,{}_s \maY_{\ell-1}
\,,
\end{align}
whose $2\ell+1$ independent components correspond to $\cos \theta\,{}_s Y_{\ell m}$.
We have suppressed the \(SU(2)\) indices for clarity.
As the third correspondence in \eqref{eq:dictionary} shows, the order of the operators is reversed when translating a product of $\bm{\Lambda}_{\pm}$ into a product of $K_{\mp}$.

With the help of these tensor operators, it is straightforward to construct the \(SU(2)\) tensor {${}_{s}\cS_{\ell\,I_1\cdots I_{2\ell}}$} corresponding to the spin-weighted spheroidal harmonics in the black-hole rest frame.
Following \eqref{eq:dictionary}, we replace the operators $K_{\pm},L_z$ in \eqref{spheroidal func} by $\bm{\Lambda}_{\mp},\Mop$.
With the $SU(2)$ indices suppressed for brevity, the resulting tensor through quadratic order in \(a\omega\) is
\begin{align}
 {}_{s}\cS_{\ell}=& {}_s \maY_{\ell}
+a\omega\left[\frac{s}{\ell}\,{}_s\alpha_{\ell} \Lp {}_s \maY_{\ell-1}-\frac{s}{\ell+1}\,{}_s\alpha_{\ell+1} \Lm {}_s \maY_{\ell+1}\right]
\notag \\
&+(a\omega)^2\bigg[
\frac{\ell+1+2s^2}{2(\ell+1)(2\ell+3)}\,{}_s\alpha_{\ell+1}{}_s\alpha_{\ell+2}\,\Lm^2 {}_s \maY_{\ell+2}
-\frac{\ell-2s^2}{2\ell(2\ell-1)}\,{}_s\alpha_{\ell}{}_s\alpha_{\ell-1}\, \Lp^2 {}_s \maY_{\ell-2}\notag\\
&\qquad\quad
-\frac{s\big((\ell+1)^2-2s^2\big)}{\ell(\ell+1)^3(\ell+2)}\,{}_s\alpha_{\ell+1} \Mop \Lm {}_s \maY_{\ell+1}
+\frac{s(\ell^2-2s^2)}{\ell^3(\ell^2-1)}\,{}_s\alpha_{\ell}\Mop \Lp {}_s \maY_{\ell-1} \notag
\\
&\qquad\quad
-\frac{s^2}{2}\left(\frac{{}_s\alpha_{\ell+1}^2}{(\ell+1)^2} {\Lm \Lp}  {}_s \maY_{\ell}
+\frac{{}_s\alpha_{\ell}^2}{\ell^2} {\Lp \Lm} {}_s \maY_{\ell} \right)
\bigg]+\mathcal{O}(\left(a\omega\right)^3)
\,.
\label{spheroidal_tensor}
\end{align}
{By construction, the lower components of \eqref{spheroidal_tensor} reproduce the spheroidal harmonics, $[{}_s\mathcal{S}_\ell(a\omega)]_m={}_sS_{\ell m}(a\omega)$. The upper components, however, are not simply related to ${}_{-s}S_{\ell m}(a\omega)$ by \eqref{eq:Ycompoent}. The sign factor $(-1)^{\ell+s}$ in \eqref{eq:Ycompoent} depends on $\ell$, while the spheroidal tensor mixes spherical tensors with different $\ell$. Using $[\mathcal{T}]^m=(-1)^{\ell+m}[\mathcal{T}]_{-m}$ for a symmetric tensor of rank $2\ell$, together with ${}_sS_{\ell,-m}(a\omega)=(-1)^{m+s}[{}_{-s}S_{\ell m}(-a\omega)]^*$, we find
\begin{align}
    [{}_s\mathcal{S}_\ell(a\omega)]^m=(-1)^{\ell+s}\,[{}_{-s}S_{\ell m}(-a\omega)]^*\,.
    \label{eq:S_upper}
\end{align}
This must be taken into account when the spheroidal tensor is used to construct the three-point amplitudes below.}

Although we have derived \eqref{spheroidal_tensor} from the specific realization \eqref{eq:xi} and \eqref{eq:alpha} in the black-hole rest frame with the $z$ axis along the rotation axis, the tensor \eqref{spheroidal_tensor} is built from the $SU(2)$ vectors $\xi^I_{\pm}, \alpha^I$, and $\tilde{\alpha}_I$ with the coefficients depending only on $\ell, s,$ and $a\omega$. It can be used for a generic Lorentz frame with arbitrary orientation of the rotation axis once $\xi^I_{\pm}$ are defined covariantly by spinor products and $\alpha^I$ by the spin coherent states, together with writing $a \omega$ in a covariant form. The spheroidal tensor ${}_s \mathcal{S}_{\ell}$ will thus be a key ingredient to construct three-point amplitudes describing absorption and emission of Kerr black holes. 



\section{Three-point amplitudes for Kerr absorption and emission}\label{sec:Kerr3pt}
In this section, we construct scattering amplitudes for the absorption and emission of partial waves of a massless bosonic field by a Kerr black hole. A key difference from the absorption/emission process by a Schwarzschild black hole is the existence of two distinct spin labels: the one associated with the spin of the black hole and the other with the angular momentum of the massless particles. The former scales as $\mathcal{O}(\hbar^{-1})$ in the classical limit to describe a macroscopic rotation of the classical object, while the latter scales as $\mathcal{O}(\hbar^0)$. The idea of \cite{Chen:2023qma} is to use the coherent spin for the former while leaving uncontracted little group indices to describe the latter. It would nonetheless require additional examination of how this distinction arises because in the amplitudes, the little group indices are associated with the massive particles, and they can be linked to the angular momentum of massless particles only after using the conservation law of angular momentum. 
Following \cite{Akpinar:2026oni}, we revisit partial-wave absorption from the perspective that a classical black hole is represented by a superposition of microscopic spin states.
Note that emission processes can be regarded as absorption of negative-frequency states. Hence, while we will only focus on absorption in this section for simplicity of explanation, the results can be readily extended to emission processes as well.

\subsection{On-shell descriptions of black holes}

In the on-shell approach, a black hole is represented by a family of on-shell one-particle states.
These states are labeled by the momentum \(p\), which satisfies the on-shell condition \(p^2=M^2\), the \(SU(2)\) little-group indices \(\{I_{2s}\}=\{I_1\cdots I_{2s}\}\) associated with spin \(s=0,1/2,1,\cdots\), and the microscopic label \(v\).
Hereinafter, we use $s$ for the spin label of massive particles, rather than the spin-weight label; no confusion arises because we will use the helicity label $h$ to specify the spheroidal harmonics and the spin weight will not appear in the following. 
The label \(v\) distinguishes the internal microstates of a black hole with the same mass and spin. 
The completeness relation for a single black hole is
\begin{align}
    \hat{1}_{\text{BH}} = \sum_{s,v} \int \dd M^2 \int \dd \Phi(p) \, 
    | p, \{I_{2s}\} ,v \rangle \langle p, \{I_{2s}\},v |\,,
    \label{eq:BH_completeness}
\end{align}
where $\dd \Phi(p) = \hd^4p \, \hdelta^{(+)}(p^2-M^2)$ is the on-shell integration measure.\footnote{Since we consider states with continuous masses, one must include a spectral density $\rho_{s,v}(M^2)$ with the mass dimension $-2$ in the completeness relation \eqref{eq:BH_completeness} for canonically normalized states. It always appears together with the sum over $v$, and the individual $\rho_{s,v}$ plays no role in the following since we are interested in observables insensitive to detailed realizations of microstates. We thus absorb $\rho_{s,v}$ into the summation symbol of $v$ for simplicity of notation, i.e., $\sum_{s,v}\int \dd M^2$ stands for $\sum_s\sum_v\int \dd M^2\,\rho_{s,v}(M^2)$.}
{We assume that the \(S\)-matrix elements for transitions with the same macroscopic labels but with different microscopic labels have a common modulus across microstates~\cite{Akpinar:2026oni}. This is motivated by implementing properties similar to those of a microcanonical ensemble into the $S$-matrix elements. Under this assumption, transition probabilities into black holes with the same macroscopic data but with different microscopic labels are equal, so that the final black holes are distributed with equal probability as in a microcanonical ensemble.
On the other hand, the dependence on the microscopic labels can enter through the phase,}
\begin{align}
    \bra p',\{J_{2s'}\},v'|\hat{S}|p,\{I_{2s}\},v;k,h,j\ket = e^{i \theta^{a}_{v,v'}}\bra p', \{J_{2s'}\}|\hat{S}|p, \{I_{2s}\};k,h,j\ket
    \,, \label{eq:equal_modulus}
\end{align}
where $|p, \{I_{2s}\}\ket$ and $|p', \{J_{2s'}\} \rangle$ are representative states with the corresponding masses and spins.
The state $|k,h,j \ket$ describes a massless particle with momentum $k$ and helicity $h$.
The additional label $j$ distinguishes the unequal-mass amplitude structures and will be explained in the next subsection.
The phase $\theta$ may depend on both the microscopic labels \(v,v'\) and the macroscopic labels \(a=(s,s',h,j)\).
The correlations among these phases play a role in recovering the macroscopic symmetries and statistical properties of the object~\cite{Akpinar:2026oni}.

Since the dynamics of a macroscopic object are insensitive to the details of its initial microscopic composition, we henceforth use the representative black-hole state $|p,\{ I_{2s}\} \rangle$, suppressing the microscopic label \(v\) for the in state.\footnote{
  Insensitivity to the initial microscopic state can arise when the relative phases of transitions from distinct initial microstates are uncorrelated across the unresolved final microstates~\cite{Akpinar:2026oni}.
  This assumption is reminiscent of the eigenstate thermalization hypothesis~\cite{Deutsch:1991msp, Srednicki:1994mfb, Srednicki:1999bhx, Rigol:2012yjf, Deutsch:2018ulr}.
  Correlations between amplitudes with different macroscopic labels $a=(s_1,s_2,h,j)$ may still be present, on the other hand.
  As we show below, correlations between contributions with different values of $j$ enter the description of a rotating object.}
By superposing these representative states of discrete spin, we construct a coherent spin state suited to describing classical rotation~\cite{Aoude:2021oqj},
\begin{align}
| p,\alpha \rangle 
     &\equiv \text{e}^{-\frac{1}{2}\| \alpha\|^2}\sum_{2s}\frac{\alpha^{\{I_{2s}\}}}{\sqrt{(2s)!}}
    | p,\{I_{2s}\} \rangle\,, 
    \label{eq:coherent_spin} \\
    \|\alpha \|^2 &\equiv \tilde{\alpha}_I \alpha^I\,, \quad
    \tilde{\alpha}_I \equiv (\alpha^I)^*\,, \quad \alpha^{\{I_{2s}\} } \equiv \alpha^{\{ I_1} \cdots \alpha^{I_{2s}\}}
    \,.
\end{align}
The magnitude of the classical spin and the direction of the rotation axis are encoded in the expectation value of the Pauli--Lubanski pseudovector.
Using the massive spinor-helicity formalism~\cite{Arkani-Hamed:2017jhn}, we write the spin vector as
\begin{align}
    S^\mu 
&\equiv \langle p, \tilde{\alpha} | \hat{S}^\mu | p, \alpha \rangle 
= \frac{1}{2} \tilde{\alpha}_I [\sigma_p^\mu]^I_{\phantom{I}J} \alpha^J \,, 
\label{eq:spin_vector}
\\
[\sigma_p^\mu]^I_{\phantom{I}J} &\equiv \frac{1}{2M} \left( \langle p^I | \sigma^\mu | p_J ] + [ p^I | \bar{\sigma}^\mu | p_J \rangle \right)\,.
\end{align}
Here $|p^I\rangle$ and $|p^I]$ are massive spinors associated with the on-shell momentum \(p\).
We use $\sigma^{\mu}=(\bm{1},\sigma^i)$ and $\bar{\sigma}^{\mu}=(\bm{1},-\sigma^i)$, where \(\sigma^i\) are the Pauli matrices.
For explicit calculations, we adopt the following representation of the massive spinors,
\begin{align}
|{p^{I}}\ket
&=\sqrt{M}\,e^{-\frac{\lambda}{2}(\bm{n}\cdot\bm{\sigma})}\,,
\qquad
\lvert p^{I}]
=\sqrt{M}\,e^{+\frac{\lambda}{2}(\bm{n}\cdot\bm{\sigma})}\,.
\label{eq:massive_sp}
\end{align}
The on-shell momentum is parametrized by \(p^\mu=(M\cosh\lambda,M\sinh\lambda\,\boldsymbol n)\), where
\(\lambda\) is the rapidity and \(\boldsymbol n\) is the spatial unit vector
along the boost direction. In terms of its polar and azimuthal angles
\((\theta,\varphi)\), it is given by
\begin{equation}
    \boldsymbol n
    = \bigl(\sin\theta\cos\varphi,\,
             \sin\theta\sin\varphi,\,
             \cos\theta\bigr)\,,
    \qquad
    \boldsymbol n\cdot\boldsymbol n=1\,.
\end{equation}
In the rest frame of the massive particle, $\lambda=0$, and the choice of components in \eqref{eq:alpha} gives
\begin{align}
    S^{\mu}=\left( 0,0,0, \frac{1}{2} \| \alpha \|^2 \right)
    \,,
\end{align}
which corresponds to rotation about the $z$ axis with spin length $a=\frac{1}{2M}\|\alpha \|^2$.
In the classical limit $\hbar \to 0$, keeping the classical spin vector
$S^{\mu}=\frac{\hbar}{2} \tilde{\alpha}_I [\sigma_p^\mu]^I_{\phantom{I}J} \alpha^J = \mathcal{O}(\hbar^0)$
finite and nonzero requires the coherent spin parameters as $\alpha^I,\tilde{\alpha}_I = \mathcal{O}(\hbar^{-1/2})$, with dominant contributions to \eqref{eq:coherent_spin} coming from large spins $s=\mathcal{O}(\hbar^{-1})$.
Thus, describing a finite classical spin requires the large-spin limit.
Within this construction, the same coherent spin states provide the starting point for describing both classically non-rotating and rotating objects.
A classically non-rotating object should be recovered as the leading contribution $\mathcal{O}(S^0)$ in an expansion about small classical spin of a rotating object.
Corrections due to classical rotation will enter at higher orders in the classical-spin expansion.

\subsection{Probabilities for generic spinning absorption}

In this subsection, we compute the probability that a massive particle
$|p_1,\alpha\rangle$ representing a black hole absorbs a massless particle
$|k,h\rangle$ and makes a transition to another black-hole state
$|p_X,J_{2s_X}\rangle$, which we call $X$. For this purpose, it is convenient to compute the
off-diagonal matrix element
\begin{align}
    i\langle p_1',\alpha;k',h' |\hat{S}^{\dagger} \hat{1}_{\rm BH} \hat{S}|p_1,\alpha;k,h \rangle = \text{Disc}_X\mathcal{A}_{1'\leftarrow1}^{-h',h} \hdelta^{(4)}(p_1+k-p_1'-k')
    \,.
    \label{eq:disc_def}
\end{align}
This matrix element is related to the discontinuity of the four-point
amplitude for $1,k\to 1',k'$ across the cut through the single internal
black-hole states $|p_X,J_{2s_X}\rangle$. We therefore refer to this quantity
as the discontinuity. In the all-ingoing convention adopted in the
spinor-helicity formalism, the outgoing massless particle enters
$\mathcal{A}_{1'\leftarrow 1}$ with its helicity reversed.

We define the spheroidal
wave state in the rest frame of black hole 1 before absorption as
\begin{align}
    |\omega,\ell,m,h \rangle=\frac{\sqrt{2\omega}}{4\pi}\int \dd^2 \hat{\bm{k}} {}_{-h}S_{\ell,m}(\hat{\bm{k}})|k,h\rangle
    \,.
    \label{spherical_wave_state}
\end{align}
Using the discontinuity in \eqref{eq:disc_def}, we obtain the partial-wave
absorption probability for a spheroidal wave ,
\footnote{
  Here we work in the rest frame of black hole 1 before absorption and
  neglect relative corrections of order $\mathcal{O}(\frac{\omega}{M_1})$.
  One may also work in the center-of-momentum frame, which is the rest
  frame of black hole X after absorption. If the spheroidal wave state in
  \eqref{spherical_wave_state} is defined in that frame, one obtains
  \eqref{abs_prob} with \(M_1\) replaced by \(M_X\), without making this
  approximation. The effect of this choice of frame on the observables is
  of order \(\mathcal{O}(\hbar)\) and is beyond the leading classical order.
  We choose the rest frame of black hole 1 before absorption to use the
  same frame as in Section~\ref{two_body_obs}.
}
\begin{align}
    P^{\rm abs}_{\ell,m,h} \simeq \frac{\omega}{8\pi M_1}\int \dd^2 \hat{\bm{k}} \dd^2 \hat{\bm{k}}' {}_{-h}S^*_{\ell,m}(\hat{\bm{k}}') {}_{-h} S_{\ell,m}(\hat{\bm{k}}) \frac{\text{Disc}_X \mathcal{A}_{1'\leftarrow1}^{-h,h}}{2\pi i}
    \,.
    \label{abs_prob}
\end{align}
To reproduce the angular structure of a Kerr black hole, we seek
three-point amplitudes whose discontinuity admits the following expansion
in spheroidal harmonics in the rest frame of black hole 1:
\begin{align}
    \frac{\text{Disc}_X \mathcal{A}_{1'\leftarrow1}^{-h,h}}{2\pi i} = \sum_{\ell,m} \varrho^{(\ell,m)}_{-h,h} (\omega,a)\,{}_{-h}S_{\ell,m}(\hat{\bm{k}}') {}_{-h} S^*_{\ell,m}(\hat{\bm{k}})
    \,.
    \label{eq:Disc_S}
\end{align}
The discontinuity is positive semidefinite provided that the spectral $\varrho^{(\ell,m)}_{-h,h}$ is non-negative. 
We determine the spectrum $\varrho^{(\ell,m)}_{-h,h}$ by matching to the radial
Teukolsky equation in Section~\ref{sec:quantization}. In this section, we
construct the angular structure
${}_{-h}S_{\ell,m} {}_{-h} S^*_{\ell,m}$ from on-shell amplitudes.
Note that the notion of the discontinuity applies to the helicity-reversing process $h'=-h$. However, the absorptive part of the helicity-reversing process vanishes, as we will discuss in Section~\ref{sec:quantization}. Thus, we only focus on the helicity-conserving sector $h'=h$ in the following.

We next express the discontinuity
\(\text{Disc}_X \mathcal{A}_{1'\leftarrow1}^{-h,h}\) in terms of on-shell
three-point amplitudes. We write the on-shell amplitude for $1,k \to X$
between states of definite spin as
\(\mathcal{A}_{\{I_{2s_1}\}}{}^{\{J_{2s_X}\}}\), where \(I\) and \(J\) are
the $SU(2)$ little-group indices of massive particles 1 and X, respectively.
We denote its conjugate amplitude by
$\tilde{\mathcal{A}}^{\{I_{2s_1}\}}{}_{\{J_{2s_X}\}}$, with
$\tilde{\mathcal{A}}^{\{I_{2s_1}\}}{}_{\{J_{2s_X}\}}=[\mathcal{A}_{\{I_{2s_1}\}}{}^{\{J_{2s_X}\}}]^*$
for real momenta. A complete classification of on-shell three-point
amplitudes involving two massive particles of unequal masses and one
massless particle is given in
Refs.~\cite{Arkani-Hamed:2017jhn, Akpinar:2026oni}.
In the all-ingoing spinor-helicity convention, useful building blocks are
\begin{align}
\xi_-^I
&\equiv
\frac{\langle k p_1^I\rangle}
{\sqrt{M_X^2-M_1^2}}\,, \qquad
\xi_+^I
\equiv
-\frac{[k p_1^I]}
{\sqrt{M_X^2-M_1^2}}\,, \label{xi-2}
\\
\xi_-^J
&\equiv
\frac{\langle k p_X^J\rangle}
{\sqrt{M_X^2-M_1^2}}\,, \qquad
\xi_+^J
\equiv
\frac{[k p_X^J]}
{\sqrt{M_X^2-M_1^2}}
\,, \label{xi+2}
\end{align}
and
\begin{align}
{}_h\mathcal{Y}_j^{A_1\cdots A_{2j}}
&\equiv
\mathcal{N}_{j,h}\,
\xi_-^{\{A_1}\cdots
\xi_-^{A_{j-h}}
\xi_+^{A_{j-h+1}}
\cdots
\xi_+^{A_{2j}\}}\,,
\\
\mathcal{E}^{IJ}
&\equiv
\xi_+^I \xi_-^J
-
\xi_+^J \xi_-^I \,.
\end{align}
Here, $A$ stands for either $I$ or $J$, and we assume \(M_X > M_1\)
for absorption. Using \eqref{eq:massive_sp} for the massive spinors and
choosing the massless spinors as
\begin{align}
\lvert k\rangle
&=\sqrt{2\omega}
\begin{pmatrix}
-e^{-i\varphi/2}\sin\frac{\theta}{2}\\
e^{i\varphi/2}\cos\frac{\theta}{2}
\end{pmatrix},
\quad
\lvert k]
=\sqrt{2\omega}
\begin{pmatrix}
e^{-i\varphi/2}\cos\frac{\theta}{2}\\
e^{i\varphi/2}\sin\frac{\theta}{2}
\end{pmatrix},
\end{align}
we obtain the component expressions for $\xi^I_{\pm}$ and $\xi^J_{\pm}$
given in \eqref{eq:xi} in the rest frame of black hole 1. The tensors ${}_h\mathcal{Y}_j^{A_1\cdots A_{2j}}$ and
$\mathcal{E}^{IJ}$ agree with the spherical tensor and the Levi-Civita
tensor, respectively. In particular,
\begin{align}
    \mathcal{E}_I{}^J:=\epsilon_{II'}\mathcal{E}^{I'J}=\delta_I{}^J\,.
\end{align}
Using \(\mathcal{E}\) and \(\maY\), we organize the general three-point
amplitude by the angular-momentum label \(j\) of the spherical tensor:
\begin{align}
\mathcal{A}_{\{I_{2s_1}\}}{}^{\{J_{2s_X}\}}
=
\sum_{j=|s_1-s_X|}^{s_1+s_X} e^{i\theta^a_{v_X}}g_a
\mathcal{A}^{(j)}_{\{I_{2s_1}\}}{}^{\{J_{2s_X}\}} \,,
\end{align}
where
\begin{align}
\mathcal{A}^{(j)}_{\{I_{2s_1}\}}{}^{\{J_{2s_X}\}}
&\equiv
{}_h\mathcal{Y}_{\{I_1\cdots I_{j-\Delta s}}{}^{\{J_1\cdots J_{j+\Delta s}}\,
\mathcal{E}_{I_{j-\Delta s+1}}{}^{J_{j+\Delta s+1}}
\cdots
\mathcal{E}_{I_{2s_1}\}}{}^{J_{2s_X}\}}
\,,
\label{three point amplitude}
\end{align}
and $\Delta s:=s_X-s_1$. As before, $a=(s_1,s_X,h,j)$ collects the
macroscopic labels. The tensor structure in \eqref{three point amplitude}
is the unique one for the transition from spin \(s_1\) to spin \(s_X\)
by absorption of a spherical wave of angular momentum \(j\). Angular
momentum conservation requires $|s_1-s_X|\leq j \leq s_1+s_X$.
In \eqref{three point amplitude}, the spherical tensor
${}_h\mathcal{Y}_j^{A_1\cdots A_{2j}}$ carries the angular dependence,
and the factors of $\mathcal{E}_I{}^J$ contract the remaining indices.
This decomposition lets us describe absorption for arbitrary spin states
systematically and disentangle the angular momentum $j$ from the spins of the black holes through the kinematic structure of amplitudes.

Expanding the coherent state $|p_1,\alpha \rangle$ in terms of definite
spin states gives the discontinuity
\begin{align}
\frac{\text{Disc}_X \mathcal{A}_{1'\leftarrow1}^{-h,h}}{2\pi i}
&=e^{-\|{\alpha} \|^{2}}
\sum_{s_{1},s'_{1},s_{X},v_X}
\frac{1}{\sqrt{(2s_{1})!(2s'_{1})!}}\,
\tilde{\alpha}_{\{I'_{2s'_{1}}\}}
\tilde{\mathcal{A}}^{\{I'_{2s'_{1}}\}}{}_{\{J_{2s_{X}}\}}
\mathcal{A}_{\{I_{2s_{1}}\}}{}^{\{J_{2s_{X}}\}}
\alpha^{\{I_{2s_{1}}\}}
\nonumber \\
&= e^{-\|\alpha \|^2} \sum_{s_1,s_X,j} \frac{\rho_a}{(2s_1)!}
    \tilde{\alpha}_{\{I'_{2s_{1}}\}}
\tilde{\mathcal{A}}_{(j)}^{\{I'_{2s_{1}}\}}{}_{\{J_{2s_{X}}\}}
\mathcal{A}_{\{I_{2s_{1}}\}}^{(j)}{}^{\{J_{2s_{X}}\}}
\alpha^{\{I_{2s_{1}}\}}
+\text{(non-universal parts)}
\,.
\label{eq:disc}
\end{align}
The first term on the second line is the universal diagonal contribution,
for which $1$ and $1'$ carry the same macroscopic labels. Using \eqref{eq:equal_modulus} the spectrum
$\rho_a$ is given by
\begin{align}
    \rho_a:= \sum_{v_X} [e^{i\theta_{v_X}^a}g_a]^* e^{i\theta_{v_X}^a} g_a
    =C e^{\mathcal{S}_a} |g_a|^2
    \,,
    \label{spectrum}
\end{align}
where $e^{\mathcal{S}_a}$ is the number of microstates, with $C$ being a polynomial factor that defines the mass interval in which we count states, and
$\mathcal{S}_a$ is the corresponding microcanonical entropy.
The non-universal contributions arise when $1$ and $1'$ carry different
macroscopic labels. Their spectrum depends on the distribution of the phases:
\begin{align}
    \rho_{a',a}:=\sum_{v_X} [e^{i\theta_{v_X}^{a'}}g_{a'}]^* e^{i\theta_{v_X}^a} g_a
    =g_{a'}^* g_a \sum_{v_X} e^{i(\theta_{v_X}^{a}-\theta_{v_X}^{a'})}
    \,.
    \label{spectrum2}
\end{align}
If the phases are randomly distributed across macroscopic labels, the
non-universal contributions obey
\begin{align}
    \rho_{a',a} = \mathcal{O}(e^{\mathcal{S}_a/2}) \ll \rho_a =\mathcal{O}(e^{\mathcal{S}_a}) \qquad \text{for}\qquad \mathcal{S}_a \gg 1\,,
\end{align}
so the large degeneracy of microstates suppresses them relative to the
diagonal contributions. For a spherically symmetric object, the assumption
of random phases suppresses the non-universal contributions that would
otherwise modify the angular structure~\cite{Akpinar:2026oni}.
For a rotating object, the departures from spherical symmetry in
\eqref{eq:Disc_S} require interference between distinct angular momenta
$j\neq j'$. We therefore assume phase correlations between sectors with
different \(j\) that allow these interference terms to survive.

Therefore, making the macroscopic labels explicit, we write the discontinuity as
\begin{align}
    \frac{\text{Disc}_X \mathcal{A}^{-h,h}_{1'\leftarrow 1}}{2\pi i} &\simeq
    e^{-\|{\alpha} \|^{2}}
\sum_{s_{1},j,\Delta s}
\frac{\rho_{s_1,\Delta s,h}^{(j)}}{(2s_1)!}
    \tilde{\alpha}_{\{I'_{2s_{1}}\}}
\tilde{\mathcal{A}}_{(j)}^{\{I'_{2s_{1}}\}}{}_{\{J_{2s_{X}}\}}
\mathcal{A}_{\{I_{2s_{1}}\}}^{(j)}{}^{\{J_{2s_{X}}\}}
\alpha^{\{I_{2s_{1}}\}}
\nonumber \\
&+e^{-\|\alpha \|^2} \sum_{s_1,j\neq j', \Delta s} \frac{\rho_{s_1,\Delta s,h}^{(j',j)}}{(2s_1)!}
    \tilde{\alpha}_{\{I'_{2s_{1}}\}}
\tilde{\mathcal{A}}_{(j')}^{\{I'_{2s_{1}}\}}{}_{\{J_{2s_{X}}\}}
\mathcal{A}_{\{I_{2s_{1}}\}}^{(j)}{}^{\{J_{2s_{X}}\}}
\alpha^{\{I_{2s_{1}}\}}
\,.
\label{eq:Disc_amp}
\end{align}
Here, we rewrite the sums over $s_X$ and
$j,j'=|s_X-s_1|, \cdots, s_1+s_X$ as sums over $j,j'=0,1,2,\cdots$ and
$\Delta s=0,\pm 1,\pm 2,\cdots, \pm\, {\rm min}(j,j')$.
In the classical limit of the spin coherent state, states with large spin
$s_1 \gg 1$ give the dominant contribution. In this limit, the product of
the amplitudes entering the discontinuity yields
\begin{align}
\frac{\text{Disc}_X \mathcal{A}^{-h,h}_{1'\leftarrow 1}}{2\pi i} &\simeq e^{-\|\alpha \|^2} \sum_{s_1,j,\Delta s} \frac{\rho^{(j)}_{s_1,\Delta s, h}}{(2s_1)!}
(-1)^{j-\Delta s} \|\alpha \|^{4s_1-4j} {}_{-h}\widetilde{\maY}^{\tilde{\alpha}^{\,j-\Delta s}}_{\quad\alpha^{\,j+\Delta s}}\,
{}_{h}\maY_{\alpha^{\,j-\Delta s}}^{\quad\tilde{\alpha}^{\,j+\Delta s}}
\nonumber \\
&+e^{-\|\alpha \|^2} \sum_{s_1,j\neq j ', \Delta s} \frac{\rho^{(j',j)}_{s_1,\Delta s, h}}{(2s_1)!}
(-1)^{j'-\Delta s} \|\alpha \|^{4s_1-2j'-2j} {}_{-h}\widetilde{\maY}^{\tilde{\alpha}^{\,j'-\Delta s}}_{\quad\alpha^{\,j'+\Delta s}}\,
{}_{h}\maY_{\alpha^{\,j-\Delta s}}^{\quad\tilde{\alpha}^{\,j+\Delta s}}
\,,
\label{eq:Disc2}
\end{align}
where we use the notation
\begin{align}
    {}_h\maY_{\alpha^n}{}^{\tilde{\alpha}^{m}}  &  := \tilde{\alpha}_{K_1}\ldots \tilde{\alpha}_{K_m} \ {}_h\maY_{j\,I_1 \ldots I_n}{}^{K_1 \ldots K_{m}}\alpha^{I_1}\ldots \alpha^{I_n}\;, \\
    {}_h\tilde{\maY}^{\tilde{\alpha}^{m}}{}_{\alpha^n}  &  := \tilde{\alpha}_{K_1}\ldots \tilde{\alpha}_{K_m} \ {}_h\tilde{\maY}_{j}^{K_1 \ldots K_{m}}{}_{I_1 \ldots I_n}\alpha^{I_1}\ldots \alpha^{I_n}\;.
\end{align}
We recall ${}_h \tilde{\maY}_{j A_1\cdots A_{2j}}\equiv (-1)^{j+h} {}_h \maY_{j A_1\cdots I_{A_{2j}}}=({}_{-h} \maY_{j}^{A_1\cdots {A_{2j}}})^*$.
Raising and lowering the $SU(2)$ indices give additional sign factors to relate it with the conjugate:
\begin{align}
 {}_h\tilde{\maY}_{j}^{I_1\cdots I_{j-\Delta s}}{}_{J_1 \cdots J_{j+\Delta s}}  &=(-1)^{j-\Delta s}\left({}_{-h} \maY_{I_1\cdots I_{j-\Delta s}}{}^{J_1 \cdots J_{j+\Delta s}}\right)^*\,.
    \label{def:Ytilde}
\end{align}
Note that \eqref{eq:Disc2} has retained only the terms in which all indices of
$\tilde{\maY}$ and $\maY$ are contracted with $\tilde{\alpha}$ and
$\alpha$. While \eqref{eq:Disc_amp} also generates tensor structures
in which some indices of $\tilde{\maY}$ and $\maY$ are contracted
directly with one another, in the large-spin limit $s_1\gg 1$, such
structures are suppressed by $\mathcal{O}(s_1^{-r})$, where $r$ is the
number of indices contracted between $\tilde{\maY}$ and $\maY$. For details, see Appendix~C of Ref.~\cite{Akpinar:2026oni}.

\subsection{Matching with Kerr black holes: angular sector}
\label{sec:angular_matching}

In the classical limit, the discontinuity
$\text{Disc}_X \mathcal{A}^{-h,h}_{1'\leftarrow 1}$ of the four-point
amplitude takes the bilinear form in spherical tensors given in
\eqref{eq:Disc2}.
At fixed $s_1$ and $j=j'$, the contribution to the discontinuity
$\text{Disc}_X \mathcal{A}^{-h,h}_{1'\leftarrow 1}$ has the form
\begin{align}
   \frac{\|\alpha \|^{4s_1-4j}}{(2s_1)!} \sum_{\Delta s=-j}^j\rho^{(j)}_{s_1,\Delta s}
(-1)^{j-\Delta s}  \widetilde{\maY}^{\tilde{\alpha}^{\,j-\Delta s}}_{\quad\alpha^{\,j+\Delta s}}\,
\maY_{\alpha^{\,j-\Delta s}}^{\quad\tilde{\alpha}^{\,j+\Delta s}}\,,
\label{Disc_struc}
\end{align}
and an analogous expression is obtained for $j\neq j'$.
We suppress the helicity labels below wherever this causes no ambiguity.
This form naturally separates the spin
$s_1 =\mathcal{O}(\hbar^{-1})$, which represents the classical spin of the
black hole, from the orbital angular momenta
$j,j' = \mathcal{O}(\hbar^0)$ of the absorbed wave. The former appears in the overall factor $\|\alpha \|^{4s_1}$ and the spectra $\rho^{(j)}_{s_1,\Delta s}$ and $\rho^{(j',j)}_{s_1,\Delta s}$. For a given $s_1$ and $j$, the kinematic structure of the discontinuity is determined by summing over the spin-change processes of $\Delta s=s_X-s_1$ allowed by the conservation law $-j\leq \Delta s \leq j$. The desired angular structure for Kerr black holes can be obtained by appropriately choosing the spectra to reproduce \eqref{eq:Disc_S}. 

To illustrate how it works, we first consider the leading, spin-independent contribution.
The spectra that reproduce macroscopic spherical symmetry take the
form~\cite{Akpinar:2026oni}
\begin{align}
    \rho^{(j)}_{s_1,\Delta s} = \rho^{(j)}_{0}  \binom{2j}{j+|\Delta s|}  + \mathcal{O}(\hbar s_1)\,, \qquad \rho^{(j',j)}_{s_1,\Delta s} = \mathcal{O}(\hbar s_1)
    \,,
    \label{eq:varrho_S0}
\end{align}
where $\rho_0^{(j)}$ is independent of both $s_1$ and $\Delta s$. We have recovered $\hbar$ to see that the spin corrections to \eqref{eq:varrho_S0} are finite under the classical limit $\hbar \to 0$ and $s_1 \to \infty$.
With the spectra in \eqref{eq:varrho_S0}, the expression in
\eqref{Disc_struc} becomes
\begin{align}
    \frac{\|\alpha \|^{4s_1-4j}}{(2s_1)!} \sum_{\Delta s=-j}^j\rho^{(j)}_{s_1,\Delta s}
(-1)^{j-\Delta s}  \widetilde{\maY}^{\tilde{\alpha}^{\,j-\Delta s}}_{\quad\alpha^{\,j+\Delta s}}\,
\maY_{\alpha^{\,j-\Delta s}}^{\quad\tilde{\alpha}^{\,j+\Delta s}}
=\frac{\rho^{(j)}_0}{(2s_1)!}\|\alpha \|^{4s_1}  \tilde{\maY}_{j}\cdot \maY_{j}   + \mathcal{O}\left( \frac{\hbar \|\alpha\|^{4s_1}}{(2s_1-1)!}\right)\,,
\label{square_spherical}
\end{align}
where we have used the shorthand
$\tilde{\maY}_{j}\cdot \maY_{j}= \tilde{\maY}_{j\,I_1\cdots I_{2j}} \maY_{j}^{I_1\cdots I_{2j}}$
and the identity
\begin{align}
\delta^I{}_J = \frac{1}{\| \alpha \|^2}(\alpha^I \tilde{\alpha}_J - \tilde{\alpha}^I \alpha_J)\,.
\label{eq:delta_alpha}
\end{align}
Therefore, we find a contraction of spherical tensors, which is independent of the orientation of the classical spin, thanks to the summation over the spin change with the appropriate spectrum \eqref{eq:varrho_S0}. The overall dependence $\| \alpha \|^{4s_1}$ is cancelled by the normalization of the spin coherent state $e^{-\|\alpha \|^2}$ by summing over $s_1$, leaving a result
independent of the size of the classical spin $|S|=\frac{1}{2}\|\alpha \|^2$. Meanwhile, terms of order $\hbar \|\alpha \|^{4s_1}/(2s_1-1)!= \|\alpha \|^{2(2s_1-1)}/(2s_1-1)! \times \hbar \|\alpha \|^2$ give a contribution of order $\mathcal{O}(e^{\|\alpha \|^2} |S|^1)$ after summing over $s_1$, with $e^{\|\alpha \|^2}$ being cancelled by the normalization $e^{-\|\alpha \|^2}$. The discontinuity is therefore
\begin{align}
    \frac{\text{Disc}_X \mathcal{A}^{-h,h}_{1'\leftarrow 1}}{2\pi i}  =\sum_{j} \rho^{(j)}_{0} \tilde{\maY}_{j}\cdot \maY_{j} + \mathcal{O}(|S|^1)
\,,
\label{eq:disc_S0}
\end{align}
which reproduces the kinematic structure of a spherically symmetric
object with corrections suppressed by the magnitude of the classical
spin vector $S^{\mu}$.

Let us then turn to the matching conditions for a Kerr black hole. We first promote \eqref{eq:Disc_S} to a covariant expression by using the spheroidal tensors \eqref{spheroidal_tensor} and introducing a spectral
operator $\bm{\varrho}^{(\ell)}(a,w)$:
\begin{align}
    \sum_{\ell,m} \varrho^{(\ell,m)}(\omega,a) S_{\ell,m} S^*_{\ell,m}
    = \sum_{\ell} [\bm{\varrho}^{(\ell)}(w,a)\tilde{\mathcal{S}}_{\ell}(a\omega)]_{J_1\cdots J_{2\ell}} \,  \mathcal{S}_{\ell}^{J_1\cdots J_{2\ell}}(-a\omega)
    \,,
    \label{eq:disc_Sop}
\end{align}
where one should be careful about the argument of $\mathcal{S}_{\ell}^{J_1\cdots J_{2\ell}}(-a\omega)$ as we commented in \eqref{eq:S_upper}. 
The spectral operator $\bm{\varrho}^{(\ell)}$ can be constructed from the power-series expression of the spectrum $\varrho^{(\ell,m)}$ in $(a m)$,
\begin{align}
    \varrho^{(\ell,m)} = \sum_p \varrho^{(\ell)}_p(\omega,a)\, (a m)^p
    \,,
\end{align}
by replacing $m$ with the angular momentum operator $\Mop$,
\begin{align}
    \bm{\varrho}^{(\ell)}(w,a) = \sum_p \varrho^{(\ell)}_p(w,a) \left(\frac{ \|\alpha \|^2}{2M_1} \Mop \right)^p\,,
\end{align}
together with introducing the mass-change parameter $w\equiv (M_X^2-M_1^2)/2M_1$.\footnote{
We have worked in the rest frame of black hole 1. In this frame, the
frequency $\omega$ of the wave absorbed by black hole 1 can be
expressed covariantly as
$\omega =k\cdot p_X/M_1=[p_X^2-(p_X-k)^2]/2M_1=(M_X^2-M_1^2)/2M_1$.
}
Note that the spin length $a$ is related to the spin coherent state parameter by $a=\|\alpha \|^2/2M_1$. Expanding $\varrho^{(\ell)}_p$ further in powers of the spin length gives
\begin{align}
    \varrho^{(\ell)}_p(w,a) = \sum_q \varrho^{(\ell)}_{p,q}(w)\,a^q = \sum_q \varrho^{(\ell)}_{p,q}(w)\,\left(\frac{\|\alpha \|^2}{2M_1}\right)^q
    \,.
    \label{varrho_pq}
\end{align}
We then organize \eqref{eq:disc_Sop} by powers of the
coherent spin state parameter:
\begin{align}
    \sum_{\ell,m} \varrho^{(\ell,m)}(\omega,a) S_{\ell,m} S^*_{\ell,m}=\sum_{\ell,p}\mathcal{P}^{(\ell)}_p\,, \qquad \mathcal{P}^{(\ell)}_p =\mathcal{O}(\|\alpha\|^{2p})
    \,.
\end{align}
The explicit expressions of the polynomials $\mathcal{P}^{(\ell)}_p$ up to the subleading order are
\begin{align}
    \mathcal{P}^{(\ell)}_0 &= \varrho^{(\ell)}_{0,0} \tilde{\maY}_{\ell} \cdot \maY_{\ell}\,, \label{eq:P0} \\
    \mathcal{P}^{(\ell)}_1 &= \left(\frac{\|\alpha \|^2}{2M_1} \right) \left[ \varrho^{(\ell)}_{0,1} \tilde{\maY}_{\ell} \cdot \maY_{\ell} + \varrho^{(\ell)}_{1,0} (\Mop \tilde{\maY}_{\ell}) \cdot \maY_{\ell} + \varrho^{(\ell)}_{0,0} \left(\delta_1 \tilde{\mathcal{S}}_{\ell} \cdot \maY_{\ell}+\tilde{\maY}_{\ell} \cdot \delta_1\mathcal{S}_{\ell} \right)\right]
    \,, \label{eq:P1}
\end{align}
where
\begin{align}
    \delta_1 {}_h\mathcal{S}_{\ell} 
    &={-}w \left[\frac{h}{\ell}\,{}_h\alpha_{\ell} \Lp \,{}_h\maY_{\ell-1} - \frac{h}{\ell+1}\,{}_h\alpha_{\ell+1} \Lm \,{}_h\maY_{\ell+1}\right]\,, \\
    \delta_1 {}_{-h} \tilde{\mathcal{S}}_{\ell} 
    &={-}w \left[\frac{(-h)}{\ell}\,{}_{-h}\alpha_{\ell} \Lp \,{}_{-h}\tilde{\maY}_{\ell-1} - \frac{(-h)}{\ell+1}\,{}_{-h}\alpha_{\ell+1} \Lm \,{}_{-h}\tilde{\maY}_{\ell+1}\right]\,,
\end{align}
are the coefficients of the $\mathcal{O}(a^1)$ terms in the spheroidal
harmonics and their conjugates, respectively. Eq.~\eqref{eq:P0} and the first two terms of \eqref{eq:P1} give diagonal components $j'=j$ while the third term of \eqref{eq:P1} yields non-diagonal ones $j'\neq j$. One should recall that the spherical tensor ${}_h\mathcal{Y}_{\ell}$ carries the helicity $h$ while the conjugate ${}_{-h}\widetilde{\mathcal{Y}}_{\ell}$ has $-h$ because we have considered the discontinuity of $\mathcal{A}^{-h,h}_{1'\leftarrow 1}$ with the all-ingoing convention.

We are ready to build the amplitudes for Kerr black holes. As a warm-up, we again start with the leading, spin-independent contribution. Using the identity \eqref{eq:delta_alpha}, we obtain
\begin{align}
    \mathcal{P}^{(\ell)}_0 =\frac{1 }{\|\alpha\|^{4\ell}} \sum_{\Delta s=-\ell}^{\ell}  \binom{2\ell}{\ell+\Delta s}\varrho^{(\ell)}_{0,0}\mathcal{Q}^{(\ell,\ell)}_{\Delta s}
\end{align}
where
\begin{align}
    \mathcal{Q}^{(j',j)}_{\Delta s}:=(-1)^{j'-\Delta s} \widetilde{\maY}^{\tilde{\alpha}^{\,j'-\Delta s}}_{\quad\alpha^{\,j'+\Delta s}}\,
\maY_{\alpha^{\,j-\Delta s}}^{\quad\tilde{\alpha}^{\,j+\Delta s}}
\,.
\end{align}
Multiplying by unity in the form
\begin{align}
    1= e^{-\|\alpha\|^2}\sum_{s_1} \frac{1}{(2s_1)!}\|\alpha\|^{4s_1}
    \,,
\end{align}
we find
\begin{align}
    \sum_{\ell} \mathcal{P}^{(\ell)}_0 = e^{-\|\alpha \|^2}\sum_{s_1,\ell,\Delta s}\frac{\|\alpha\|^{4s_1-4\ell}}{(2s_1)!} \binom{2\ell}{\ell+\Delta s} \varrho^{(\ell)}_{0,0} \mathcal{Q}^{(\ell,\ell)}_{\Delta s}
    \,.
\end{align}
Comparison with \eqref{eq:Disc2} recovers the condition
\eqref{eq:varrho_S0} for the spectrum to reproduce macroscopic spherical
symmetry,
\begin{align}
    \rho^{(j)}_{s_1,\Delta s}= \varrho^{(j)}_{0,0} \binom{2j}{j+|\Delta s|} + \mathcal{O}(s_1)
    \,,
\end{align}
where we used the binomial identity
$\binom{2j}{j+\Delta s}=\binom{2j}{j-\Delta s}$.

The spin corrections follow by the same procedure. We expand
\eqref{eq:P1} in the polynomial basis
$\mathcal{Q}^{(j',j)}_{\Delta s}$.
The resulting expression is
\footnote{
  \label{footnote}
  To see how the binomial coefficients and the factor of $\Delta s$
  arise, write the identity \eqref{eq:delta_alpha} as
  $\delta =\bm{A}_1-\bm{A}_2$, where
  $\bm{A}_1=\alpha^I\tilde{\alpha}_J/\|\alpha\|^2$ and
  $\bm{A}_2=\tilde{\alpha}^I \alpha_J/\|\alpha\|^2$.
  Inserting this identity into each index contraction between the
  spherical tensors gives
  $\tilde{\maY}_{\ell}\cdot \maY_{\ell}
  =\tilde{\maY}_{\ell} (\bm{A}_1-\bm{A}_2)^{\otimes 2\ell} \maY_{\ell}
   =\|\alpha\|^{-4\ell}\sum \binom{2\ell}{\ell+\Delta s} \mathcal{Q}_{\Delta s}^{(\ell,\ell)}$.
  The binomial coefficient counts the ways to select $\ell+\Delta s$
  factors of $\bm{A}_1$ from the $2\ell$ factors of
  $\bm{A}_1-\bm{A}_2$. The same counting applies to products of
  $\tilde{\maY}$ and $\maY$ of different ranks.
  Acting with the operator $\Mop$ defined in \eqref{eq:Mdef} replaces
  one of the $2\ell$ factors of $\bm{A}_1-\bm{A}_2$ with
  $\ell(\bm{A}_1+\bm{A}_2)$, giving
  $(\Mop \tilde{\maY}_{\ell})\cdot \maY_{\ell}
  =\ell \tilde{\maY}_{\ell}(\bm{A}_1+\bm{A}_2)(\bm{A}_1-\bm{A}_2)^{\otimes(2\ell-1)} \maY_{\ell}
   = \|\alpha \|^{-4\ell}\sum \Delta s \binom{2\ell}{\ell+\Delta s} \mathcal{Q}_{\Delta s}^{(\ell,\ell)}$.
  Selecting $\bm{A}_1$ or $\bm{A}_2$ from the factor
  $\bm{A}_1+\bm{A}_2$ changes the coefficient of
  $\mathcal{Q}_{\Delta s}^{(\ell,\ell)}$. The two choices give the
  difference
  $\binom{2\ell-1}{\ell-1+\Delta s}-\binom{2\ell-1}{\ell+\Delta s}$,
   which produces the factor of $\Delta s$.
}
\begin{align}
    \mathcal{P}_1^{(\ell)} &= \frac{1}{2M_1 \|\alpha \|^{4\ell-2}} \sum_{\Delta s=-\ell}^{\ell}\left[ \binom{2\ell}{\ell+\Delta s} \left( \varrho^{(\ell)}_{0,1} + \Delta s \varrho^{(\ell)}_{1,0} \right)\mathcal{Q}^{(\ell,\ell)}_{\Delta s} \right]
    \nonumber \\
    &{+}\frac{ w h \varrho_{0,0}^{(\ell)}}{2M_1 \|\alpha \|^{4\ell-4}} \sqrt{\frac{2(\ell^2-h^2)}{\ell^3(2\ell+1)}} \sum_{\Delta s=-(\ell-1)}^{\ell-1}\binom{2(\ell-1)}{\ell-1+\Delta s}(\mathcal{Q}^{(\ell,\ell-1)}_{\Delta s}+\mathcal{Q}^{(\ell-1,\ell)}_{\Delta s})
    \nonumber \\
    &{-}\frac{ w h \varrho_{0,0}^{(\ell)}}{2M_1 \|\alpha \|^{4\ell}} \sqrt{\frac{2((\ell+1)^2-h^2)}{(\ell+1)^3(2\ell+3)}} \sum_{\Delta s=-\ell}^{\ell} \binom{2\ell}{\ell+\Delta s} (\mathcal{Q}^{(\ell,\ell+1)}_{\Delta s} + \mathcal{Q}^{(\ell+1,\ell)}_{\Delta s})
    \,.
\end{align}
As in the spherically symmetric case, we multiply by unity, now written as
$1=e^{-\|\alpha \|^2} \sum_{s_1} \frac{\|\alpha \|^{4s_1-2}}{(2s_1-1)!}=e^{-\|\alpha \|^2} \sum_{s_1} \frac{\|\alpha \|^{4s_1-2}}{(2s_1)!} \times (2s_1)$.
This gives
\begin{align}
    \mathcal{P}_1^{(\ell)} 
    &= e^{-\|\alpha \|^2} \sum_{s_1}\frac{\|\alpha \|^{4s_1-4\ell}}{(2s_1)!} \frac{s_1}{M_1 } \sum_{\Delta s=-\ell}^{\ell}\left[ \binom{2\ell}{\ell+\Delta s} \left( \varrho^{(\ell)}_{0,1} + \Delta s \varrho^{(\ell)}_{1,0} \right)\mathcal{Q}^{(\ell,\ell)}_{\Delta s} \right]
    \nonumber \\
    &{+}e^{-\|\alpha \|^2} \sum_{s_1}\frac{\|\alpha \|^{4s_1-4\ell+2}}{(2s_1)!}\frac{ s_1 w h \varrho_{0,0}^{(\ell)}}{M_1 } \sqrt{\frac{2(\ell^2-h^2)}{\ell^3(2\ell+1)}} \sum_{\Delta s=-(\ell-1)}^{\ell-1}\binom{2(\ell-1)}{\ell-1+\Delta s}(\mathcal{Q}^{(\ell-1,\ell)}_{\Delta s}+\mathcal{Q}^{(\ell,\ell-1)}_{\Delta s})
    \nonumber \\
    &{-}e^{-\|\alpha \|^2} \sum_{s_1}\frac{\|\alpha \|^{4s_1-4\ell-2}}{(2s_1)!}\frac{s_1 w h \varrho_{0,0}^{(\ell)}}{M_1} \sqrt{\frac{2((\ell+1)^2-h^2)}{(\ell+1)^3(2\ell+3)}} \sum_{\Delta s=-\ell}^{\ell} \binom{2\ell}{\ell+\Delta s} (\mathcal{Q}^{(\ell,\ell+1)}_{\Delta s} + \mathcal{Q}^{(\ell+1,\ell)}_{\Delta s})
    \,.
\end{align}
Finally, summing over $\ell$ yields
\begin{align}
    \sum_{\ell} \mathcal{P}^{(\ell)}_1 &= e^{-\|\alpha \|^2} \sum_{s_1,\ell}\frac{\|\alpha \|^{4s_1-4\ell}}{(2s_1)!} \frac{s_1}{M_1 } \sum_{\Delta s=-\ell}^{\ell}\left[ \binom{2\ell}{\ell+\Delta s} \left( \varrho^{(\ell)}_{0,1} + \Delta s \varrho^{(\ell)}_{1,0} \right)\mathcal{Q}^{(\ell,\ell)}_{\Delta s} \right]
    \nonumber \\
    &+ e^{-\|\alpha \|^2} \sum_{s_1,\ell} \frac{\|\alpha \|^{4s_1-4\ell-2}}{(2s_1)!}\frac{s_1 w h {\left( \varrho^{(\ell+1)}_{0,0}-\varrho_{0,0}^{(\ell)} \right)}}{M_1} \sqrt{\frac{2((\ell+1)^2-h^2)}{(\ell+1)^3(2\ell+3)}} \sum_{\Delta s=-\ell}^{\ell} \binom{2\ell}{\ell+\Delta s} (\mathcal{Q}^{(\ell,\ell+1)}_{\Delta s} + \mathcal{Q}^{(\ell+1,\ell)}_{\Delta s})
    \,,
\end{align}
from which we obtain the matching conditions up to the subleading order in the spin:
\begin{align}
    \rho^{(j)}_{s_1,\Delta s} 
    &= \binom{2j}{j+|\Delta s|} \left[ \varrho^{(j)}_{0,0}
    + \frac{s_1}{M_1}\left( \varrho^{(j)}_{0,1} + \Delta s \varrho^{(j)}_{1,0} \right) \right] + \mathcal{O}(s_1^2) \,, \\
    \rho^{(j+1,j)}_{s_1,\Delta s} &=\rho^{(j,j+1)}_{s_1,\Delta s} = \binom{2j}{j+|\Delta s|} \frac{s_1 wh}{M_1}  
    {\left( \varrho^{(j+1)}_{0,0}-\varrho_{0,0}^{(j)} \right)} \sqrt{\frac{2((j+1)^2-h^2)}{(j+1)^3(2j+3)}}  + \mathcal{O}(s_1^2)
    \,, \\
    \rho^{(j',j)}_{s_1,\Delta s}
    &= \mathcal{O}(s_1^{|j'-j|})
    \,.
\end{align}
In these expressions, the left-hand sides denote the inclusive spectra obtained by summing over microstate couplings, \eqref{spectrum} and \eqref{spectrum2}. On the other hand, the right-hand sides represent macroscopic data for a Kerr black hole and are given by the spectrum $\varrho^{(\ell,m)}=\sum_{p,q}\varrho^{(\ell)}_{p,q}(w)\,(am)^p a^q$, which characterizes the radial structure, and the spheroidal harmonics, which describe the angular structure.

We notice that the off-diagonal spectra between different $j$ sectors first appear at $\mathcal{O}(s_1^{|j'-j|})$. This follows from the fact that a ladder operator that raises or lowers $\ell$ comes with $a\omega$ in the spheroidal tensor \eqref{spheroidal_tensor}. The off-diagonal component of $(j,j')$ thus has at least $(a\omega)^{|j-j'|}$, leading to $\mathcal{O}(s_1^{|j'-j|})$. Hence, classical rotating objects require correlations of the phases of the microstate couplings in nearby $j$ sectors.


\subsection{Effective three-point amplitudes}
\label{sec:effective}
We have confirmed that the angular structure of the Kerr black hole in \eqref{eq:Disc_S} can be reproduced by intermediate microscopic spin states with a large degeneracy.
This description may be used to investigate microscopic and statistical properties of Kerr black holes, such as Hawking radiation~\cite{Akpinar:2026oni}.
For calculating classical observables, however, the microscopic description would be redundant: although only the sum over intermediate states enters the final result, the spin states must be retained at each intermediate stage of the calculation and summed over at the end.
In this subsection, we introduce alternative effective amplitudes for Kerr black holes in which the collection of spin states is treated as a single effective state~\cite{Chen:2023qma}.

For the intermediate black hole $X$, we introduce states labeled by $(p_X,\alpha',\ell)$.
We take their completeness relation to be
\begin{align}
    \hat{1}_{\text{BH}} = \sum_{\ell}\int \frac{\dd^2 \alpha' \dd^2 \tilde{\alpha}'}{\pi^2} \int \dd M_X^2 \int \dd \Phi(p_X) \,
    \rho_{\rm eff}(M_X, \|\alpha'\|^2,\ell)\,| p_X, \alpha', \{J_{2\ell}\}  \rangle \langle p_X, \tilde{\alpha}', \{J_{2\ell}\} |\,.
\end{align}
where we both sum over $\ell$ and integrate over the coherent spin.
Either the discrete spin $\ell$ or the coherent spin $\alpha'$ is sufficient to account for the spin of the intermediate state, so this description is overcomplete.
Nevertheless, the description in terms of $(\alpha',\ell)$ is convenient because $\alpha'$ can be associated with classical rotation and $\ell$ with angular momentum.
The effective amplitude for $1,k\to 2$ and its conjugate are given by
\begin{align}
     \mathcal{A}_{\rm eff}^{J_1 \cdots J_{2\ell}} &= e^{-\frac{1}{2}\|\alpha \|^2 - \frac{1}{2}\|\alpha' \|^2 + \alpha^I \mathcal{E}_I{}^J \tilde{\alpha}'_J} {\bm g}_{\rm eff}^{(\ell)} \mathcal{S}^{J_1\cdots J_{2\ell}}_{\ell}(\tilde{\alpha}',\alpha)
     \,,
     \label{eq:Kerr3pt}
     \\
     \tilde{\mathcal{A}}_{{\rm eff},J_1 \cdots J_{2\ell}} &= e^{-\frac{1}{2}\|\alpha \|^2 - \frac{1}{2}\|\alpha' \|^2 + \alpha'^J \mathcal{E}_J{}^I \tilde{\alpha}_I} \tilde{{\bm g}}_{\rm eff}^{(\ell)} \tilde{\mathcal{S}}_{\ell\,J_1\cdots J_{2\ell}}(\tilde{\alpha},\alpha')\,,
     \label{eq:Kerr3pt_tilde}
\end{align}
with operator-valued couplings $\bm{g}_{\rm eff}^{(\ell)}$ and $\tilde{\bm{g}}_{\rm eff}^{(\ell)}$.
Here, $\mathcal{S}^{J_1\cdots J_{2\ell}}_{\ell}(\tilde{\alpha}',\alpha)$ is the spheroidal tensor obtained from \eqref{spheroidal_tensor} by making the replacements
$\tilde{\alpha}_I \to \mathcal{E}_I{}^J\tilde{\alpha}'_J$ and
$\omega \to w=(M_X^2-M_1^2)/2M_1$, which ensure the covariance of the three-point amplitude under the little group of each particle.
The tensor $\tilde{\mathcal{S}}_{\ell}(\tilde{\alpha},\alpha')$ is defined analogously. 
{As in \eqref{eq:disc_Sop}, the arguments of $\mathcal{S}_{\ell}$ and
$\widetilde{\mathcal{S}}_{\ell}$
are understood to be $-aw$ and $aw$,
respectively.}
The effective coupling operators are defined by
\begin{align}
    {\bm g}_{\rm eff}^{(\ell)} \equiv \sum_{p=0}^{\infty} g_p^{(\ell)} \left(-\frac{\alpha^I \mathcal{E}_I{}^J \tilde{\alpha}'_J}{2M_1} \Mop(\tilde{\alpha}',\alpha) \right)^p\,, \qquad \tilde{\bm g}_{\rm eff}^{(\ell)} \equiv \sum_{p=0}^{\infty} [g_p^{(\ell)}]^* \left(\frac{\alpha'{}^J \mathcal{E}_J{}^I \tilde{\alpha}_I}{2M_1} \Mop(\tilde{\alpha},\alpha') \right)^p\,.
\end{align}
where $\Mop(\tilde{\alpha}',\alpha)$ and $\Mop(\tilde{\alpha},\alpha')$ are the angular-momentum operator in \eqref{eq:Mdef} with the replacements
$\tilde{\alpha}_I \to \mathcal{E}_I{}^J\tilde{\alpha}'_J$ and
$\alpha^I \to \alpha'{}^J\mathcal{E}_J{}^I$, respectively.
The minus sign in $\bm{g}_{\rm eff}^{(\ell)}$ follows from
\begin{align}
    \Mop \mathcal{S}^{J_1\cdots J_{2\ell}}_{\ell} = \ell \mathcal{J}^{I\{J_1} \mathcal{S}_{\ell}^{J_2\cdots J_{2\ell}\}}{}_{ I} = - \ell \mathcal{J}_I{}^{\{J_1} \mathcal{S}_{\ell}^{J_2\cdots J_{2\ell}\}I}\,,
\end{align}
meaning that $[\Mop \mathcal{S}_{\ell}]^m = -m [\mathcal{S}_{\ell}]^m$.
With these definitions, the discontinuity that reproduces the angular structure is calculated as
\begin{align}
    \frac{\text{Disc}_X {\mathcal{A}^{-h,h}_{1'\leftarrow 1}}}{2\pi i} &=\sum_{\ell} \int \frac{\dd^2 \alpha' \dd^2 \tilde{\alpha}'}{\pi^2} \rho_{\rm eff} \tilde{\mathcal{A}}_{{\rm eff}\, J_1 \cdots J_{2\ell}} \mathcal{A}_{\rm eff}^{J_1 \cdots J_{2\ell}}
    \nonumber \\
    &\simeq \sum_{\ell} \rho_{\rm eff} (\tilde{\bm{g}}_{\rm eff}^{(\ell)} \tilde{\mathcal{S}}_{\ell})\cdot (\bm{g}_{\rm eff}^{(\ell)} {\mathcal{S}}_{\ell})\,,
    \label{eq:Disc_eff_cal}
\end{align}
where we perform the $\alpha'$ integral using a saddle-point approximation at $\alpha=\alpha'$ to obtain the second line of \eqref{eq:Disc_eff_cal}. It shows that the three-point amplitudes \eqref{eq:Kerr3pt} and \eqref{eq:Kerr3pt_tilde} correctly reproduce the angular structure and can therefore be regarded as an effective description of absorption by a Kerr black hole. In fact, using the component representation in the rest frame of the black hole 1, we have
\begin{align}
    \frac{\text{Disc}_X \mathcal{A}^{-h,h}_{1'\leftarrow 1}}{2\pi i}
    &=\sum_{\ell,m} \rho_{\rm eff} |g_{\rm eff}^{(\ell,m)}|^2 S_{\ell,m}S^*_{\ell,m}\,,
    \label{eq:Disc_eff}
\end{align}
with
\begin{align}
      g_{\rm eff}^{(\ell,m)} = \sum_{p=0}^{\infty} g_p^{(\ell)} \left( am \right)^p\,.
\end{align}
Therefore, the matching condition for the discontinuity of a Kerr black hole \eqref{eq:Disc_S} is
\begin{align}
    \rho_{\rm eff} |g_{\rm eff}^{(\ell,m)}|^2=\varrho^{(\ell,m)}\,.
    \label{eq:effective_matching}
\end{align}
The advantage of this effective description is that the angular structure of the three-point amplitudes can be manifestly matched to the spheroidal harmonics, and the remaining matching condition for the radial sector takes the simple form \eqref{eq:effective_matching}. On the other hand, it requires treating the initial black hole $|p_1,\alpha\rangle$ and the final black hole $|p_X, \alpha', \{J_{2s_X}\} \rangle$ unequally, different from the microstate description \eqref{eq:BH_completeness} where both black holes are equally treated as microscopic spin states.


\section{On-shell description of Kerr black-hole superradiance}
\label{sec:quantization}

We have constructed the mass-changing amplitudes describing the partial-wave absorption and emission by a Kerr black hole. The spectra $\varrho^{(\ell,m)}$ remain free parameters, and should be determined to match the solutions to the radial Teukolsky equations. On-shell matching for absorption has been studied for Schwarzschild and Kerr black holes~\cite{Aoude:2023fdm,Chen:2023qma}, and has been extended to include Hawking radiation for Schwarzschild black holes in~\cite{Aoki:2025qebh}. Since superradiance can be understood as particle production from a quantum perspective, as we have explained in subsection~\ref{sec:classical_radial}, our construction of the spectra $\varrho^{(\ell,m)}$ will be similar to the matching for Hawking radiation~\cite{Aoki:2025qebh}. However, this may raise the question of how superradiance and Hawking radiation are distinguished, as they are clearly different phenomena: the former amplifies classical waves, whereas the latter is a quantum (or thermal) emission of particles. We thus start by recapitulating the quantization of perturbations in Kerr spacetime and discussing superradiant scattering from the quantum perspective~\cite{Bekenstein:1977mv, Frolov:1998wf}. We then verify the use of one-particle emission amplitudes for superradiance up to $\mathcal{O}((GM\omega)^9)$ and determine the corresponding spectrum $\varrho^{(\ell,m)}$. We will further show that, using the constructed amplitudes, the mass of a Kerr black hole can be extracted by scattering of a companion star through an exchange of a superradiant graviton.


\subsection{Quantum fields on Kerr spacetime}
\label{sec:kerr_quantum_fields}

We quantize the linear gravitational perturbations introduced in Section~\ref{sec:classical} on the Kerr background. For simplicity, we work with the past and future Boulware vacua~\cite{Ottewill:2000qh} where thermal Hawking effects are absent. A detailed review of the Unruh vacuum is provided in~\cite{Frolov:1998wf}, and we give a brief summary and derive the matching condition in the Unruh vacuum in Appendix~\ref{sec:Unruh}.

We have introduced the mode functions $h^{\Lambda}_{J,\mu\nu}$ with $\Lambda \in \{ \mathrm{in, out, up, down}\}$ as particular solutions to the Teukolsky equations in Sec.~\ref{sec:classical_radial}. We can use any two of these mode functions to span the complete set of solutions. Here, we adopt $\{h_J^{\mathrm{in}},h_J^{\mathrm{up}}\}$ for the past-basis and $\{h_J^{\mathrm{out}},h_J^{\mathrm{down}}\}$ for the future-basis. The graviton operator is then written as
\begin{align}
    \hat{h}_{\mu\nu}=\sum_{\ell, m,P}\Biggl\{
        \int_0^\infty \frac{\dd \omega}{2\pi}
        \Bigl[
            \hat{a}_{\mathrm{in},J}h^{\mathrm{in}}_{J,\mu\nu}(x)
            +\hat{a}_{\mathrm{in},J}^{\dagger}h^{\mathrm{in}*}_{J,\mu\nu}(x)
        \Bigr]
        +\int_{m\Omega_H}^\infty \frac{\dd \omega}{2\pi}
        \Bigl[
            \hat{a}_{\mathrm{up},J}h^{\mathrm{up}}_{J,\mu\nu}(x)
            +\hat{a}_{\mathrm{up},J}^{\dagger} h^{\mathrm{up}*}_{J,\mu\nu}(x)
        \Bigr]
    \Biggr\}
    \label{eq:past-basis}
\end{align}
and
\begin{align}
   \hat{h}_{\mu\nu} =\sum_{\ell, m,P}\Biggl\{
        \int_0^\infty \frac{\dd \omega}{2\pi}
        \Bigl[
            \hat{a}_{\mathrm{out},J}h^{\mathrm{out}}_{J,\mu\nu}(x)
            +\hat{a}_{\mathrm{out},J}^{\dagger}h^{\mathrm{out}*}_{J,\mu\nu}(x)
        \Bigr]
        +\int_{m\Omega_H}^\infty \frac{\dd \omega}{2\pi}
        \Bigl[
            \hat{a}_{\mathrm{down},J}h^{\mathrm{down}}_{J,\mu\nu}(x)
            +\hat{a}_{\mathrm{down},J}^{\dagger} h^{\mathrm{down}*}_{J,\mu\nu}(x)
        \Bigr]
    \Biggr\}
    \,,
    \label{eq:future-basis}
\end{align}
where $\hat{a}_{\Lambda,J}$ and $\hat{a}_{\Lambda,J}^{\dagger}$ with $\Lambda\in\{\mathrm{in},\mathrm{up}\}$ or $\Lambda\in\{\mathrm{out},\mathrm{down}\}$ are annihilation and creation operators, satisfying the canonical commutation relations. We recall that, as illustrated in Fig.~\ref{fig:kerr-exterior-mode-channels}, the IN/OUT and UP/DOWN modes are defined as ingoing/outgoing modes at infinity and on the horizon, so their notion of the positive frequency modes is specified by $\omega>0$ for IN/OUT and $\omega_H=\omega-m\Omega_H>0$ for UP/DOWN. The past and future Boulware vacua are then defined by
\begin{equation}
    \hat a_{\mathrm{in},J}|0;\mathrm{in}\rangle
    =\hat a_{\mathrm{up},J}|0;\mathrm{in}\rangle=0\,,
    \label{eq:kerr_past_boulware}
\end{equation}
and
\begin{equation}
    \hat a_{\mathrm{out},J}|0;\mathrm{out}\rangle
    =\hat a_{\mathrm{down},J}|0;\mathrm{out}\rangle=0\,,
    \label{eq:kerr_future_boulware}
\end{equation}
namely, $|0;\mathrm{in}\rangle$ is the vacuum for the past-basis \eqref{eq:past-basis} and $|0;\mathrm{out}\rangle$ is for the future-basis \eqref{eq:future-basis}, respectively.
Since states with different $J=(\ell,m,\omega,P)$ are orthogonal, we work in states with a specific $J$ and omit the label $J$ to simplify the notation.\footnote{Strictly speaking, such a state is not normalizable because $\omega$ is continuous, i.e., states with different $\omega$ are orthogonal in the sense of the delta function $2\pi \delta(\omega-\omega')$. To have normalized states, one must smear the frequency eigenstates over a sufficiently narrow interval or perform the experiments in a finite time interval. The formula below, such as particle number, must be understood in this sense.} The multi-particle past-states are then
\begin{equation}
    |n_{\mathrm{in}},k_{\mathrm{up}}\rangle
    =\frac{(\hat a_{\mathrm{in}}^\dagger)^n
           (\hat a_{\mathrm{up}}^\dagger)^k}{\sqrt{n!\,k!}}
      |0;\mathrm{in}\rangle\,,
    \qquad n,k=0,1,\ldots\,.
    \label{eq:kerr_in_number_states}
\end{equation}
The multi-particle states for the future are defined analogously using
$\hat a_{\mathrm{out}}^\dagger$, $\hat a_{\mathrm{down}}^\dagger$,
and $|0;\mathrm{out}\rangle$.

From the scattering relations of the mode functions \eqref{eq:in-out1}-\eqref{eq:in-out4}, we find the Bogoliubov transformations
\begin{equation}
    \begin{pmatrix}
        \hat a_{\mathrm{out}}\\
        \hat a_{\mathrm{down}}
    \end{pmatrix}
    =\bm A
    \begin{pmatrix}
        \hat a_{\mathrm{in}}\\
        \hat a_{\mathrm{up}}
    \end{pmatrix}
    +\bm B
    \begin{pmatrix}
        \hat a_{\mathrm{in}}^\dagger\\
        \hat a_{\mathrm{up}}^\dagger
    \end{pmatrix}\,.
    \label{eq:kerr_bogoliubov}
\end{equation}
For $\omega_H=\omega-m\Omega_H>0$, the Bogoliubov coefficients are
\begin{equation}
    \left.\bm A\right|_{\omega_H>0}
    =\begin{pmatrix}R&t\\T&r\end{pmatrix}\,,
    \qquad
    \left.\bm B\right|_{\omega_H>0}
    =\begin{pmatrix}0&0\\0&0\end{pmatrix}\,,
    \label{eq:kerr_bogoliubov_nonsuperradiant}
\end{equation}
whereas, for $\omega_H<0$, they are
\begin{equation}
    \left.\bm A\right|_{\omega_H<0}
    =\begin{pmatrix}R&0\\0&r^*\end{pmatrix},
    \qquad
    \left.\bm B\right|_{\omega_H<0}
    =\begin{pmatrix}0&t\\T^*&0\end{pmatrix}.
    \label{eq:kerr_bogoliubov_superradiant}
\end{equation}
For the superradiant regime $\omega_H<0$, the coefficients $\bm{B}$ are non-zero, which mix annihilation and creation operators and then yield particle production from the past Boulware vacuum:
\begin{align}
    A_{\rm em}\equiv \langle 0; {\rm in}|\hat{a}^{\dagger}_{\rm out}\hat{a}_{\rm out} |0;{\rm in}\rangle 
    = \begin{cases}
        0 &\text{for}\quad \omega_H>0 \,, \\
        |t|^2=|T|^2  &\text{for}\quad \omega_H<0 \,.
    \end{cases}
\end{align}

The number of particles from the initial $n$-particle in-state can be written as~\cite{Bekenstein:1977mv, Frolov:1998wf}
\begin{align}
    \langle n_{\rm in}, 0_{\rm up}|\hat{a}^{\dagger}_{\rm out}\hat{a}_{\rm out} |n_{\rm in}, 0_{\rm up}\rangle &= A_{\rm em} + n |R|^2
    \nonumber \\
    &=A_{\rm em} +n B_{\rm em}+n(1-B_{\rm abs})
    \label{eq:number_n}
\end{align}
where
\begin{align}
    B_{\rm em}&=
    \begin{cases}
    0 &{\rm for} \quad \omega_H>0\,, \\
    |T|^2 &{\rm for} \quad \omega_H<0\,,
    \end{cases}
    \label{eq:Bem}\\
    B_{\rm abs} &=
    \begin{cases}
    |T|^2  &{\rm for} \quad \omega_H>0\,, \\
    0 &{\rm for} \quad \omega_H<0\,,
    \end{cases}
    \label{eq:Babs}
\end{align}
are the Einstein $B$ coefficients for stimulated emission and absorption in the Boulware vacuum. Since classical superradiance deals with classical waves, it would be more instructive to consider the coherent state
\begin{equation}
    |\alpha_{\mathrm{in}}\rangle
    :=e^{-|\alpha_{\rm in}|^2/2}
      \sum_{n=0}^\infty\frac{\alpha_{\rm in}^n}{\sqrt{n!}}
      |n_{\mathrm{in}},0_{\mathrm{up}}\rangle\,
    \label{eq:kerr_in_coherent_state}
\end{equation}
and calculate the fractional change in its intensity, namely the quantum amplification factor
\begin{equation}
    Z_{\rm q}\equiv \frac{
        \langle\alpha_{\mathrm{in}}|
        \hat a_{\mathrm{out}}^\dagger\hat a_{\mathrm{out}}
        |\alpha_{\mathrm{in}}\rangle
        -|\alpha_{\rm in}|^2
    }{|\alpha_{\rm in}|^2}
    =\frac{A_{\rm em}}{|\alpha_{\rm in}|^2} +  B_{\rm em}-B_{\rm abs}
    \,.
    \label{pcl_num_change}
\end{equation}
In the classical limit $\hbar \to 0$, classical waves scale as $|\alpha_{\rm in}|^2 =\mathcal{O}(\hbar^{-1})$, where the incident energy $\hbar\omega|\alpha|^2$ is kept finite. Hence, we recover the classical amplification factor \eqref{amplification}, $Z_{\rm q} \to Z$, in the classical limit. Note that an analogous equation to \eqref{eq:number_n} holds in the Unruh vacuum, where the Einstein coefficients are~\cite{Bekenstein:1977mv, Frolov:1998wf}
\begin{align}
    A_{\rm em}^{\rm U}=B_{\rm em}^{\rm U}= \frac{\sigma|T|^2}{e^{2\pi \omega_H/\kappa}-1}\,, \qquad B_{\rm abs}^{\rm U} = \frac{\sigma|T|^2}{1-e^{-2\pi \omega_H/\kappa}}
    \,, \label{eq:EinsteinB_U}
\end{align}
with $\sigma={\rm sgn}(\omega_H)$. The coefficients in the Boulware and Unruh vacua satisfy
\begin{align}
    B_{\rm em}-B_{\rm abs}= B_{\rm em}^{\rm U}-B_{\rm abs}^{\rm U}=Z
    \,,
\end{align}
so the amplification factors agree with each other in the classical limit. This observation explains the distinction between Hawking radiation and superradiance even though both originate from particle production. Hawking radiation is a spontaneous emission, and the thermal feature of black holes (the choice of vacuum) changes the individual emission and absorption processes. On the other hand, classical waves are sensitive only to the net rate $Z=B_{\rm em}-B_{\rm abs}$, and superradiance $Z>0$ occurs only if emission exceeds absorption. The net rate is a classical quantity and is independent of the vacuum choice, i.e., quantum effects, as it should be.

\subsection{Matching with Kerr black holes: radial sector}
\label{sec:radial_matching}

We have explained that superradiance is understood as a stimulated emission process of particles. This process involves multi-particle emissions, while the amplitudes constructed in Sec.~\ref{sec:Kerr3pt} only describe emission of one particle. The Einstein coefficients themselves cannot be used to determine the scattering amplitudes with a finite number of particles. We need probabilities of absorption and emission of a finite number of particles.

Individual probabilities can be computed by following~\cite{Frolov:1998wf,dewitt1975quantum} (see Appendix {B} of \cite{Aoki:2025qebh} for a summary). In the non-superradiant regime $\omega_H=\omega-m\Omega_H>0$ with the Bogoliubov coefficients \eqref{eq:kerr_bogoliubov_nonsuperradiant}, particle production is absent, and the scattering process is similar to that in a Schwarzschild black hole in the Boulware vacuum~\cite{Aoki:2025qebh}. The probability for one in-particle to transit into one down-particle is given by
\begin{align}
    P^{{\rm abs}}_{(1)}\equiv | \langle 0_{\rm out}, 1_{\rm down}| 1_{\rm in}, 0_{\rm up} \rangle |^2= |T|^2
    \,.
    \label{eq:abs_pro1}
\end{align}
Since the down-particle is localized on the horizon and can thus be seen as a composite state with the background black hole, \eqref{eq:abs_pro1} can be interpreted as the probability for one-particle absorption to the black hole. On the other hand, in the superradiant regime $\omega_H<0$, the Bogoliubov coefficients \eqref{eq:kerr_bogoliubov_superradiant} imply that there is no one-particle absorption, whereas there exists creation of an out-down pair from the past-vacuum
\begin{align}
    P^{\rm em}_{(1)} \equiv | \langle 1_{\rm out}, 1_{\rm down}| 0_{\rm in}, 0_{\rm up} \rangle |^2= \frac{|T|^2}{|R|^4}=\frac{|T|^2}{(1+|T|^2)^2}
    \,.
    \label{eq:em_pro1}
\end{align}
The out-down pair production can be interpreted as one-particle emission from the black hole by regarding the down state as a composite state with the black hole. In summary, we have
\begin{align}
    P_{(1)}^{\rm em}&=
    \begin{cases}
    0 &{\rm for} \quad \omega_H>0\,, \\
    |T|^2/(1+|T|^2)^2 &{\rm for} \quad \omega_H<0\,,
    \end{cases}
    \label{eq:P1em}
    \\
    P_{(1)}^{\rm abs} &=
    \begin{cases}
    |T|^2  &{\rm for} \quad \omega_H>0\,, \\
    0 &{\rm for} \quad \omega_H<0\,,
    \end{cases}
    \label{eq:P1abs}
\end{align}
for one-particle absorption and emission in the Boulware vacuum.\footnote{In the Unruh vacuum, there are also pair productions for modes inside the horizon, which external observers cannot see. One must compute the inclusive absorption and emission probabilities, summed over such unresolved pair productions, to determine the spectrum $\varrho^{(\ell,m)}$ as it is an inclusive quantity. {See Appendix~\ref{sec:Unruh}.} }

One can notice that the one-particle absorption probability coincides with the absorption coefficient \eqref{eq:Babs} for the $n$-particle in-states. This is because for $\omega_H>0$, each incident quantum of $n$-particle states is reflected or absorbed independently of the others, so that the number of absorbed quanta is simply $n|T|^2$. In contrast, for $\omega_H<0$, the spontaneous-emission and stimulated-emission coefficients \eqref{eq:Bem} receive contributions from multi-particle emission channels. To see this, we calculate multi-particle emission probabilities due to $q$ pair productions for $\omega_H<0$:
\begin{equation}
    P^{{\rm em}}_{(n,q)}
    \equiv \left|\langle(n+q)_{\mathrm{out}},q_{\mathrm{down}}
    |n_{\mathrm{in}},0_{\mathrm{up}}\rangle\right|^2
    =\binom{n+q}{q}
    \frac{|T|^{2q}}{(1+|T|^2)^{n+q+1}}\,,
    \qquad n,q=0,1,\ldots\,.
    \label{eq:multiparticle_distribution}
\end{equation}
The emitted number of particles is then
\begin{align}
     \langle n_{\rm in}, 0_{\rm up}|\hat{a}^{\dagger}_{\rm out}\hat{a}_{\rm out} |n_{\rm in}, 0_{\rm up}\rangle 
     -n
     &= \sum_{q=0}^{\infty} q  P^{\rm em}_{(n,q)} = (1+n)|T|^2\,,
\end{align}
which reproduces \eqref{eq:number_n}.
It shows that multi-particle processes are necessary to describe superradiant effects, in general. However, at fixed $n$ and $q$, the multi-particle probabilities are suppressed by $P^{\rm em}_{(n,q)} = \mathcal{O}(|T|^{2q})$. For the $\ell=2$ modes of gravitons, for example, the transmission coefficient is $|T|^2=\mathcal{O}((GM\omega)^5\chi)$ in the low-frequency regime, where $\chi=a/GM$ is the dimensionless spin parameter.
Hence, at fixed nonextremal spin, multi-particle emission processes ($q\geq2$) do not contribute to the low-frequency expansion through $\mathcal{O}((GM\omega)^9)$.


The spectrum $\varrho^{(\ell,m)}_{-h,h}(\omega,a)$ can then be determined through the matching of the probabilities. Note that $\varrho^{(\ell,m)}_{-h,h}(\omega,a)$ is defined on the helicity basis, while \eqref{eq:P1em} and \eqref{eq:P1abs} are computed on the parity basis. We restore all labels to make them explicit. Using the parity-to-helicity transformation \eqref{eq:helicity_basis_definition}, the probabilities on the helicity basis and the parity basis are related by
\begin{align}
    P^{\rm em/abs}_{\ell,m,h} = \frac{1}{2}\left( P^{\rm em/abs}_{\ell,m,P=+} + P^{\rm em/abs}_{\ell,m,P=-} \right)\,.
\end{align}
Since $|T_J|^2$, where $J=(\ell,m,\omega,P)$, is independent of the parity $P$, the absorption and emission probabilities are also independent of $P$. Hence, we can use the same expressions as \eqref{eq:P1em} and \eqref{eq:P1abs} on the parity basis as well. On the other hand, from eqs.~\eqref{abs_prob} and \eqref{eq:Disc_S}, the partial-wave absorption and emission probabilities of a spheroidal wave $(\omega,\ell,m,h)$ are
\begin{align}
    P^{\rm abs}_{\ell,m,h} &= \frac{\omega}{8\pi M} \varrho^{(\ell,m)}_{-h,h}(\omega ,a)\,,\\
    P^{\rm em}_{\ell,m,h} &=\frac{\omega}{8\pi M} \varrho^{(\ell,-m)}_{h,-h}(-\omega ,a)\,.
\end{align}
Here, the emission probability is computed by crossing with reversing $\omega,m,h$. As a result, we find
\begin{alignat}{3}
    \frac{\omega}{8\pi M} \varrho^{(\ell,m)}_{-h,h}(\omega ,a) &= \begin{cases}
        |T_J|^2 &\text{for}\quad\omega_H>0\,, \\
        0 &\text{for}\quad \omega_H<0\,,
    \end{cases} 
    \\
    \frac{\omega}{8\pi M} \varrho^{(\ell,-m)}_{h,-h}(-\omega ,a) &= 
    \begin{cases}
        0 & \text{for}\quad \omega_H>0\,, \\
       |T_J|^2/(1+|T_J|^2)^2 & \text{for}\quad \omega_H<0\,. 
    \end{cases}
\end{alignat}
In particular, the low-frequency expansion for the $\ell=2$ modes is given by

\begin{alignat}{3}
    \frac{\omega}{8\pi M} \varrho^{(\ell=2,m)}_{-h,h}(\omega ,a) &\simeq 
    \begin{cases}
        \frac{256}{225}G^6M^6 \omega ^5(\omega - m \Omega_H) & \text{for} \quad \omega_H>0\,, \\
        0 & \text{for} \quad \omega_H<0\,, 
    \end{cases} 
    \label{eq:rho_l=2_1}
    \\
    \frac{\omega}{8\pi M} \varrho^{(\ell=2,-m)}_{h,-h}(-\omega ,a) &\simeq 
    \begin{cases}
        0 & \text{for} \quad \omega_H>0\,,  \\
        -\frac{256}{225}G^6M^6 \omega ^5(\omega - m \Omega_H) & \text{for} \quad\omega_H<0\,.
    \end{cases}
    \label{eq:rho_l=2_2}
\end{alignat}

One can notice that the individual spectra are non-analytic at the threshold $\omega_H=0$ and become zero below or above the threshold, while their difference is analytic
\begin{align}
    \frac{\omega}{8\pi M}\left[ \varrho^{(\ell=2,m)}_{-h,h}(\omega ,a)-\varrho^{(\ell=2,-m)}_{h,-h}(-\omega ,a)\right]  \simeq  \frac{256}{225}G^6M^6 \omega ^5(\omega - m \Omega_H)
    \,.
    \label{eq:rho_diff}
\end{align}
The non-analyticity of the spectra does not cause any pathology for classical observables because they are sensitive to the difference \eqref{eq:rho_diff} only. On the other hand, the spectra matched to the Unruh vacuum are given by (see Appendix~\ref{sec:Unruh} for derivation)
\begin{align}
 \frac{\omega}{8\pi M}
 \varrho^{\mathrm U,(\ell=2,m)}_{-h,h}(\omega,a)
 &\simeq \frac{256}{225}G^6M^6\omega^5
 \frac{\omega-m\Omega_H}{1-e^{-2\pi\omega_H/\kappa}}\,,
 \\
 \frac{\omega}{8\pi M}
 \varrho^{\mathrm U,(\ell=2,-m)}_{h,-h}(-\omega,a)
 &\simeq \frac{256}{225}G^6M^6\omega^5
 \frac{\omega-m\Omega_H}{e^{2\pi\omega_H/\kappa}-1}\,,
\end{align}
which give the same difference
\begin{align}
    \frac{\omega}{8\pi M}\left[ \varrho^{{\rm U},(\ell=2,m)}_{-h,h}(\omega ,a)-\varrho^{{\rm U}, (\ell=2,-m)}_{h,-h}(-\omega ,a)\right]  \simeq  \frac{256}{225}G^6M^6 \omega ^5(\omega - m \Omega_H)
    \,,
\end{align}
at least at the order considered here. The spectra become analytic at $\omega_H=0$ in the Unruh vacuum thanks to the thermal factors. Hence, the difference in the vacuum choice cannot be seen in the difference, but can be encoded in the analytic structure of the amplitudes.

Before concluding this subsection, let us comment on the helicity-reversing process. Using \eqref{eq:helicity_basis_definition}, the absorptive part of the partial-wave discontinuity for the helicity-reversing process $h'=-h$ is
\begin{align}
    \frac{\omega}{8\pi M} \varrho^{(\ell,m)}_{h,h}(\omega ,a) = \frac{1}{2}\left( P^{\rm abs}_{\ell,m,P=+} - P^{\rm abs}_{\ell,m,P=-} \right)
\end{align}
and similar for the emission $\omega <0$. The parity independence of the probabilities immediately implies that the helicity-reversing absorptive part vanishes.

\subsection{Superradiant energy extraction in two-body scattering}
\label{two_body_obs}
As a concrete application of the constructed amplitudes, we consider two-body scattering between a Kerr black hole
and a companion with a large impact parameter $|b| \gg GM_1\sqrt{\gamma^2-1}$ and calculate the changes in the mass
and spin of the Kerr black hole induced by the motion of the companion.
For simplicity, we take the companion to be nonspinning and assume a slow rotating Kerr black hole $\chi \ll1$.
The mass change in two-body scattering has previously been studied using the KMOC
formalism and the post-Minkowskian expansion~\cite{Jones:2023ugm, Bautista:2024emt, Aoki:2025qebh}.
Here, we investigate how superradiance of the Kerr black hole affects the mass and spin changes.



In the KMOC formalism~\cite{Kosower:2018adc}, the initial state is described by the
two-particle wave packet
\begin{align}
|\Psi \rangle &= \int \dd \Phi(p_1,p_2) \phi_1(p_1) \phi_2(p_2) e^{i (b_1 \cdot p_1+ b_2\cdot p_2)} |p_1, \alpha ; p_2 \rangle
\nonumber \\
&= e^{-\frac{1}{2}\| \alpha \|^2} \sum_{2s_1}\int \dd \Phi(p_1,p_2) \phi_1(p_1) \phi_2(p_2) e^{i (b_1 \cdot p_1+ b_2\cdot p_2)} \frac{\alpha^{\{ I_{2s_1}\}}}{\sqrt{(2s_1)!}}|p_1,\{I_{2s_1}\};p_2\rangle\,.
\end{align}
Particle 1 represents the Kerr black hole, and particle 2 represents the companion.
$b\equiv b_1-b_2$ is the impact parameter.
A classical observable after scattering is obtained by taking the classical limit
of the in-in expectation value
\begin{align}
    O=\langle \Psi | \hat{S}^{\dagger} \hat{O} \hat{S} |\Psi \rangle
    \,,
\end{align}
where \(\hat{S}\) is the $S$ operator that evolves the incoming state into the
outgoing state. By unitarity of the $S$ matrix, the change in the observable
during scattering is
\begin{align}
    \Delta O = \langle \Psi | \hat{S}^{\dagger} [\hat{O}, \hat{S}] |\Psi \rangle
    \,.
    \label{eq:DeltaO}
\end{align}
Under the classical limit, the wavepacket integrals can be reduced to integrals over the momentum mismatch~\cite{Kosower:2018adc}
\begin{align}
    \Delta O =\int \hd^4 q_1 \hd^4 q_2\frac{\hdelta(u_1\cdot q_1) \hdelta (u_2\cdot q_2)}{4M_1M_2}e^{-i(b_1\cdot q_1+b_2\cdot q_2)} \langle p_1+q_1, \alpha;p_2+q_2| \hat{S}^{\dagger} [\hat{O}, \hat{S}] |p_1,\alpha;p_2 \rangle
    \,.
    \label{eq:DeltaO2}
\end{align}
In this expression, the momenta $p_1$ and $p_2$ are identified with the classical momenta of the initial black holes $p_i =M_i u_i$ with $u_i$ being the classical four-velocities.

When the mass change is small, we approximate it as
$\Delta M_1\simeq \frac{\Delta M_1^2}{2M_1}$ and compute it using
$\hat{O}_{M_1}=\hat{P}_1^2/2M_1$, where $\hat{P}_1$ is the momentum operator
of black hole 1~\cite{Jones:2023ugm, Bautista:2024emt, Aoki:2025qebh}.
For the change in spin magnitude $\Delta S_1$, we use the operator
$\hat{O}_{S_1}=\sqrt{-\hat{S}_1^2}$, constructed from the Pauli--Lubanski
pseudovector. 
For these operators, we insert the completeness relation to write \eqref{eq:DeltaO2} as a product of $S$-matrix elements. At the leading order of the $G$ expansion, the relevant state is the two-massive-particle state with the mass and spin of black hole 1 changed. Using \eqref{eq:BH_completeness} and only retaining the two-massive-particle state, we have
\begin{align}
    \Delta O_{\rm LO}  &= \int \hd^4 q_1 \hd^4 q_2 \frac{\hdelta(u_1\cdot q_1) \hdelta (u_2\cdot q_2)}{4M_1M_2}e^{-i(b_1\cdot q_1+b_2\cdot q_2)}
    \sum_{s_X, v_X} \int \dd M_X^2 \int \dd\Phi(p_X,p_2') 
    \nonumber \\
    &\qquad \qquad\times\langle p_1+q_1, \alpha;p_2+q_2 | \hat{S}^{\dagger}|p_X,\{J_{s_X}\},v_X;p_2' \rangle \langle p_X,\{J_{s_X}\},v_X;p_2'|[\hat{O}, \hat{S}] |p_1,\alpha;p_2\rangle
    \,.
    \label{eq:DeltaO_LO}
\end{align}
The eigenvalue of the $\hat{O}_{S_1}$ on a spin-$s$ state is
$\sqrt{s(s+1)}=s+\frac{1}{2} + \mathcal{O}(s^{-1})$.
The matrix elements of the commutator $[\hat{O},\hat{S}]$ between states of
definite spin are
\begin{align}
    \langle p_X,\{J_{s_X}\},v_X;p'_2|
    [\hat{O}_{M_1}, \hat{S}]
    |p_1,\{I_{s_1}\};p_2\rangle
    &= w\, \langle p_X,\{J_{s_X}\},v_X;p'_2|
    \hat{S} |p_1,\{I_{s_1}\};p_2\rangle
    \,,
    \label{eq:commutator_mass}
    \\
    \langle p_X,\{J_{s_X}\},v_X;p'_2|
    [\hat{O}_{S_1}, \hat{S}]
    |p_1,\{I_{s_1}\};p_2\rangle
    &= \Delta s\, \langle p_X,\{J_{s_X}\},v_X;p'_2|
    \hat{S} |p_1,\{I_{s_1}\};p_2\rangle
    + \mathcal{O}(s_1^{-1})
    \,,
    \label{eq:commutator_spin}
\end{align}
where $w=(M_X^2-M_1^2)/2M_1$ and $\Delta s=s_X-s_1$.
As a result, the change in the observable is given by the product of two four-point amplitudes with the weight $\Delta o$, which is \(\Delta o = w\) for the mass change and $\Delta o = \Delta s$ for the spin change. 

Classically relevant contributions arise from singularities of the four-point amplitude of $1,2\to X,2'$. At the leading order in $G$, the relevant diagram is the cut of the box type~\cite{Jones:2023ugm, Bautista:2024emt, Aoki:2025qebh}:
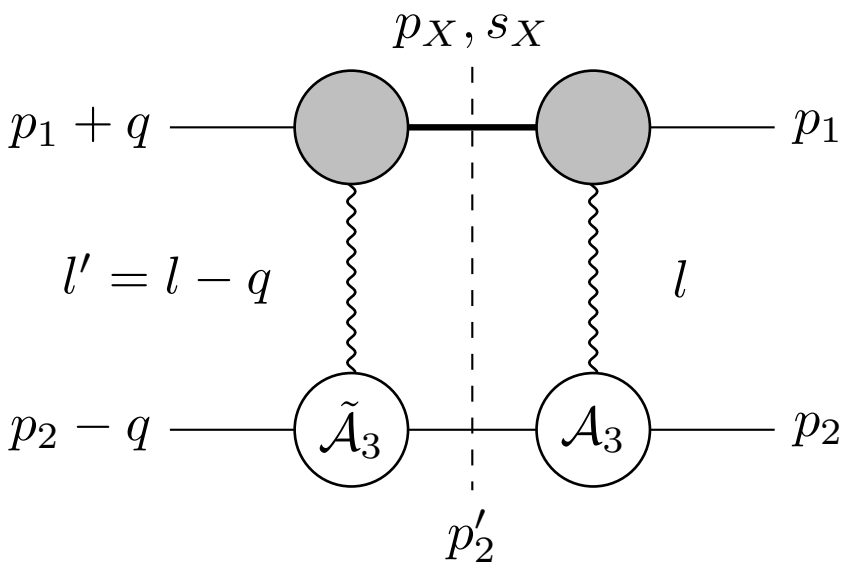
\begin{align}
    \begin{tikzpicture}[baseline=-2]
\begin{feynhand}
\propag (2, -1) node[right] {$p_2$} -- (-2, -1) node[left] {$p_2-q$};
\propag (2,1) node[right] {$p_1$} -- (0.8,1);
\propag (-2,1) node[left] {$p_1+q$}-- (-0.8,1);
\draw[very thick] (-0.8,1) -- (0.8, 1);
\propag [boson] (-0.8, -1) -- (-0.8, 1);
\propag [boson] (0.8, -1) -- (0.8, 1);
\vertex[grayblob] at (-0.8,1){};
\vertex[grayblob] at (0.8,1){};
\vertex[ringblob] at (-0.8,-1){$\tilde{\mathcal{A}}_3$};
\vertex[ringblob] at (0.8,-1){$\mathcal{A}_3$};
\draw[dashed] (0, 1.4) node[above] {$p_X,s_X$} -- (0, -1.4) node[below] {$p_2'$};
\node[left] at (-1.2,0) {$l'=l-q$};
\node[right] at (1.2,0) {$l$};
\end{feynhand}
\end{tikzpicture}
\end{align}
where the solid and wavy lines denote massive particles and gravitons with the specified momenta. The tree-level glueing for $1,2\to X,2'$ is manifestly local, so it is simply computed by the product of the mass-change three-point amplitude (the grey blob) and the minimally coupled three-point amplitudes~\cite{Arkani-Hamed:2017jhn},
\begin{equation}
\label{eq:3pt_amp_minimal_coupling}
\mathcal{A}^{+}_{3}
:=-\sqrt{8\pi G}\frac{\left[l\left|p_2\right| \xi\right\rangle^2}{\langle l \xi\rangle^2}\,, \quad \mathcal{A}^{-}_{3}
:= -\sqrt{8\pi G} \frac{\left.\langle l| p_2 | \xi\right]^2}{[l \xi]^2}\,,
\end{equation}
where $\xi$ is a reference spinor. $\tilde{\mathcal{A}}_3^h$ is obtained
by making the replacements $p_2 \to p_2-q$ and $l\to l'$.\footnote{Strictly speaking, the relevant momenta must be reversed because
the amplitudes are defined in the all-incoming convention. The momenta enter
quadratically in these expressions, so the sign reversal leaves the result
unchanged.} Then, the leading-order mass change and spin change are
\begin{align}
    \Delta O_{\rm LO} &= 2M_1\int \dd w \int \hd^4 q \frac{\hdelta(u_1\cdot q) \hdelta (u_2\cdot q)}{4M_1M_2}e^{-ib\cdot q}
    \int \hd^4 l
    \,{\mathcal{N}_o}\,
    \frac{\hdelta(u_1\cdot l-w)\hdelta(u_2\cdot l)}{4M_1M_2 l^2 (l-q)^2}
    \,,
    \label{eq:DeltaO_LO2}
\end{align}
with
\begin{align}
\mathcal{N}_o&\equiv \sum_{s_1,\Delta s,j,j'}\Delta o\,  \mathcal{N}^{(j,j')}_{s_1, \Delta s}\,,
 \\
    \mathcal{N}^{(j,j')}_{s_1, \Delta s} &\equiv  \sum_h \ e^{-\|{\alpha} \|^{2}}
\frac{\rho_{s_1,\Delta s,h}^{(j,j')}}{(2s_1)!}
    \tilde{\alpha}_{\{I'_{2s_{1}}\}}
\tilde{\mathcal{A}}_{(j)}^{\{I'_{2s_{1}}\}}{}_{\{J_{2s_{X}}\}}
\mathcal{A}_{\{I_{2s_{1}}\}}^{(j')}{}^{\{J_{2s_{X}}\}}
\alpha^{\{I_{2s_{1}}\}} \tilde{\mathcal{A}}^{h}_3{} \mathcal{A}_3^{-h}
    \,,\label{cut_kernel}
\end{align}
where we have used $\int \dd M_X^2=2M_1 \int \dd w$ and rewritten the on-shell phase-space integral \(\mathrm{d}\Phi(p_X,p'_2)\) as a loop integral over \(l\) and the delta functions for the on-shell conditions.

The numerator $\mathcal{N}_o$ is defined by the summation over all spinning states with the observable weight $\Delta o$. For the mass change $\Delta o=w$, the weight is independent of this summation, and the matching condition in Sec.~\ref{sec:angular_matching} yields
\begin{align}
\mathcal{N}_w = \sum_{\ell,h} w  [\bm{\varrho}^{(\ell)}_{-h,h}\,{}_{-h}\tilde{\mathcal{S}}_{\ell}]\cdot  {}_h\mathcal{S}_{\ell} \,\tilde{\mathcal{A}}^{h}_3{} \mathcal{A}_3^{-h}
\,.
\label{eq:Nw_Kerr}
\end{align}
On the other hand, the spin change $\Delta o=\Delta s$ requires the spin summation under this weight. As we have seen in Sec.~\ref{sec:angular_matching} (see footnote~\ref{footnote}), the summation of $\Delta s$ with the weight $\Delta s$ gives the angular momentum operator $\Mop$. Hence, the numerator becomes
\begin{align}
    \mathcal{N}_s = \sum_{\ell,h}  [\Mop \bm{\varrho}^{(\ell)}_{-h,h}\,{}_{-h}\tilde{\mathcal{S}}_{\ell}]\cdot  {}_h\mathcal{S}_{\ell} \,\tilde{\mathcal{A}}^{h}_3{} \mathcal{A}_3^{-h}
\,.
\label{eq:Ns_Kerr}
\end{align}
The appearance of $\Mop$ can be understood by the fact that for a small spin change, the change in the spin magnitude is given by $\Delta S_1 \simeq - \hat{a}^{\mu} \Delta S_{\mu}$ with $\hat{a}^{\mu}=S^{\mu}_1/|S_1|$, so it is caused by absorbing or emitting a wave with angular momentum along the initial spin orientation $\hat{a}$. In other words, the appearance of $\Mop$ implies that the classical angular momentum conservation is correctly implemented in our microstate amplitudes. Note that, in the effective amplitudes \eqref{eq:Kerr3pt} and \eqref{eq:Kerr3pt_tilde}, the little group indices denote the angular momentum of the absorbed or emitted waves. Therefore, assuming classical angular momentum conservation, the spin change can be computed directly from the effective amplitudes by promoting the observable weight to the operator,
\begin{align}
\mathcal{N}_w &= \sum_{\ell,h} \int \frac{\dd^2 \alpha' \dd^2 \tilde{\alpha}'}{\pi^2} w \rho_{\rm eff}\, {}_{-h}\tilde{\mathcal{A}}_{\rm eff} \cdot {}_h\mathcal{A}_{\rm eff} \tilde{\mathcal{A}}^{h}_3{} \mathcal{A}_3^{-h}
    \,, \\
    \mathcal{N}_s &= \sum_{\ell,h} \int \frac{\dd^2 \alpha' \dd^2 \tilde{\alpha}'}{\pi^2} \rho_{\rm eff} [\Mop\, {}_{-h}\tilde{\mathcal{A}}_{\rm eff}] \cdot {}_h\mathcal{A}_{\rm eff} \tilde{\mathcal{A}}^{h}_3{} \mathcal{A}_3^{-h}
    \,,
\end{align}
where the mass change is also presented for completeness. Hence, one can bypass the use of microscopic spinning states for computing inclusive observables by using the classical conservation law.

Before computing the observables explicitly, let us show that the area theorem~\cite{Hawking:1971tu,Hawking:1971vc} holds for the two-body scattering. Under the classical scaling $q=\mathcal{O}(\hbar)$ and $p_1,p_2=\mathcal{O}(\hbar^0)$, the momentum dependence of the numerator can be approximated as
\begin{align}
{}_{-h}\tilde{\mathcal{S}}_{\ell}\cdot  {}_h\mathcal{S}_{\ell} \,\tilde{\mathcal{A}}^{h}_3{} \mathcal{A}_3^{-h}={}_{-h}\tilde{\mathcal{S}}_{\ell}(p_1,l')\cdot  {}_h\mathcal{S}_{\ell}(p_1,l) \,\tilde{\mathcal{A}}^{h}_3{}(p_2,l') \mathcal{A}_3^{-h}(p_2,l)
\,,
\end{align}
where $l'=l-q$. Therefore, by changing the integration variable $q$ to $l'=l-q$, we can write the mass and spin changes as
\begin{align}
    \Delta M_{1,{\rm LO}} &=2M_1 \sum_{\ell,h} \int \dd w \, w [\bm{\varrho}^{(\ell)}\,\tilde{\mathcal{T}}_{\ell,h}]\cdot \mathcal{T}_{\ell,h} \,, \\
    \Delta S_{1,{\rm LO}} &=2M_1 \sum_{\ell,h} \int \dd w \,  [\Mop\bm{\varrho}^{(\ell)}\,\tilde{\mathcal{T}}_{\ell,h}]\cdot \mathcal{T}_{\ell,h}\,,
\end{align}
with
\begin{align}
    \mathcal{T}_{\ell,h}^{I_1\cdots I_{2\ell}} &\equiv \int \hd^4 l e^{-ib\cdot l} \frac{\hdelta(u_1 \cdot l-w)\hdelta(u_2\cdot l)}{4M_1M_2} \frac{{}_h \mathcal{S}_{\ell}^{I_1\cdots I_{2\ell}}(p_1,l)\mathcal{A}_3^{-h}(p_2,l)}{l^2} \,, \\
    \tilde{\mathcal{T}}_{\ell,h\,I_1\cdots I_{2\ell}} &\equiv \int \hd^4 l' e^{ib\cdot l'} \frac{\hdelta(u_1 \cdot l'-w)\hdelta(u_2\cdot l')}{4M_1M_2} \frac{{}_{-h} \tilde{\mathcal{S}}_{\ell\, I_1\cdots I_{2\ell}}(p_1,l')\tilde{\mathcal{A}}_3^{h}(p_2,l')}{l'{}^2}
    \,,
\end{align}
so that $\tilde{\mathcal{T}}_{\ell,h}$ is conjugate to $\mathcal{T}_{\ell,h}$. We choose the rest frame of the black hole 1 and write the components of $\mathcal{T}_{\ell,h}$ as $\mathcal{T}_{\ell,m,h}$ in the sense of \eqref{eq:Ycompoent}. We then obtain
\begin{align}
    \Delta M_{1,{\rm LO}}&=2M_1 \sum_{\ell,m,h} \int_{-\infty}^{\infty} \dd w \,w \,\varrho^{(\ell,m)}_{-h,h}(w,a) |\mathcal{T}_{\ell,m,h}|^2
    \nonumber \\
    &=2M_1 \sum_{\ell,m,h}\int_0^{\infty} \dd w \,w [\varrho^{(\ell,m)}_{-h,h}(w,a)-\varrho^{(\ell,-m)}_{h,-h}(-w,a)]|\mathcal{T}_{\ell,m,h}|^2
    \,, \label{deltaMass}\\
    \Delta S_{1,{\rm LO}}&=2M_1 \sum_{\ell,m,h} \int_{-\infty}^{\infty} \dd w\, m \,\varrho_{-h,h}^{(\ell,m)}(w,a) |\mathcal{T}_{\ell,m,h}|^2
    \nonumber \\
    &=2M_1 \sum_{\ell,m,h}\int_0^{\infty}\dd w \,m[\varrho_{-h,h}^{(\ell,m)}(w,a)-\varrho_{h,-h}^{(\ell,-m)}(-w,a)]|\mathcal{T}_{\ell,m,h}|^2
    \,,\label{deltaSpin}
\end{align}
where we have used the kinematical symmetry $|\mathcal{T}_{\ell,m,h}(w)|^2=|\mathcal{T}_{\ell,-m,-h}(-w)|^2$. The change of the area of Kerr black hole 1 is thus
\begin{align}
    \frac{\kappa}{8\pi G}\Delta A_{1,{\rm LO}} &= \Delta M_{1,{\rm LO}}-\Omega_H \Delta S_{1,{\rm LO}} 
    \\
    &= 2M_1 \sum_{\ell,m,h}\int_0^{\infty}\dd w(w-m\Omega_H) [\varrho_{-h,h}^{(\ell,m)}(w,a)-\varrho_{h,-h}^{(\ell,-m)}(-w,a)]|\mathcal{T}_{\ell,m,h}|^2
    \,.
\end{align}
The integrand is positive because according to the radial matching of Sec.~\ref{sec:radial_matching}, $\varrho_{-h,h}^{(\ell,m)}(w,a)-\varrho_{h,-h}^{(\ell,-m)}(-w,a)>0$ for the non-superradiant regime $\omega-m \Omega_H>0$ and $\varrho_{-h,h}^{(\ell,m)}(w,a)-\varrho_{h,-h}^{(\ell,-m)}(-w,a)<0$ for the superradiant regime $\omega-m\Omega_H<0$, i.e., the area never decreases. It would be worth noting that the individual integrand is positive, i.e., each mode of $(\ell,m,h)$ contributes to increasing the area, rather than the area simply increasing on balance.

We proceed to calculate the mass and spin changes by exchanging the leading $\ell=2$ modes up to the leading order in the spin correction. For this purpose, it is convenient to further rewrite the observables as
\begin{align}
    \Delta O_{\rm LO}&=\frac{1}{8M_1M_2^2} \int \dd w \int \hd^4 l' \hd^4 l\, \mathcal{N}_o(l',l) \left[e^{ib\cdot l'} \frac{\hdelta(u_1 \cdot l'-w)\hdelta(u_2\cdot l')}{l'{}^2}\right]  \left[e^{-ib\cdot l} \frac{\hdelta(u_1 \cdot l-w)\hdelta(u_2\cdot l)}{l^2}\right]
    \,.
\end{align}
Note that terms in the numerator $\mathcal{N}_o(l',l)$ proportional to $l^2$ or $l'{}^2$ cancel the corresponding graviton propagator, giving the delta function $\delta^{(2)}(b_{\perp})$ or its derivatives. These contact terms do not contribute to the classical observables at non-zero $b$ and therefore can be dropped. In the following, we only evaluate non-contact pieces. The integration variables $l$ and $l'$ can be decomposed into the projected components on the $(u_1,u_2)$-plane $l_{\parallel}$ and $l'_{\parallel}$, and the orthogonal components $l_{\perp},l'_{\perp}$. On the support of the delta functions, we have $l'_{\parallel}=l_{\parallel}=w(\gamma u_2-u_1)/(\gamma^2-1)$ with $\gamma\equiv u_1 \cdot u_2$. The orthogonal components can be replaced by the projected derivative~\cite{Menezes:2022tcs}\footnote{
We adopt the convention
$\varepsilon_{0123}=+1$ and
$\varepsilon^{0123}=-1$
for the four-dimensional Levi-Civita tensor
in Minkowski spacetime.
}
\begin{equation}
  \nabla_{b}^{\mu}
  \equiv \frac{\varepsilon^{\mu\alpha}(u_1,u_2)\,\varepsilon_{\alpha}{}^{\nu}(u_1,u_2)}{\gamma^2-1}
     \frac{\partial}{\partial b^{\nu}}\,, \quad \varepsilon^{\mu\alpha}(u_1,u_2) \equiv \varepsilon^{\mu\alpha\rho\sigma}u_{1\rho}u_{2\sigma}
     \,,
  \label{eq:projected_derivative}
\end{equation}
according to
\begin{align}
    \nabla_b e^{-ib \cdot l} = i l_{\perp} e^{-ib\cdot l}
    \,.
\end{align}
Therefore, we obtain
\begin{align}
    \Delta O_{\rm LO}&=\frac{1}{8M_1M_2^2} \int \dd w\Big[ \mathcal{N}_o(l_{\parallel}'+i\nabla_{b'},l_{\parallel}-i\nabla_b) \mathcal{F}^*(b') \mathcal{F}(b) \Big]_{b'=b}
\end{align}
by using
\begin{align}
    \mathcal{F}(b)&\equiv \int \hd^4 l \, e^{-ib\cdot l} \frac{\hdelta(u_1 \cdot l-w)\hdelta(u_2\cdot l)}{l^2}
    \nonumber \\
    &=-\frac{1}{2\pi \sqrt{\gamma^2-1}}K_0\left(|b| \sqrt{w^2/(\gamma^2-1)}\right)
\end{align}
with $K_0(z)$ being the modified Bessel function of the second kind. The $w$ integral can be performed by following \cite{Jones:2023ugm}, but now under the Kerr black-hole numerators \eqref{eq:Nw_Kerr} and \eqref{eq:Ns_Kerr} with the spectrum \eqref{eq:rho_l=2_1} and \eqref{eq:rho_l=2_2} for the $\ell=2$ modes.
We find
\begin{align}
  \Delta M_{1,\,\mathrm{LO}}
  &= \frac{5\pi G^7 M_1^6 M_2^2 \sqrt{\gamma^2-1}\,\bigl(1-14\gamma^2+21\gamma^4\bigr)}{16\, |b|^7}
     + \frac{\pi G^6 M_1^5 M_2^2 \chi\, \gamma(7\gamma^2-3)}{8\, |b|^6}
       (\hat{a} \cdot \hat{L})\,,
  \label{eq:DeltaM}
  \\
   \Delta S_{1,\,\mathrm{LO}}
  &=  { - \frac{\pi G^7M_1^6 M_2^2}{|b|^6}\,
     \frac{\gamma(7\gamma^2-3)}{2}
     (\hat{a} \cdot \hat{L})}
     \notag\\
  &\quad
     - \frac{\pi G^6 M_1^5 M_2^2}{|b|^5}\,
       \frac{\chi}{40\sqrt{\gamma^2-1}}
       \Bigl[
         (35\gamma^4 - 35\gamma^2 + 4)\bigl(\hat{a} \cdot \hat{b}\bigr)^2
         + (35\gamma^4 - 10\gamma^2 - 1)\bigl(\hat{a} \cdot \hat{L} \bigr)^2
         \notag\\
  &\qquad\qquad\qquad\qquad\qquad\qquad
         + 5(28\gamma^4 - 27\gamma^2 + 3)\bigl(\hat{a} \cdot \hat{u}_2 \bigr)^2
       \Bigr]\,,
  \label{eq:DeltaS}
\end{align}
up to the linear order in $\chi$,\footnote{
We have assumed that the initial black hole is spinning and calculated the perturbative change of the spin magnitude $\Delta S \simeq -\hat{a}^{\mu} \Delta S_{\mu}$. In the Schwarzschild limit $\chi \to 0$, the quantity $-\hat{a}^{\mu} \Delta S_{\mu}$ should instead be understood as the final spin along the reference direction $\hat{a}$.}  where 
\begin{align}
  \hat{L}^\mu \equiv \frac{\varepsilon^{\mu\nu\rho\sigma}u_{1\nu}u_{2\rho}\hat{b}_{\sigma}}{\sqrt{\gamma^2 -1}}
  \,,\quad
  \hat{u}_2^\mu \equiv \frac{u_2^\mu-\gamma u_1^\mu}{\sqrt{\gamma^2 -1}}\,,
\end{align}
are the unit vectors along the orbital angular momentum and the velocity of the companion in
the rest frame of black hole 1.
The mass change reproduces the result \cite{Bautista:2024emt} through the matching of the Compton amplitude, and the spin change agrees with the black hole perturbation result~\cite{Cipriani:2026myb} and the results from worldline effective field theory~\cite{Goldberger:2020fot,Bautista:2026iji}. Hence, our three-point amplitudes are consistent with these earlier results.
One can see that the mass change can be negative $\Delta M_{1,{\rm LO}}<0$ when 
\begin{equation}
    0
    <
    \frac{5}{2}\,\frac{G M_1}{b}\,
    \frac{\sqrt{\gamma^2-1}\,\bigl(1-14\gamma^2+21\gamma^4\bigr)}
         {\gamma\bigl(7\gamma^2-3\bigr)}
    <-\chi(\hat{a} \cdot \hat{L} \bigr)
    \,,
    \label{energy_extraction_cond}
\end{equation}
that is, the energy of the Kerr black hole can be extracted by a virtual superradiant graviton, showing that superradiant effects of Kerr black holes are indeed implemented.

\section{Summary and discussion}

In this paper, we have constructed on-shell three-point scattering amplitudes that describe absorption and emission of massless bosons by a Kerr black hole and developed a framework for describing classical superradiance in terms of scattering amplitudes. While we have focused on gravitons as a particular example, the framework can be extended to other massless bosonic fields.

In Sec.~\ref{sec:classical}, we have studied the scattering of classical gravitational perturbations on Kerr spacetime and analyzed the angular and radial sectors separately by exploiting the separability of the Teukolsky equation.
The angular dependence of scattering on Kerr spacetime is characterized by spin-weighted spheroidal harmonics.
To incorporate this angular structure into scattering amplitudes, we developed a spinor representation of spin-weighted spheroidal harmonics.

Having constructed spheroidal tensors, in Sec.~\ref{sec:Kerr3pt}, we have identified an appropriate superposition of spinning processes to reproduce the angular structure of Kerr black holes.
We treat a black hole as a superposition of microscopic spin states~\cite{Akpinar:2026oni} and describe its absorption or emission processes by three-point amplitudes with generic masses and spins. In the classical limit, together with a statistical treatment of microstates, we have shown that the angular structure characteristic of scattering by a Kerr black hole can be reproduced by summing over microscopic spinning amplitudes. The three-point amplitudes introduced in Ref.~\cite{Chen:2023qma} can be regarded as an effective description of these microscopic processes where the collection of spin states is treated as a single effective state.

Finally, in Sec.~\ref{sec:quantization}, we have determined absorption and emission amplitudes through the matching to quantum field theory results on the Kerr spacetime. The amplification factors and quantum absorption and emission probabilities can be calculated by using Bogoliubov transformations, showing that classical superradiance is realized by summing multi-particle emission processes. 
Nonetheless, 
$q$-particle emission amplitudes start to contribute from $\mathcal{O}((GM\omega)^{5q})$ at fixed dimensionless spin for the $\ell=2$ modes of gravitons. Hence, we only need single-particle emission amplitudes up to $\mathcal{O}((GM\omega)^9)$, and we give the explicit matching conditions in \eqref{eq:rho_l=2_1} and \eqref{eq:rho_l=2_2} for the low-frequency limit. We then applied our three-point amplitudes to two-body scattering between a Kerr black hole and a nonspinning companion and calculated the changes in the mass and spin of the Kerr black hole using the KMOC formalism~\cite{Kosower:2018adc}.
We find that the area theorem holds mode by mode of exchanged gravitons. We have also shown that rotational energy can be extracted from the Kerr black hole through perturbations excited by the motion of the companion and derived the condition under which the black hole loses mass.


Our framework opens up several interesting directions for future research. 
Although we have focused on the mass and spin changes at leading order, the same amplitudes can be used to compute other classical observables, such as the gravitational waveform within the KMOC formalism~\cite{Kosower:2018adc, Cristofoli:2021vyo}. It would be interesting to quantify how superradiant amplification of the radiation emitted by the companion appears in the waveform and in the radiated angular momentum. Furthermore, the construction of the spheroidal tensors in Sec.~\ref{sec:Stensor} also applies to other angular structures, as long as the object is axisymmetric and its angular eigenfunction admits a perturbative expansion in spin-weighted spherical harmonics. This would allow us to incorporate, e.g., axisymmetric compact objects other than Kerr black holes into on-shell amplitudes.




Another direction is investigating the quantum properties of Kerr black holes.
Although we have primarily analyzed absorption and emission processes in the Boulware vacuum in the main text for simplicity, as discussed in Appendix \ref{sec:Unruh}, our framework applies to the Unruh vacuum by summing over the unobserved final states of the internal modes as in~\cite{Aoki:2025qebh}. In addition, our construction of the Kerr black-hole amplitudes is based on the use of microstates by which one can investigate statistical properties of black holes~\cite{Akpinar:2026oni}. In particular, it turned out that microscopic transition amplitudes associated with different angular momenta are required to be correlated when the object exhibits a macroscopic rotation. {The analytic structure of the amplitudes is qualitatively different in the Boulware and Unruh vacua. It would be interesting to elucidate the microscopic origin of the correlations of the couplings and explore the thermal properties of black holes from the perspective of the analytic $S$-matrix.}

\textbf{Note added.} While this work was being finalized, Ref.~\cite{Aoude:2026zrt} appeared on arXiv, which also discusses superradiance using mass-changing scattering amplitudes and spectral functions. There, the superradiance condition arises from the corotation of the internal degrees of freedom of a nonspinning object, and the net absorption probability is matched to that of a Kerr black hole. In the present work, we have elucidated the relationship between transitions among microscopic spin states of a Kerr black hole and the angular structure of spin-weighted spheroidal harmonics. Furthermore, absorption and emission amplitudes are separately matched to the results of quantum field theory on the Kerr spacetime. The two approaches are thus complementary.


\acknowledgments
We would like to thank Dogan Akpinar, Andrea Cristofoli, Hyun Jeong, Kohta Murase, and Shinji Tsujikawa for useful discussions and comments. The work of K.A. was supported by JSPS KAKENHI Grant No. JP24K17046. The work of T.S. was supported by Waseda University Special Research Projects (No.2026E-031). AI tools (Claude by Anthropic and ChatGPT by OpenAI) were used to assist with language editing, consistency checks, improving the presentation, and the identification of possible references. The scientific ideas, derivations, calculations, and conclusions are those of the authors, who take full responsibility for this work.

\appendix

\section{Reconstruction operator}
\label{reconstruction}

In this appendix, we review the outline of how to construct the reconstruction operator \eqref{eq:in_metric_modes} and \eqref{eq:up_metric_modes}, introduced in Section \ref{sec:classical}, which gives metric perturbations from curvature perturbations.
See \cite{Wald:1978}, Appendix G of \cite{Frolov:1998wf}, and Section 2 and 3 of \cite{Grant:2020nmu} for further details.
Note that while we restrict our discussion to metric perturbations in this appendix, the reconstruction operator for electromagnetic perturbations is also given in \cite{Frolov:1998wf}. For a scalar field, on the other hand, no reconstruction operator is needed, since the field itself can be identified with the variable used for curvature perturbations.


The starting point is the source-free Teukolsky equation \eqref{eq:teukolsky}. Denoting the differential operator in square brackets in Eq. \eqref{eq:teukolsky} by \({}_s\Box\), we write
\begin{equation}
  {}_s\Box\,{}_s\psi = 0 .
\end{equation}
Based on solutions of this equation for curvature perturbations, we wish to obtain solutions of the equation for metric perturbations. 
In the following computations, spacetime indices are raised and lowered with the Kerr metric.
We introduce two operators $\mathcal{E}^{\mu\nu,\rho\sigma}$ and ${}_s \Pi^{\rho\sigma}$.
The first is the operator giving the equation of motion for the metric perturbations that we wish to solve, 
\begin{equation}
  \mathcal{E}^{\mu\nu,\rho\sigma}h_{\rho\sigma}
  = 2\,G^{(1)\mu\nu}[h] = 0 \,,
  \label{eq:Eop_def}
\end{equation}
whose explicit form is
\begin{align}
  \mathcal{E}^{\mu\nu,\rho\sigma}h_{\rho\sigma}
  ={}& -\nabla^{\mu}\nabla^{\nu}h^{\alpha}{}_{\alpha}
       -\nabla^{\alpha}\nabla_{\alpha}h^{\mu\nu}
       +\nabla^{\alpha}\nabla^{\nu}h^{\mu}{}_{\alpha}
       +\nabla^{\alpha}\nabla^{\mu}h^{\nu}{}_{\alpha}
  + g_{\mathrm{Kerr}}^{\mu\nu}
     \bigl(\nabla^{\alpha}\nabla_{\alpha}h^{\beta}{}_{\beta}
          -\nabla^{\alpha}\nabla^{\beta}h_{\alpha\beta}\bigr) .
  \label{eq:Eop_explicit}
\end{align}
The second one is the operator that gives curvature perturbations from metric perturbations
\begin{equation}
  {}_s\Pi^{\rho\sigma}h_{\rho\sigma} = {}_s\psi .
  \label{eq:Piop_def}
\end{equation}
Its explicit form is given by~\cite{Frolov:1998wf}
\begin{align}
  {}_{+2}\Pi^{\mu\nu}
  ={}& -\frac{1}{2}\Bigl\{
     (D-\rho^{*})(D-\rho^{*})\,m^{\mu}m^{\nu}
     +(\delta+\pi^{*}-3\beta-\alpha^{*})(\delta+\pi^{*}-2\beta-2\alpha^{*})\,
      \ell^{\mu}\ell^{\nu}
  \nonumber\\
  &\qquad
     -\bigl[(D-\rho^{*})(\delta+2\pi^{*}-2\beta)
           +(\delta+\pi^{*}-3\beta-\alpha^{*})(D-2\rho^{*})\bigr]\,
      \ell^{\{\mu}m^{\nu\}}
   \Bigr\},
  \label{eq:Pi_plus2}\\[4pt]
  {}_{-2}\Pi^{\mu\nu}
  ={}& -\frac{1}{2}\rho^{-4}\Bigl\{
     (\Delta_{\mathrm{NP}}+\mu^{*}+3\gamma-\gamma^{*})
     (\Delta_{\mathrm{NP}}+\mu^{*}+2\gamma-2\gamma^{*})\,
      m^{*\mu}m^{*\nu}
  \nonumber\\
  &\qquad
     +(\delta^{*}-\tau^{*}+3\alpha+\beta^{*})
      (\delta^{*}-\tau^{*}+2\alpha+2\beta^{*})\,
      n^{\mu}n^{\nu}
  \nonumber\\
  &\qquad
     -\bigl[(\Delta_{\mathrm{NP}}+\mu^{*}+3\gamma-\gamma^{*})
            (\delta^{*}-2\tau^{*}+2\alpha)
  \nonumber\\
  &\qquad\qquad
           +(\delta^{*}-\tau^{*}+3\alpha+\beta^{*})
            (\Delta_{\mathrm{NP}}+2\mu^{*}+2\gamma)\bigr]\,
      n^{\{\mu}m^{*\nu\}}
   \Bigr\} .
  \label{eq:Pi_minus2}
\end{align}
Here, $\{\cdots\}$ denotes the symmetrisation with unit weight.
With these ${}_{\pm2}\Pi^{\mu\nu}$, we have
${}_{+2}\Pi^{\mu\nu}h_{\mu\nu} = \Psi^{(1)}_0$ and
${}_{-2}\Pi^{\mu\nu}h_{\mu\nu} = \rho^{-4}\Psi^{(1)}_4$,
which agree with the definitions of the Teukolsky variables.
The directional derivatives used in \eqref{eq:Pi_plus2} and \eqref{eq:Pi_minus2} are
\begin{equation}
  \begin{aligned}
    D &:= \ell^{\mu}\nabla_{\mu}, &\qquad
    \Delta_{\mathrm{NP}} &:= n^{\mu}\nabla_{\mu},\\
    \delta &:= m^{\mu}\nabla_{\mu}, &\qquad
    \delta^{*} &:= m^{*\mu}\nabla_{\mu} ,
  \end{aligned}
  \label{eq:directional_derivatives}
\end{equation}
where $\nabla_\mu$ is the covariant derivative associated with the Kerr metric.
Note that $\Delta_{\mathrm{NP}}$ denotes a differential operator and is distinct from the radial function $\Delta = r^{2}-2GMr+a^{2}$.
Furthermore, for the Kinnersley tetrad specified above, the spin coefficients appearing in the reconstruction operators are
\begin{equation}
  \begin{aligned}
    \rho &:= -\frac{1}{r-ia\cos\theta}, &\qquad
    \tau &:= -\frac{ia\sin\theta}{\sqrt{2}\,\Sigma},\\
    \pi &:= \frac{ia\sin\theta}{\sqrt{2}\,(r-ia\cos\theta)^{2}}, &\qquad
    \beta &:= -\frac{\rho^{*}\cot\theta}{2\sqrt{2}},\\
    \alpha &:= \pi-\beta^{*}, &\qquad
    \mu &:= \frac{\rho\Delta}{2\Sigma},\\
    \gamma &:= \mu+\frac{r-GM}{2\Sigma} .
  \end{aligned}
  \label{eq:spin_coefficients}
\end{equation}
Note that the symbols $\pi$ and $\mu$ in this equation denote Newman--Penrose spin coefficients and should be distinguished from spacetime indices.

{ 
For a linearized equation with a source
\begin{equation}
  \mathcal{E}^{\mu\nu,\rho\sigma}h_{\rho\sigma} = J^{\mu\nu} ,
  \label{eq:linear_J}
\end{equation}
we introduce the operator ${}_s\tau_{\mu\nu}$ such that it constructs the source of the equation for curvature perturbations from the source for metric perturbations
\begin{equation}
  {}_s\Box\,{}_s\psi = {-}\frac{\Sigma}{2}\,{}_s\tau_{\mu\nu}J^{\mu\nu} .
  \label{eq:Teuk_source}
\end{equation}
From \eqref{eq:Piop_def} and \eqref{eq:linear_J}, we obtain
\begin{align}
    {}_s\Box\,{}_s\Pi^{\rho\sigma}h_{\rho\sigma} = {-}\frac{\Sigma}{2}\,{}_s\tau_{\mu\nu}\mathcal{E}^{\mu\nu,\rho\sigma}h_{\rho\sigma}
    \,.
\end{align}
Since this equation should hold for arbitrary $h_{\mu\nu}$,
by defining
\begin{equation}
 {}_s\widetilde{\Box}
 := \Sigma^{-1}{}_s\Box
 \,,
\end{equation}
we obtain the operator identity
\begin{equation}
  -{}_s\tau_{\mu\nu}\,\mathcal{E}^{\mu\nu,\rho\sigma}
  = 2\,{}_s\widetilde{\Box}\;{}_s\Pi^{\rho\sigma} .
  \label{eq:tool1}
\end{equation}
}

{
Let $Q^{\dagger}$ be the adjoint of an operator $Q$ defined by,  for two test fields $\gamma_{1\mu\nu}$ and $\gamma_{2\rho\sigma}$,
\begin{equation}
  \int \sqrt{-g_{\mathrm{Kerr}}}\;d^4x\;
  \gamma^{*}_{1\mu\nu}\,Q^{\mu\nu,\rho\sigma}\gamma_{2\rho\sigma}
  = \int \sqrt{-g_{\mathrm{Kerr}}}\;d^4x\;
  \bigl[(Q^{\dagger})^{\rho\sigma,\mu\nu}\gamma_{1\mu\nu}\bigr]^{*}\,\gamma_{2\rho\sigma} .
  \label{eq:adjoint_def}
\end{equation}
Here, $g_{\mathrm{Kerr}}$ is the determinant of the Kerr metric.
Taking the adjoint of  \eqref{eq:tool1} and using the fact that $\mathcal{E}$ is self-adjoint, we obtain
\begin{equation}
  \mathcal{E}^{\mu\nu,\rho\sigma}\,({}_s\tau_{\rho\sigma})^{\dagger}
  = {-}2\,({}_s\Pi^{\mu\nu})^{\dagger}\,({}_s\widetilde{\Box})^{\dagger} .
  \label{eq:tool1_adjoint}
\end{equation}
This implies that when a quantity ${}_s\Xi$ satisfies
\begin{equation}
  ({}_s\widetilde{\Box})^{\dagger}\,{}_s\Xi = 0 ,
  \label{eq:tool2}
\end{equation}
the metric perturbation
\begin{equation}
  h_{\mu\nu} = ({}_s\tau_{\mu\nu})^{\dagger}\;{}_s\Xi
  \label{eq:h_reconstructed}
\end{equation}
satisfies the linearised vacuum Einstein equation \eqref{eq:Eop_def}.
Since the adjoint defined in  \eqref{eq:adjoint_def} involves complex conjugation, we have
\begin{equation}
  ({}_s\widetilde{\Box})^{\dagger} = \Sigma^{-1}\,({}_{-s}\Box)^{*} ,
  \label{eq:boxtilde_adjoint}
\end{equation}
where a star on an operator denotes the complex conjugation of its coefficients. Hence, \eqref{eq:tool2} is equivalent to
\begin{equation}
  {}_{-s}\Box\,({}_s\Xi)^{*} = 0 ,
  \label{eq:tool2_conj}
\end{equation}
that is, a solution $({}_s\Xi)^{*}$ to the Teukolsky equation with spin weight $-s$ gives a solution of the equation for metric perturbations via \eqref{eq:h_reconstructed}.

The problem is therefore reduced to finding the source operator ${}_s\tau_{\mu\nu}$. The explicit form of ${}_{+2}\tau_{ab}$, written as a factorized form of the source term of  \cite{Teukolsky:1973ha}, is obtained by setting $\epsilon=0$ in  (II.29a) of \cite{Grant:2020nmu}:
\begin{align}
  {}_{+2}\tau_{\mu\nu}
  ={}& \frac{1}{2}\bigl[(\delta+\pi^{*}-\alpha^{*}-3\beta-4\tau)\,\ell_{\mu}
         -(D-4\rho-\rho^{*})\,m_{\mu}\bigr]
  \nonumber\\
  &\times
    \bigl[(D-\rho^{*})\,m_{\nu}
         -(\delta+\pi^{*}-\alpha^{*}-\beta)\,\ell_{\nu}\bigr]
         +(\mu \leftrightarrow \nu)
  \label{eq:tau_plus2}
\end{align}
Taking the adjoint of this operator, we obtain
\begin{equation}
  \begin{aligned}
    ({}_{+2}\tau_{\mu\nu})^{\dagger} = \Theta_{\mu\nu}
    = {}& -\ell_{\mu}\ell_{\nu}
          (\delta^{*}+\alpha+3\beta^{*}-\tau^{*})
          (\delta^{*}+4\beta^{*}+3\tau^{*})\\
        & -m^{*}_{\mu}m^{*}_{\nu}(D-\rho^{*})(D+3\rho^{*})\\
        & +\ell_{\{\mu}m^{*}_{\nu\}}
          \Bigl[(D+\rho-\rho^{*})(\delta^{*}+4\beta^{*}+3\tau^{*})\\
        & \qquad\qquad\quad
          +(\delta^{*}+3\beta^{*}-\alpha-\pi-\tau^{*})(D+3\rho^{*})\Bigr]\,.
  \end{aligned}
  \label{eq:Theta}
\end{equation}
Similarly, taking the adjoint defined in  \eqref{eq:adjoint_def} of ${}_{-2}\tau_{ab}$ given in \cite{Grant:2020nmu} yields $({}_{-2}\tau_{\mu\nu})^{\dagger}$, and correspondingly we obtain
\begin{equation}
  \begin{aligned}
    \Upsilon_{\mu\nu}
    = (\rho^{*})^{-4}\Bigl\{
      & -n_{\mu}n_{\nu}
          (\delta-3\alpha^{*}-\beta+5\pi^{*})
          (\delta-4\alpha^{*}+\pi^{*})\\
      & -m_{\mu}m_{\nu}
          (\Delta_{\mathrm{NP}}+5\mu^{*}-3\gamma^{*}+\gamma)
          (\Delta_{\mathrm{NP}}+\mu^{*}-4\gamma^{*})\\
      & +n_{\{\mu}m_{\nu\}}
          \Bigl[(\delta+5\pi^{*}+\beta-3\alpha^{*}+\tau)
                (\Delta_{\mathrm{NP}}+\mu^{*}-4\gamma^{*})\\
      & \qquad\qquad\quad
          +(\Delta_{\mathrm{NP}}+5\mu^{*}-\mu-3\gamma^{*}-\gamma)
           (\delta-4\alpha^{*}+\pi^{*})\Bigr]\Bigr\}
  \end{aligned}
  \label{eq:Upsilon}
\end{equation}
as given in  \cite{Frolov:1998wf}.
Note that  \cite{Grant:2020nmu} adopts the formal adjoint without complex conjugation; when using the adjoint expressions of that reference, one must convert conventions by taking the complex conjugates of the coefficients and tetrad vectors.

}

We finally discuss the asymptotic forms of the reconstruction operators, which will be used in Appendix~\ref{app:helicity_spheroidal}.
We consider the incoming part of the IN modes at $\mathcal I^-$
and the outgoing part of the OUT modes at $\mathcal I^+$.
We take $r\to\infty$ at fixed $(\ell,m,\omega)$ with $\omega>0$,
holding $v$ and $u$ fixed, respectively.
Using the Kinnersley tetrad and the tortoise coordinate $r_*$,
we obtain the following expressions for the directional derivatives
in \eqref{eq:directional_derivatives} acting on scalar functions,
\begin{equation}
\label{eq:asymptotic_NP_derivatives}
\begin{aligned}
D
&=
\frac{r^{2}+a^{2}}{\Delta}
\left(
\partial_t+\partial_{r_*}
\right)
+\frac{a}{\Delta}\partial_\phi
\\
&=
\partial_t+\partial_{r_*}
+\mathcal{O}(r^{-1})\,,
\\[6pt]
\Delta_{\mathrm{NP}}
&=
\frac{r^{2}+a^{2}}{2\Sigma}
\left(
\partial_t-\partial_{r_*}
\right)
+\frac{a}{2\Sigma}\partial_\phi
\\
&=
\frac{1}{2}
\left(
\partial_t-\partial_{r_*}
\right)
+\mathcal{O}(r^{-2})\,,
\\[6pt]
\delta,\ \delta^*&=\mathcal O(r^{-1})\,.
\end{aligned}
\end{equation}
The spin coefficients in \eqref{eq:spin_coefficients} satisfy
\begin{equation}
\label{eq:asymptotic_spin_coefficients}
\begin{aligned}
\rho
&=-\frac{1}{r}+\mathcal{O}(r^{-2})\,,
&
\mu
&=-\frac{1}{2r}+\mathcal{O}(r^{-2})\,,
\\
\alpha,\ \beta
&=\mathcal{O}(r^{-1})\,,
&
\tau,\ \pi,\ \gamma
&=\mathcal{O}(r^{-2})\,.
\end{aligned}
\end{equation}
In the asymptotically Cartesian coordinates of
\eqref{eq:asymptotic_cartesian_coordinates}, the spatial tetrad
components are of order unity or smaller.
By \eqref{eq:asymptotic_NP_derivatives} and
\eqref{eq:asymptotic_spin_coefficients}, each occurrence of
$\delta$, $\delta^*$ or a spin coefficient in the derivative
factors suppresses the corresponding term by at least one power
of $1/r$ on the respective wave components.
Using $(\rho^*)^{-4}=r^4+\mathcal O(r^3)$, we thus obtain from
\eqref{eq:Theta} and \eqref{eq:Upsilon}
\begin{align}
\Theta_{ab}
&=-m_a^*m_b^*D^2+\mathcal O(r^{-1})\,,
\label{eq:asymptotic_Theta}\\
\Upsilon_{ab}
&=-r^4m_am_b\Delta_{\mathrm{NP}}^2+\mathcal O(r^3)\,.
\label{eq:asymptotic_Upsilon}
\end{align}
For the opposite propagation directions, the leading directional
derivatives annihilate the oscillatory phases, so the omitted
terms must also be taken into account.

The incoming part of \({}_{-2}R_{\ell m}^{\mathrm{in}}e^{-i\omega t}\)
has leading behaviour $r^{-1}e^{-i\omega v}$.
The factor $\Delta^{-2}$ in the relation between the OUT and IN
radial functions gives $r^{-5}e^{-i\omega u}$ for the outgoing
part of \({}_{+2}R_{\ell m}^{\mathrm{out}}e^{-i\omega t}\).
Since $v=t+r_*$ and $u=t-r_*$, the leading terms arise when
both derivatives act on the phases. We find
\begin{equation}
\label{eq:asymptotic_radial_derivatives}
\begin{aligned}
D^{2}
\left(
\frac{e^{-i\omega v}}{r}
\right)
&=
-4\omega^{2}
\frac{e^{-i\omega v}}{r}
+\mathcal{O}(r^{-2})\,,
\\[6pt]
\Delta_{\mathrm{NP}}^{2}
\left(
\frac{e^{-i\omega u}}{r^{5}}
\right)
&=
-\omega^{2}
\frac{e^{-i\omega u}}{r^{5}}
+\mathcal{O}(r^{-6})\,.
\end{aligned}
\end{equation}
The factor $r^4$ in \eqref{eq:asymptotic_Upsilon} therefore
ensures that both reconstructed waves fall off as $1/r$.
At this order, complex conjugation of the operators interchanges
$m_a$ and $m_a^*$ while leaving the phases of the modes unchanged.

\section{Helicity and Teukolsky spin}
\label{app:helicity_spheroidal}
We summarize the relation between the spin weight $s$ in the spheroidal harmonics and the graviton helicity $h$ by focusing on null infinity.
We construct helicity eigenmodes from the parity eigenmodes
at null infinity and identify the expansion coefficients in the plane-wave expansion on the helicity basis.

We consider the IN modes at $\mathcal I^-$ and the OUT modes at $\mathcal I^+$.
Using the reconstruction operators \eqref{eq:asymptotic_Theta}
and \eqref{eq:asymptotic_Upsilon} together with
\eqref{eq:asymptotic_radial_derivatives}, we obtain the following asymptotic forms of the IN and OUT mode functions
\begin{align}
 h^{\mathrm{in}}_{J,ab}
 &={4\omega^2N_J^{\mathrm{in}}}
 \left[{}_{+2}S_{\ell m}(\theta,\phi\,;a\omega)m_a^*m_b^*
 +P\,{}_{-2}S_{\ell m}(\theta,\phi\,;a\omega)m_am_b\right]\frac{e^{-i\omega v}}{r}
 +\mathcal O(r^{-2})\,,\label{eq:asymptotic_in_tt_field}\\
 h^{\mathrm{out}}_{J,ab}
 &={\omega^2N_J^{\mathrm{out}}}
 \left[{}_{-2}S_{\ell m}(\theta,\phi\,;a\omega)m_am_b
 +P\,{}_{+2}S_{\ell m}(\theta,\phi\,;a\omega)m_a^*m_b^*\right]\frac{e^{-i\omega u}}{r}
 +\mathcal O(r^{-2})\,.
 \label{eq:asymptotic_in_out_tt_fields}
\end{align}
At null infinity we use asymptotically Cartesian
coordinates
\begin{equation}
 x^a=r\hat x^a(\theta,\phi)
 =r\bigl(\sin\theta\cos\phi,\sin\theta\sin\phi,\cos\theta\bigr)\,\,,
 \label{eq:asymptotic_cartesian_coordinates}
\end{equation}
with the spatial indices $a,b,c,\cdots$ being raised and lowered by $\delta_{ab}$.
The time components of the reconstructed modes are of order
$\mathcal O(r^{-2})$, so we restrict attention to the spatial components.
We write
\({\bm x}=(x^1,x^2,x^3)\), \(r=|{\bm x}|, \hat{\bm x}={\bm x}/r,\) and \(\partial_a\equiv\partial/\partial x^a\). The orthonormal tangent
vectors are denoted by \(\hat\theta\equiv\partial\hat{\bm x}/\partial\theta\)
and \(\hat\phi\equiv(\sin\theta)^{-1}\partial\hat{\bm x}/\partial\phi\).
The asymptotic forms of the transverse tetrad vectors \eqref{m_tetrad} are
\begin{equation}
 m_a\sim\frac{\hat\theta_a+i\hat\phi_a}{\sqrt2}\,,\qquad
 m_a^*\sim\frac{\hat\theta_a-i\hat\phi_a}{\sqrt2}\,,
 \label{eq:asymptotic_transverse_basis}
\end{equation}
where $\sim$ denotes equalities in the asymptotic region.
Since $m_a\hat r^a=m_am^a=0$, both
\eqref{eq:asymptotic_in_tt_field} and
\eqref{eq:asymptotic_in_out_tt_fields} are transverse and
traceless.
The expressions above directly give the local-momentum relations
\begin{equation}
 \partial_a h^{\mathrm{in}}_{J,bc}=-i\omega\hat x_a h^{\mathrm{in}}_{J,bc}
 +\mathcal O(r^{-2})\,,\qquad
 \partial_a h^{\mathrm{out}}_{J,bc}=+i\omega\hat x_a h^{\mathrm{out}}_{J,bc}
 +\mathcal O(r^{-2})\,.
 \label{eq:asymptotic_local_momenta}
\end{equation}
meaning that the spherical waves are locally plane waves in the
asymptotic region, with propagation directions \(-\hat{\bm x}\)
and \(+\hat{\bm x}\), respectively. Helicity is defined as the projection of the spin vector onto this direction of propagation.

For any symmetric spatial tensor \(h_{ab}\), the spin part of the rotation
generator \(S_a\) acts as
\begin{equation}
 S_a h_{bc}=-i\bigl(\epsilon_{ab}{}^{d}h_{dc}+\epsilon_{ac}{}^{d}h_{bd}\bigr).
 \label{eq:spin_generator_tt}
\end{equation}
where \(\epsilon_{abc}\) is the three-dimensional Levi--Civita
symbol, with convention \(\epsilon_{123}=+1\).  With \(P_a=-i\partial_a\), we define
\begin{equation}
 \Lambda_{\mathrm{hel}}=\frac{{\bm S}\cdot {\bm P}}{|{\bm P} |}\,,
 \label{eq:helicity_operator_definition}
\end{equation}
where
\({\bm S}=(S^1,S^2,S^3)\) and \({\bm P}=(P^1,P^2,P^3)\).
For positive-frequency asymptotic waves,
\(|{\bm P}|=\omega+\mathcal O(r^{-1})\). Hence, asymptotically, we find
\begin{equation}
 (\Lambda_{\mathrm{hel}}h)_{ab}\sim\frac1\omega
 \bigl(\epsilon^{dc}{}_{a}\partial_d h_{cb}+\epsilon^{dc}{}_{b}\partial_d h_{ca}\bigr)\,.
 \label{eq:helicity_operator_tt}
\end{equation}
Combining this expression with \eqref{eq:asymptotic_local_momenta}
gives the helicity eigenstates at null infinity:
\begin{align}
 h^{\mathrm{out}}_{+2,ab}&\propto \frac{e^{-i\omega u}}{r}
 {}_{-2}S_{\ell m}(\theta,\phi\,;a\omega)m_am_b\,,&
 h^{\mathrm{out}}_{-2,ab}&\propto \frac{e^{-i\omega u}}{r}
 {}_{+2}S_{\ell m}(\theta,\phi\,;a\omega)m_a^*m_b^*\,,\label{eq:asymptotic_out_helicity}\\
 h^{\mathrm{in}}_{+2,ab}&\propto \frac{e^{-i\omega v}}{r}
 {}_{+2}S_{\ell m}(\theta,\phi\,;a\omega)m_a^*m_b^*\,,&
 h^{\mathrm{in}}_{-2,ab}&\propto \frac{e^{-i\omega v}}{r}
 {}_{-2}S_{\ell m}(\theta,\phi\,;a\omega)m_am_b\,,
 \label{eq:asymptotic_helicity_angular_dependence}
\end{align}
up to normalization.
For each boundary channel \(\Lambda\in\{\mathrm{in},\mathrm{out}\}\),
we denote the eigenmode with helicity $h=\pm2$ by $h^\Lambda_{h\,,ab}$.
They obey \(\Lambda_{\mathrm{hel}}h_{h\,,ab}^\Lambda
=h\,h_{h\,,ab}^\Lambda+\mathcal O(r^{-2})\), with \(h=\pm2\).
The parity and helicity bases are thus related by
\begin{equation}
 h_{h=\pm2\,,ab}^\Lambda
 =\frac{h^\Lambda_{P=+1\,,ab}\pm h^\Lambda_{P=-1\,,ab}}{\sqrt2}\,.
 \label{eq:helicity_basis_definition}
\end{equation}

We next discuss the expansion coefficients for the partial waves. Denoting the expansion coefficients by \(f_h^\Lambda\), the helicity eigenmode may be given by
\begin{equation}
h^\Lambda_{h\,,ab}(t,\mathbf x)\sim e^{-i\omega t}
 \int d^2\hat{\bm k}\,f_h^\Lambda(\hat{\bm k})
 \epsilon^{(h)}_{ab}(\hat{\bm k})
 e^{i\omega r\hat{\bm k}\cdot\hat{\bm x}}\,,
 \label{eq:fixed_helicity_plane_wave}
\end{equation}
where
\begin{equation}
 \hat{\bm k}=(\sin\theta_k\cos\phi_k,\sin\theta_k\sin\phi_k,
 \cos\theta_k)
 \label{eq:momentum_direction_definition}
\end{equation}
is the unit vector in the momentum direction of the asymptotic plane wave of helicity $h$. The polarization tensors are given by
\begin{equation}
 \epsilon^{(\pm2)}_{ab}(\hat{\bm k})
 =\epsilon^{(\pm)}_a(\hat{\bm k})\epsilon^{(\pm)}_b(\hat{\bm k})\,,
 \qquad
 \epsilon^{(\pm)}_a(\hat{\bm k})
 =\frac{\hat\theta_{k,a}\pm i\hat\phi_{k,a}}{\sqrt2}\,,
 \label{eq:helicity_polarization_vectors}
\end{equation}
where \(\hat{\bm \theta}_k=\partial\hat{\bm k}/\partial\theta_k\) and
\(\hat{\bm \phi}_k=(\sin\theta_k)^{-1}\partial\hat{\bm k}/\partial\phi_k\).
For each \(\hat{\bm k}\), the integrand in \eqref{eq:fixed_helicity_plane_wave} represents a helicity-\(h\) eigenstate.
At large \(r\), the leading contributions to the angular integral come from the two stationary directions \(\hat{\bm k}=\pm\hat{\bm x}\), yielding
\begin{equation}
h^\Lambda_{h\,,ab}\sim\frac{2\pi e^{-i\omega t}}{i\omega r}
 \left[f_h^\Lambda(\hat{\bm x})\epsilon^{(h)}_{ab}(\hat{\bm x})e^{i\omega r}
 -f_h^\Lambda(-\hat{\bm x})\epsilon^{(h)}_{ab}(-\hat{\bm x})e^{-i\omega r}\right]\,.
 \label{eq:fixed_helicity_stationary_phase}
\end{equation}
The polarization vectors coincide with the asymptotic null basis vectors according to
\begin{equation}
 \epsilon^{(+)}_a(\hat{\bm x})=m_a\,,\qquad
 \epsilon^{(+)}_a(-\hat{\bm x})=m_a^*\,,\qquad
 \epsilon^{(-)}_a(\hat{\bm x})=m_a^*\,,\qquad
 \epsilon^{(-)}_a(-\hat{\bm x})=m_a\,.
 \label{eq:stationary_polarizations}
\end{equation}
For \(h=+2\), comparing the outgoing and incoming modes in \eqref{eq:fixed_helicity_stationary_phase} with the corresponding OUT and IN mode expressions in \eqref{eq:asymptotic_out_helicity} and \eqref{eq:asymptotic_helicity_angular_dependence}, we find
\begin{equation}
 f^{\text{out}}_{+2}(\hat{\bm x})\propto{}_{-2}S_{\ell m}(\hat{\bm x}\,;a\omega)\,,
 \qquad
 f^{\text{in}}_{+2}(-\hat{\bm x})\propto{}_{+2}S_{\ell m}(\hat{\bm x}\,;a\omega)\,.
 \label{eq:helicity_spinweight_relation}
\end{equation}
We denote the independent expansion coefficients corresponding to the incoming and outgoing boundary conditions by \(f^{\mathrm{in}}_h\) and \(f^{\mathrm{out}}_h\), respectively.
To rewrite the second relation as a function of \(\hat{\bm k}\), we use the antipodal symmetry of the spheroidal harmonics,
\begin{equation}
 {}_{s}S_{\ell m}(\pi-\theta,\phi+\pi\,;a\omega)
 =(-1)^\ell{}_{-s}S_{\ell m}(\theta,\phi\,;a\omega)\,.
 \label{eq:spheroidal_antipodal_symmetry}
\end{equation}
The angular equation~(\ref{eq:teukolsky_angular}) is invariant under the transformation \((s,\theta)\mapsto(-s,\pi-\theta)\) with the corresponding transformation of the separation constant
\({}_{-s}\lambda_{\ell m}={}_s\lambda_{\ell m}+2s\)~\cite{Casals:2018cgx}.
It follows that
\(f_{+2}^\Lambda(\hat{\bm k})\propto{}_{-2}S_{\ell m}(\hat{\bm k}\,;a\omega)\).
Repeating the comparison for \(h=-2\) gives
\begin{equation}
 f_h^\Lambda(\hat{\bm k})\propto
 {}_{-h}S_{\ell m}(\hat{\bm k}\,;a\omega)\,,
 \qquad h=\pm2\,.
 \label{eq:helicity_spinweight_final_relation}
\end{equation}
Thus, we find that the spheroidal waves of the asymptotic helicity $h$ are defined by the expansion coefficient ${}_{-h}S_{\ell m}(\hat{\bm k}\,;a\omega)$, giving \eqref{spherical_wave_state}.

\section{S-matrix for the Unruh vacuum}
\label{sec:Unruh}
In this Appendix, we study the Unruh vacuum, representing a black hole as a result of gravitational collapse and exhibiting Hawking radiation. As in the case of the Boulware vacuum, we explicitly calculate the absorption and emission probabilities and match them to the on-shell amplitudes.

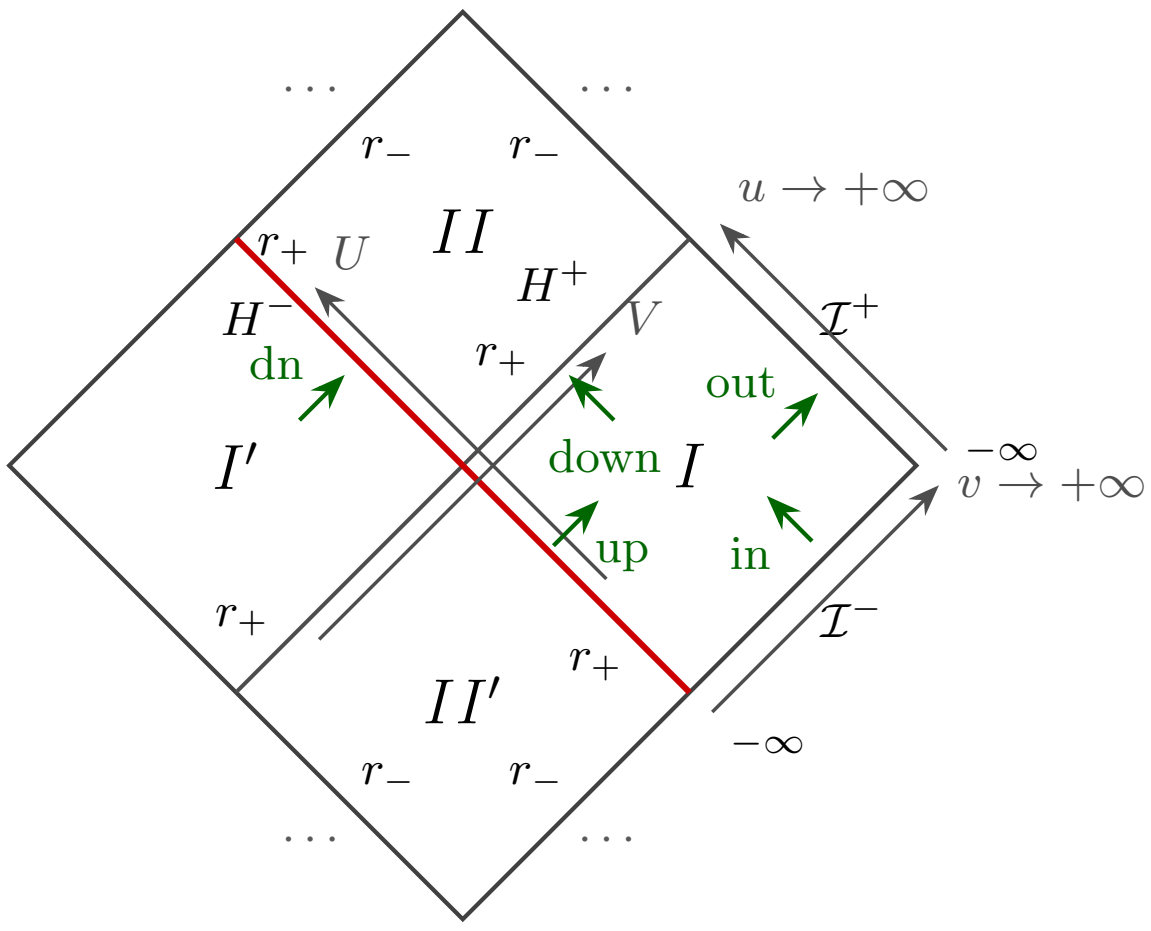
\begin{figure}[htbp]
  \centering
  \begin{tikzpicture}[
    scale=1.0,
    >=Stealth,
    boundary/.style={black!75,line width=0.8pt},
    horizon/.style={black!70,line width=0.75pt},
    pasthorizon/.style={red!80!black,line width=1.15pt},
    modelabel/.style={text=green!40!black,font=\small},
    radiuslabel/.style={font=\small,inner sep=2pt},
    continuation/.style={text=black!65,font=\small,inner sep=1pt},
    coordarrow/.style={->,black!70,line width=0.65pt}
  ]
    \coordinate (T) at (0,3);
    \coordinate (R) at (3,0);
    \coordinate (B) at (0,-3);
    \coordinate (L) at (-3,0);
    \coordinate (UL) at (-1.5,1.5);
    \coordinate (UR) at (1.5,1.5);
    \coordinate (LL) at (-1.5,-1.5);
    \coordinate (LR) at (1.5,-1.5);

    \draw[boundary] (T)--(R)--(B)--(L)--cycle;
    \draw[horizon] (LL)--(UR);
    \draw[pasthorizon] (UL)--(LR);

    \node[font=\large] at (1.5,0) {$I$};
    \node[font=\large] at (-1.5,0) {$I'$};
    \node[font=\large] at (0,1.55) {$II$};
    \node[font=\large] at (0,-1.55) {$II'$};
    \node[above left] at (-0.97,0.75) {$H^-$};
    \node[above left] at (0.97,0.97) {$H^+$};

    \node[radiuslabel] at (-1.18,1.43) {$r_+$};
    \node[radiuslabel,above left] at (0.52,0.52) {$r_+$};
    \node[radiuslabel,above left] at (-1.20,-1.20) {$r_+$};
    \node[radiuslabel,below left] at (1.14,-1.14) {$r_+$};

    \node[radiuslabel,below right] at (-0.75,2.25) {$r_-$};
    \node[radiuslabel,below left] at (0.75,2.25) {$r_-$};
    \node[radiuslabel,above right] at (-0.75,-2.25) {$r_-$};
    \node[radiuslabel,above left] at (0.75,-2.25) {$r_-$};

    \node[continuation] at (-0.98,2.48) {$\cdots$};
    \node[continuation] at (0.98,2.48) {$\cdots$};
    \node[continuation] at (-0.98,-2.48) {$\cdots$};
    \node[continuation] at (0.98,-2.48) {$\cdots$};

    \node[above right] at (2.25,0.75) {$\mathcal I^+$};
    \node[below right] at (2.25,-0.75) {$\mathcal I^-$};

    \draw[coordarrow] (0.95,-0.75)--(-0.98,1.18)
      node[above right] {$U$};
    \draw[coordarrow] (-0.95,-1.15)--(0.95,0.75)
      node[above right] {$V$};

    \draw[coordarrow] (3.20,0.10)--(1.70,1.60)
      node[above right] {$u\to+\infty$};
    \node[right,font=\scriptsize] at (3.20,0.10) {$-\infty$};
    \draw[coordarrow] (1.65,-1.63)--(3.15,-0.13)
      node[right] {$v\to+\infty$};
    \node[below right,font=\scriptsize] at (1.65,-1.63) {$-\infty$};

    \draw[->,green!40!black,line width=0.8pt]
      (0.60,-0.53)--(0.90,-0.23)
      node[midway,below right,modelabel] {up};
    \draw[->,green!40!black,line width=0.8pt]
      (-1.08,0.30)--(-0.78,0.60)
      node[midway,above left,modelabel] {dn};
    \draw[->,green!40!black,line width=0.8pt]
  (1.00,0.30)--(0.70,0.60);
\node[modelabel,anchor=west] at (0.45,0.07) {down};
    \draw[->,green!40!black,line width=0.8pt]
      (2.05,0.18)--(2.35,0.48)
      node[midway,above left,modelabel] {out};
    \draw[->,green!40!black,line width=0.8pt]
      (2.31,-0.50)--(2.01,-0.20)
      node[midway,below left,modelabel] {in};
  \end{tikzpicture}
  \caption{Schematic causal diagram of the four regions adjoining the
  outer horizon of a non-extremal eternal Kerr spacetime, with the angular
  directions suppressed. Regions $I$ and $I'$ are the two exterior
  regions. Regions $II$ and $II'$ are the black-hole and white-hole
  regions between the outer and inner horizons, respectively.
  The four diagonal segments extending from the center represent the
outer horizon at $r=r_+$, which separates the exterior regions $I$
and $I'$ from the black-hole and white-hole regions $II$ and $II'$.
  The two upper edges of region $II$ and the two lower edges of
  region $II'$ are branches of the inner horizon at $r=r_-$.
  The ellipses indicate that the continuation across the inner
  horizons is omitted. The red line denotes the null hypersurface
  $V=0$, obtained by extending the past horizon of region $I$ through
  the bifurcation surface. Its branches $U<0$ and $U>0$ carry the
  horizon data of the UP and DN modes, respectively. The green arrows
  indicate the boundary channels associated with the modes.}
  \label{fig:eternal-kerr-modes}
\end{figure}

Before defining the Unruh vacuum, it is useful to clarify the difference from the Boulware vacuum used in the main text. The Boulware vacuum is defined by using the four modes IN, UP, OUT, and DOWN, which propagate in the black hole exterior, region I in Fig.~\ref{fig:eternal-kerr-modes}. The scattering problem is  formulated entirely in terms of exterior modes. On the other hand, the boundary conditions defining the Unruh vacuum require modes in the black hole interior, which we call DN modes by following~\cite{Frolov:1998wf}.
The in-basis used to define the Unruh vacuum consists of solutions
that have positive frequency on past null infinity and on the entire
past horizon, shown in red in Fig.~\ref{fig:eternal-kerr-modes}.
Here the entire past horizon includes both the branch bounding the exterior
region~$I$ and the branch bounding the interior region~$II$.

For this construction, it is convenient to replace the Boyer--Lindquist
coordinates $(t,r,\theta,\phi)$ with Kruskal-type coordinates
$(U,V,\theta,\phi_+)$ that are regular across the outer horizons:
\begin{align}
  |U| &= \exp\!\left[\kappa(r_*-t)\right],
  & |V| &= \exp\!\left[\kappa(r_*+t)\right],\\
  \phi_+ &= \phi-\Omega_H t,
  & \Omega_H &= \frac{a}{r_+^2+a^2}.
\end{align}
Here $r_*$ is the tortoise coordinate, $\kappa$ is the surface gravity, and
\begin{equation}
  \frac{\mathrm d r_*}{\mathrm d r}=\frac{r^2+a^2}{\Delta},
  \qquad \Delta=r^2-2GMr+a^2.
\end{equation}
With this normalization, $U=-e^{-\kappa u}$ and $V=e^{\kappa v}$ in
region~$I$.
The coordinate $U$ is an affine parameter along the past horizon $H^-$.
Positive frequency on this horizon means positive frequency
with respect to $U$, with the angular labels of a horizon generator
held fixed.

DN-modes are introduced using the discrete isometry of Kerr spacetime
\begin{equation}
  J:\quad
  (U,V,\theta,\phi_+)\longmapsto(-U,-V,\theta,\phi_+).
\end{equation}
Since the Kerr metric is invariant under this map, its action preserves
the covariant field equations. The DN-modes are defined by
\begin{equation}
  h^{\mathrm{dn}}_J
  :=\overline{J^{-1}}\left(h^{\mathrm{up}}_J\right)^*
  =\overline{J}\left(h^{\mathrm{up}}_J\right)^*.
\end{equation}
Throughout this section, $\overline{J^{-1}}$ denotes the pullback induced by
$J^{-1}$, whereas the superscript $*$ denotes complex conjugation.
The equality uses $J^{-1}=J$. The map $J$ and the mode label $J$ are
distinguished by their positions in the expressions.
In components, this definition reads
\begin{equation}
  h^{\mathrm{dn}}_{J,\mu\nu}(x)
  =\frac{\partial(J^{-1}x)^\alpha}{\partial x^\mu}
   \frac{\partial(J^{-1}x)^\beta}{\partial x^\nu}
   \left[h^{\mathrm{up}}_{J,\alpha\beta}(J^{-1}x)\right]^*.
\end{equation}
Complex conjugation is included so that the resulting DN-mode has
positive norm.

Consider modes with $\omega_H=\omega-m\Omega_H>0$.
Displaying only their dependence on the affine parameter $U$ on the
past horizon, the UP- and DN-modes have the forms
\begin{align}
  \left.h^{\mathrm{up}}_{J,\mu\nu}\right|_{H^-}
  &\sim
  \exp\!\left[\frac{i\omega_H}{\kappa}\ln(-U)\right]
  \vartheta(-U),\\
  \left.h^{\mathrm{dn}}_{J,\mu\nu}\right|_{H^-}
  &\sim
  \exp\!\left[-\frac{i\omega_H}{\kappa}\ln U\right]
  \vartheta(U).
\end{align}
Here $\vartheta$ is the Heaviside function such as 
\begin{align}
    \vartheta(x) =
    \begin{cases}
        1 \quad (x>0)\,,\\
        0 \quad (x<0)\,.
    \end{cases}
\end{align}
These expressions specify
horizon data supported on the branches $U<0$ and $U>0$, respectively.
Each logarithmic expression is defined on its indicated half-line and
extended by zero to the other half-line.
Note that these modes contain negative-frequency components with respect to $U$, and thus they themselves form the positive-frequency basis.
The positive-frequency basis on the entire past horizon is given by their linear combinations, called D- and P-modes~ \cite{Frolov:1998wf}
\begin{align}
 h^{d}_{J,\mu\nu}
 &= c_J h^{\mathrm{dn}}_{J,\mu\nu}
  + s_J (h^{\mathrm{up}}_{J,\mu\nu})^* \,,\\
 h^{p}_{J,\mu\nu}
 &= c_J h^{\mathrm{up}}_{J,\mu\nu}
  + s_J (h^{\mathrm{dn}}_{J,\mu\nu})^* \,,
\end{align}
where $J=(\ell,m,\omega,P)$, $\omega_H=\omega-m\Omega_H>0$, and
\begin{equation}
 c_J=\bigl(1-e^{-2\pi|\omega_H|/\kappa}\bigr)^{-1/2}\,,\qquad
 s_J=\bigl(e^{2\pi|\omega_H|/\kappa}-1\bigr)^{-1/2}\,,\qquad
 c_J^2-s_J^2=1\,.
\end{equation}

As in Sec.~4.1, we expand the graviton field in two sets of modes.
We use $\{h^{\mathrm{in}}_J,h^d_J,h^p_J\}$ as the past basis and
$\{h^{\mathrm{out}}_J,h^{\mathrm{down}}_J,h^{\mathrm{dn}}_J\}$
as the future basis. The sets of these mode functions are orthonormalized with respect to the inner
product given in Ref.~\cite{Frolov:1998wf}.
The graviton field operator can then be written as
\begin{equation}
\begin{aligned}
 \hat h_{\mu\nu}(x)
 &=\sum_{\ell,m,P}\Bigg\{
 \int_0^\infty\frac{d\omega}{2\pi}
 \left[\hat a_{\mathrm{in},J}h^{\mathrm{in}}_{J,\mu\nu}(x)
 +\hat a^\dagger_{\mathrm{in},J}h^{\mathrm{in}*}_{J,\mu\nu}(x)\right]\\
 &\qquad+
 \int_{m\Omega_H}^\infty\frac{d\omega}{2\pi}
 \left[\hat a_{d,J}h^d_{J,\mu\nu}(x)
 +\hat a_{p,J}h^p_{J,\mu\nu}(x)+\mathrm{h.c.}\right]\Bigg\}
\end{aligned}
\label{eq:unruh-field-expansion}
\end{equation}
and
\begin{equation}
\begin{aligned}
 \hat h_{\mu\nu}(x)
 &=\sum_{\ell,m,P}\Bigg\{
 \int_0^\infty\frac{d\omega}{2\pi}
 \left[\hat a_{\mathrm{out},J}h^{\mathrm{out}}_{J,\mu\nu}(x)
 +\hat a^\dagger_{\mathrm{out},J}h^{\mathrm{out}*}_{J,\mu\nu}(x)\right]\\
 &\qquad+
 \int_{m\Omega_H}^\infty\frac{d\omega}{2\pi}
 \left[\hat a_{\mathrm{down},J}h^{\mathrm{down}}_{J,\mu\nu}(x)
 +\hat a_{\mathrm{dn},J}h^{\mathrm{dn}}_{J,\mu\nu}(x)
 +\mathrm{h.c.}\right]\Bigg\}\,.
\end{aligned}
\label{eq:unruh-future-expansion}
\end{equation}
Here, $\hat a_{\Lambda,J}$ and $\hat a^\dagger_{\Lambda,J}$
are annihilation and creation operators satisfying the canonical
commutation relations. The IN and OUT modes are labelled by
$\omega>0$, whereas the D, P, DOWN, and DN modes are labelled by
$\omega_H>0$. 
Then, the Unruh vacuum $|0;\mathrm{in}\rangle$ and the future vacuum
$|0;\mathrm{out}\rangle$ 
are defined by
\begin{equation}
 \hat a_{\mathrm{in},J}|0;\mathrm{in}\rangle
 =\hat a_{d,J}|0;\mathrm{in}\rangle
 =\hat a_{p,J}|0;\mathrm{in}\rangle=0
\end{equation}
and
\begin{equation}
 \hat a_{\mathrm{out},J}|0;\mathrm{out}\rangle
 =\hat a_{\mathrm{down},J}|0;\mathrm{out}\rangle
 =\hat a_{\mathrm{dn},J}|0;\mathrm{out}\rangle=0\,,
\end{equation}
respectively, with $J$ ranging over the allowed labels of each channel.

Let us consider a specific mode $J$ and suppress the mode
labels for simplicity of notation. For $\omega_H>0$, all channels carry the same label $J$.
For $\omega_H<0$, the horizon operators refer to the modes obtained
by reversing the signs of both $m$ and $\omega$, so that their
horizon frequency is positive. In what follows, the sign of
$\omega_H$ always refers to the IN mode.
The multiparticle states in the past and future bases are then
\begin{align}
 |n^{\mathrm{in}},k^d,q^p\rangle
 &=\frac{(\hat a^\dagger_{\mathrm{in}})^n
          (\hat a^\dagger_d)^k(\hat a^\dagger_p)^q}
         {\sqrt{n!\,k!\,q!}}|0;\mathrm{in}\rangle\,,\\
 |n^{\mathrm{out}},k^{\mathrm{down}},q^{\mathrm{dn}}\rangle
 &=\frac{(\hat a^\dagger_{\mathrm{out}})^n
          (\hat a^\dagger_{\mathrm{down}})^k
          (\hat a^\dagger_{\mathrm{dn}})^q}
         {\sqrt{n!\,k!\,q!}}|0;\mathrm{out}\rangle\,,
 \qquad n,k,q=0,1,\ldots\,.
\end{align}

Comparing the coefficients of the UP and DN modes gives
\begin{equation}
 \hat a_{\mathrm{up}}=c\hat a_p+s\hat a_d^\dagger\,,
 \qquad
 \hat a_{\mathrm{dn}}=c\hat a_d+s\hat a_p^\dagger\,.
\end{equation}
Combining these relations with the scattering relations of
Sec.~4.1, we obtain the Bogoliubov transformation
\begin{equation}
 \begin{pmatrix}
 \hat a_{\mathrm{out}}\\ \hat a_{\mathrm{down}}\\ \hat a_{\mathrm{dn}}
 \end{pmatrix}
 =A\begin{pmatrix}\hat a_{\mathrm{in}}\\ \hat a_d\\ \hat a_p\end{pmatrix}
 +B\begin{pmatrix}
 \hat a^\dagger_{\mathrm{in}}\\ \hat a^\dagger_d\\ \hat a^\dagger_p
 \end{pmatrix}.
\end{equation}
For $\omega_H>0$, the coefficients are
\begin{equation}
 A\big|_{\omega_H>0}=
 \begin{pmatrix}R&0&ct\\ T&0&cr\\ 0&c&0\end{pmatrix},
 \qquad
 B\big|_{\omega_H>0}=
 \begin{pmatrix}0&st&0\\ 0&sr&0\\ 0&0&s\end{pmatrix}.
\end{equation}
For $\omega_H<0$, they are
\begin{equation}
 A\big|_{\omega_H<0}=
 \begin{pmatrix}R&st&0\\ 0&0&cr^*\\ 0&c&0\end{pmatrix},
 \qquad
 B\big|_{\omega_H<0}=
 \begin{pmatrix}0&0&ct\\ T^*&sr^*&0\\ 0&0&s\end{pmatrix}.
\end{equation}
Here, $R,T,r,t$ are the scattering coefficients used in Sec.~4.1,
and $c$ and $s$ denote $c_J$ and $s_J$ evaluated at $|\omega_H|$.
The Bogoliubov transformation mixes creation and annihilation
operators even for $\omega_H>0$ in the Unruh vacuum, which represent Hawking radiation.\footnote{
The canonical commutation relations imply
$AA^\dagger-BB^\dagger=I$ and $AB^T-BA^T=0$.
Together with $c^2-s^2=1$, these identities reproduce the
flux-conservation relations.}

Since an observer at infinity measures only the OUT mode,
we sum over the final occupations of both invisible DOWN and DN modes. Such inclusive one-particle absorption and emission probabilities are
\begin{align}
 P^{\rm abs}_{\mathrm U,(1)}
 &\equiv \sum_{i,j=0}^{\infty}
 \left|\langle 0^{\rm out},i^{\rm down},j^{\rm dn}
 |1^{\rm in},0^d,0^p\rangle\right|^2
 =\frac{B^{\rm U}_{\rm abs}}{(1+A^{\rm U}_{\rm em})^2}\,,
 \label{eq:U_one_abs}\\
 P^{\rm em}_{\mathrm U,(1)}
 &\equiv \sum_{i,j=0}^{\infty}
 \left|\langle 1^{\rm out},i^{\rm down},j^{\rm dn}
 |0^{\rm in},0^d,0^p\rangle\right|^2
 =\frac{B^{\rm U}_{\rm em}}{(1+A^{\rm U}_{\rm em})^2}\,,
 \label{eq:U_one_em}
\end{align}
where the Einstein coefficients are given in
\eqref{eq:EinsteinB_U}.
For comparison, combining \eqref{eq:Bem} and \eqref{eq:Babs}
with \eqref{eq:P1em} and \eqref{eq:P1abs} gives the same form
in the Boulware vacuum,
\begin{equation}
 P^{\rm abs}_{(1)}=\frac{B_{\rm abs}}{(1+A_{\rm em})^2}\,,
 \qquad
 P^{\rm em}_{(1)}=\frac{B_{\rm em}}{(1+A_{\rm em})^2}\,.
\end{equation}
Subtracting \eqref{eq:U_one_abs} from \eqref{eq:U_one_em}
and using \eqref{eq:EinsteinB_U} and \eqref{amplification},
we obtain
\begin{equation}
 P^{\rm em}_{\mathrm U,(1)}-P^{\rm abs}_{\mathrm U,(1)}
 =\frac{Z}{(1+A^{\rm U}_{\rm em})^2}
 =Z\left[1-2A^{\rm U}_{\rm em}
 +\mathcal O\bigl((A^{\rm U}_{\rm em})^2\bigr)\right]\,.
 \label{eq:U_one_difference}
\end{equation}
For the $\ell=2$ gravitational modes,
\eqref{eq:classical_amp_l2} and \eqref{eq:EinsteinB_U}
give $A^{\rm U}_{\rm em}=\mathcal O((GM\omega)^5)$
at fixed nonextremal spin in the slow-rotation regime.
Thus the probability difference reduces to $Z$ for small frequencies.

We match these probabilities to the three-point amplitudes.
As in Sec.~\ref{sec:radial_matching}, the transformation
\eqref{eq:helicity_basis_definition} leaves the probabilities
unchanged because they are independent of parity.
Denoting the Unruh spectrum by $\varrho^{\rm U}$ and using
\eqref{abs_prob} and \eqref{eq:Disc_S}, we find
\begin{align}
 \frac{\omega}{8\pi M}
 \varrho^{\mathrm U,(\ell,m)}_{-h,h}(\omega,a)
 &=\frac{\sigma |T_J|^2}
 {(1-e^{-2\pi\omega_H/\kappa})(1+A^{\rm U}_{\rm em})^2}\,,
 \label{eq:U_match_abs}\\
 \frac{\omega}{8\pi M}
 \varrho^{\mathrm U,(\ell,-m)}_{h,-h}(-\omega,a)
 &=\frac{\sigma |T_J|^2}
 {(e^{2\pi\omega_H/\kappa}-1)(1+A^{\rm U}_{\rm em})^2}\,,
 \label{eq:U_match_em}
\end{align}
where $\sigma=\operatorname{sgn}(\omega_H)$ and the emission
spectrum follows by crossing $(\omega,m,h)\to(-\omega,-m,-h)$.
In particular, for $\ell=2$, substituting \eqref{eq:classical_amp_l2} into
\eqref{eq:U_match_abs} and \eqref{eq:U_match_em} gives, to
leading order at low frequency and slow rotation,
\begin{align}
 \frac{\omega}{8\pi M}
 \varrho^{\mathrm U,(2,m)}_{-h,h}(\omega,a)
 &\simeq \frac{256}{225}G^6M^6\omega^5
 \frac{\omega-m\Omega_H}{1-e^{-2\pi\omega_H/\kappa}}\,,
 \label{matching_abs_Unruh}
 \\
 \frac{\omega}{8\pi M}
 \varrho^{\mathrm U,(2,-m)}_{h,-h}(-\omega,a)
 &\simeq \frac{256}{225}G^6M^6\omega^5
 \frac{\omega-m\Omega_H}{e^{2\pi\omega_H/\kappa}-1}\,.
 \label{matching_em_Unruh}
\end{align}
The thermal factors cancel in the difference,
\begin{equation}
 \frac{\omega}{8\pi M}
 \left[\varrho^{\mathrm U,(2,m)}_{-h,h}(\omega,a)
 -\varrho^{\mathrm U,(2,-m)}_{h,-h}(-\omega,a)\right]
 \simeq \frac{256}{225}G^6M^6\omega^5(\omega-m\Omega_H)
 \,.
 \label{matching_dif_Unruh}
\end{equation}
Thus, although the individual absorption and emission
spectra depend on the choice of vacuum, their leading
difference agrees with the Boulware result obtained
from \eqref{eq:rho_l=2_1} and \eqref{eq:rho_l=2_2}.
On the other hand, the vacuum dependence must be taken into account
when computing quantum observables, such as quantum fluctuations, which are sensitive to the sum
of these spectra rather than the difference~\cite{Aoki:2025qebh}.

\stoptoc
\bibliographystyle{bib-style}
\bibliography{bibs}

\end{document}